\pdfoutput=1
\documentclass[10pt,twocolumn]{article}

\usepackage[letterpaper, left=0.70in, right=0.70in, top=0.82in, bottom=0.86in, columnsep=0.25in]{geometry}
\usepackage{lmodern}
\usepackage[T1]{fontenc}
\usepackage[utf8]{inputenc}
\usepackage{microtype}
\usepackage{graphicx}
\usepackage{booktabs}
\usepackage{array}
\usepackage{multirow}
\usepackage{amsmath}
\usepackage{amssymb}
\usepackage{mathtools}
\usepackage{amsthm}
\usepackage{xcolor}
\usepackage{enumitem}
\usepackage[authoryear,round]{natbib}
\usepackage{algorithm}
\usepackage{algorithmic}
\usepackage{fancyhdr}
\usepackage{titlesec}
\usepackage[font=small,labelfont=bf,skip=4pt]{caption}

\definecolor{pdBlue}{HTML}{2B5B9E}
\definecolor{pdTeal}{HTML}{0E7C7B}
\definecolor{pdAmber}{HTML}{C96F28}
\definecolor{pdViolet}{HTML}{6B539A}
\definecolor{pdRed}{HTML}{A64428}
\definecolor{pdGray}{HTML}{5C6B77}
\definecolor{pdTintBlue}{HTML}{EBF2FA}
\definecolor{pdTintTeal}{HTML}{E7F5F4}
\definecolor{pdTintAmber}{HTML}{FDF2E7}
\definecolor{pdTintViolet}{HTML}{F2EEF8}
\definecolor{pdTintGray}{HTML}{F2F5F7}

\PassOptionsToPackage{hyphens}{url}
\usepackage{hyperref}
\hypersetup{
  colorlinks=true,
  linkcolor=pdBlue,
  citecolor=pdBlue,
  urlcolor=pdTeal,
  pdftitle={PD Next: Reconciling Prefill and Decode for High-Goodput Sparse-Attention MoE Serving},
  pdfauthor={Hao Yin, Yichen Wang, Hanrui Zhang, Fangyong Jin, Junping Zhao}
}

\newtheoremstyle{arxivplain}{5pt}{5pt}{\itshape}{}{\bfseries}{.}{0.5em}{}
\theoremstyle{arxivplain}
\newtheorem{theorem}{Theorem}
\newtheorem{proposition}{Proposition}
\newtheorem{corollary}{Corollary}

\titleformat{\section}{\large\bfseries\color{black}}{\thesection.}{0.55em}{}
\titleformat{\subsection}{\normalsize\bfseries\color{black}}{\thesubsection.}{0.5em}{}
\titleformat{\subsubsection}{\normalsize\itshape\bfseries\color{black}}{\thesubsubsection.}{0.5em}{}
\titlespacing*{\section}{0pt}{10pt plus 2pt minus 2pt}{4pt plus 1pt minus 1pt}
\titlespacing*{\subsection}{0pt}{8pt plus 1.5pt minus 1.5pt}{3pt plus 1pt minus 1pt}
\titlespacing*{\subsubsection}{0pt}{6pt plus 1pt minus 1pt}{2pt plus 0.5pt minus 0.5pt}

\setlist[itemize]{leftmargin=1.25em, itemsep=1.8pt, topsep=3pt, parsep=0pt}
\setlist[enumerate]{leftmargin=1.4em, itemsep=1.8pt, topsep=3pt, parsep=0pt}

\renewcommand{\headrulewidth}{0.35pt}
\renewcommand{\headrule}{\hbox to\headwidth{\color{black!18}\leaders\hrule height \headrulewidth\hfill}}
\fancypagestyle{firstpage}{
  \fancyhf{}
  \renewcommand{\headrulewidth}{0pt}
  \fancyfoot[C]{\footnotesize\color{pdGray}\thepage}
}

\newcommand\blfootnote[1]{%
  \begingroup
  \renewcommand\thefootnote{}\footnote{#1}%
  \addtocounter{footnote}{-1}%
  \endgroup
}

\IfFileExists{latexml.sty}{%
  \usepackage{latexml}%
}{%
  \newif\iflatexml
  \latexmlfalse
}

\begin{document}
\iflatexml
\title{PD Next: Reconciling Prefill and Decode for High-Goodput Sparse-Attention MoE Serving}
\author{Hao Yin \and Yichen Wang \and Hanrui Zhang \and Fangyong Jin \and Junping Zhao\thanks{Corresponding author: \href{mailto:zhaojp@siflow.cn}{\texttt{zhaojp@siflow.cn}}.}\\Rank Computing}
\date{}
\maketitle
\begin{abstract}
Under long-context multi-turn agentic workloads, static Mixture-of-Experts (MoE) weights compete with persistent Key--Value (KV) caches for high-bandwidth memory (HBM). Effective KV capacity, rather than FLOPs, becomes the primary throughput bottleneck. Existing serving architectures face structural limits: Prefill--Decode (P/D) disaggregation duplicates expert weights and splits KV pools, and colocation stalls Decode during Prefill. Non-pooled Attention--FFN Disaggregation (AFD) hits \emph{HBM capacity inversion} on high-HBM, low-precision accelerators, where stranded FFN memory exceeds the saved weights and custom persistent kernels lock in execution. We formulate a hardware- and model-agnostic analytical model of capacity, compute, and MoE Roofline behavior. From it, we derive a dimensionless capacity-inversion phase-transition law ($N_F M_{\text{gpu}}/W_F > 2 + M_{\text{res},F}/W_F$), a closed-form Gamma--Poisson routed-expert Roofline, and a coupled P/D/F steady-state model evaluated without refitting across six workload and SLA settings, including two slot-limited cases. Guided by this analysis, \textbf{PD Next} combines two mechanisms: (i) a \emph{Global Unified KV Pool with Sparse Access} across all Attention and FFN GPUs (with an optional exclusive host-DRAM tier) and (ii) \emph{protocol-level, kernel-unmodified preemptive expert sharing} at the CUDA-Graph boundary, pairing tile-yielding Prefill, two-gate lookahead, dual-microbatch Prefill, and \texttt{cudaStreamGraphTailLaunch} onto unmodified MoE libraries. We evaluate PD Next on an 8-GPU NVLink enterprise node under interactive long-context SLAs. On KV-bound 744B GLM-5.3 NVFP4 ($\le$10\,s TTFT, $\le$20\,ms TPOT), it beats the strongest cache-aware \texttt{1P1D} baseline by 1.73$\times$ on AgentX trace replay (up to 3.63$\times$ vs.\ \texttt{DP8}) and by 1.85$\times$ / 1.80$\times$ on pure-HBM 128K steady / cold-burst sweeps (up to 5.46$\times$ vs.\ CPU-offloaded \texttt{1P1D+HiSparse}). On weight-bound 1.6T DeepSeek-V4-Pro NVFP4 (\texttt{L2=0}, where duplicated weights make \texttt{1P1D} infeasible), it reaches 5.77$\times$ over \texttt{DP8+EP8} (1.83$\times$ over zero-starvation \texttt{Local-KV AFD}) at the strict $\le$20\,ms tier ($C{=}112$), and under the $\le$33\,ms tier reaches 5.20$\times$ over \texttt{DP8+EP8} $C{=}24$ (2.14$\times$ over \texttt{Local-KV AFD}; 6.74$\times$ vs.\ \texttt{DP8} $C{=}16$) at $C{=}128$ (peak output) and 5.14$\times$ (2.12$\times$ / 6.67$\times$) at $C{=}160$ (maximum compliant concurrency), with no statistically significant accuracy loss.

\end{abstract}
\else
\thispagestyle{firstpage}

\twocolumn[{%
  \begin{center}
    {\color{pdBlue}\rule{\textwidth}{1.4pt}}
    \vspace{10pt}

    {\Large\bfseries PD Next: Reconciling Prefill and Decode for High-Goodput\\[3pt]
    Sparse-Attention MoE Serving\par}
    \vspace{10pt}

    {\normalsize
      Hao Yin,\quad Yichen Wang,\quad Hanrui Zhang,\quad Fangyong Jin,\quad Junping Zhao\textsuperscript{*}\par}
    \vspace{4pt}
    {\normalsize\color{pdGray} Rank Computing\par}
    \vspace{10pt}

    {\color{black!15}\rule{\textwidth}{0.5pt}}
    \vspace{7pt}
  \end{center}
  \begin{list}{}{\leftmargin=0.04\textwidth\rightmargin=0.04\textwidth\topsep=0pt\partopsep=0pt}
    \item[]
      \begin{center}
        {\small\bfseries Abstract}
      \end{center}
      \vspace{3pt}
      {\small\par}
  \end{list}
  \begin{center}
    \vspace{8pt}
    {\color{black!15}\rule{\textwidth}{0.5pt}}
  \end{center}
  \vspace{6pt}
}]

\blfootnote{\textsuperscript{*}Corresponding author: \href{mailto:zhaojp@siflow.cn}{\texttt{zhaojp@siflow.cn}}.}
\fi

\section{Introduction}
\label{sec:intro}

Frontier large language models (LLMs) adopt ultra-sparse Mixture-of-Experts (MoE) architectures whose total parameters grow far faster than active compute: GLM-5.3 has 744B/40B parameters ($18.6\times$)~\citep{glm53model}, MiniMax-M4 2.74T/66B ($41.5\times$)~\citep{minimaxm4}, and Kimi-K3 2.8T/104B ($26.9\times$)~\citep{kimik3model}. At the same time, production traffic is shifting toward long-running multi-turn coding and tool-use agents. In SemiAnalysis's AgentX benchmark~\citep{agentx2026}, sessions average 145 turns, 219K context (median 142K), 1,077 output tokens per turn, and $>$95\% prefix reuse (99.1\% median block hit). Because resident sessions hold historical Key--Value (KV) state across turns, effective KV capacity, not peak FLOPs, bounds sustainable concurrency and aggregate Decode throughput.

\begin{figure}[t]
\centering
\includegraphics[width=0.94\columnwidth]{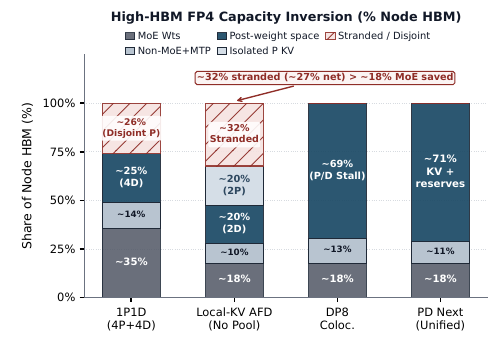}
\caption{\textbf{High-HBM FP4 capacity inversion (approximate share of node HBM for GLM-5.3 NVFP4, FP8 KV on an 8-GPU enterprise high-HBM node).} Local-KV AFD strands $\approx$32\% of node HBM raw on 4F ($\approx$27\% net $>$ $\approx$18\% MoE weights saved). That leaves only $\approx$20\% on 2D ($<$$\approx$25\% on 4D in 1P1D). Local-KV AFD's $\approx$10\% non-MoE share reflects TP2 on 2P vs.\ $\approx$14\% in 1P1D, while DP8's $\approx$13\% reflects TP8-sharded dense/embed/MTP-FFN plus 8-way replicated MLA attention. PD Next unifies $\approx$71\% of node HBM as non-weight space: $\approx$46\% as the 23.68M-token (370,025-page) net Main KV pool plus $\approx$25\% fixed reserves $M_{\text{fixed}}$ (2D hot buffer, Indexer/Draft VMM, CUDA/NCCL graphs, and staging/activation headroom; Appendix~\ref{app:theory}).}
\label{fig:hbm-inv}
\end{figure}

High prefix-cache hit rates keep routine turn-append prefills short, so users tolerate multi-second Time-to-First-Token (TTFT) after tool calls. Steady Time-per-Output-Token (TPOT) and eviction-free caching matter more for interactive responsiveness. Existing serving architectures fail to maximize effective KV capacity while keeping Decode latency isolated:
\begin{itemize}
\item \textbf{P/D disaggregation and host offloading}~\citep{distserve,splitwise,mooncake} duplicate MoE weights and split KV pools across separate instances. Large-EP scaling ($M$P-to-1D) compounds weight and KV overhead, needs large batches for efficiency, and widens the fault blast radius~\citep{megascale}. Even on rack-scale supernodes serving 750B-class MoEs, Meta's production deployments still favor compact 4-GPU P/D replicas over wide-EP groups~\citep{crossflow}, so compact-scale P/D efficiency remains central. On 1:1 high-HBM nodes, inclusive host-DRAM offloading adds no net capacity and introduces PCIe TPOT penalties (Section~\ref{sec:design-ext}).
\item \textbf{PD colocation and SM partitioning}~\citep{sarathiserve,duetserve,muxwise,nvidiamps} save one MoE copy, but stall Decode during Prefill and couple P/D Attention layouts~\citep{sglangcookbook}. Within-kernel SM quotas (MPS or Green Contexts, static or adaptive~\citep{duetserve}) do not track MoE routing skew and keep Attention coupled. They also leave HBM and L2 bandwidth unisolated (Section~\ref{sec:eval-ablation}). Prior PDMux and Green Contexts designs trail shared-expert AFD by up to $1.66\times$~\citep{expertplex}.
\item \textbf{Prior AFD without unified KV pooling} (ExpertPlex~\citep{expertplex}) fits FP8 GPUs where expert weights fill FFN HBM. On high-HBM FP4 accelerators, it hits two limits: (i) \emph{HBM capacity inversion} (Figure~\ref{fig:hbm-inv}), where stranded FFN HBM exceeds the saved MoE weights and shrinks Decode KV below 1P1D; and (ii) \emph{backend lock-in}, where coupling P and D inside a custom Adaptive Persistent Kernel (APK) exposes reactive preemption wait and blocks unmodified Decode libraries such as TensorRT-LLM~\citep{trtllm}.
\end{itemize}

We present PD Next, a serving system that isolates irregular Attention on dedicated P and D GPUs while sharing HBM-dominant MoE FFN layers (Section~\ref{sec:design}). Building on capacity-and-roofline modeling and kernel-unmodified preemption for high-HBM, high-bandwidth scale-up domains, we make three contributions:
\begin{enumerate}
\item \textbf{Analytical Capacity, Compute, and Roofline Modeling with Deployment Guidance:} We derive a hardware- and model-agnostic concurrency-loss decomposition and a dimensionless capacity-inversion phase-transition law ($N_F M_{\text{gpu}}/W_F > 2 + M_{\text{res},F}/W_F$) over $(M_{\text{gpu}}, W_F, b_{\text{kv}}, N_F)$. The law predicts regime shifts across model sizes and hardware generations, covering both KV-bound capacity inversion and weight-bound per-P pool fragmentation. Paired with a closed-form Gamma--Poisson routed-expert Roofline and a steady-state P/D/F coexistence model (Section~\ref{sec:background}), it uses microbenchmarks, 16 isolated-Decode WA points, a separate 12-point DP8 WA sweep and architecture-specific tail estimates. We test its deployment predictions across six settings without refitting.
\item \textbf{Unified KV Pooling and Protocol-Level Preemptive Co-Residency:} Guided by the dual-regime memory law, PD Next pairs two execution mechanisms (Section~\ref{sec:design}). First, a \emph{Global Unified KV Pool with Sparse Access} pools spare HBM across all P, D, and F GPUs under one logical page directory, reclaiming 58.5\% of GLM-5.3's 23.68M-token pool from 4F. It supports asynchronous Prefill prefetch, LRU hot-buffered Decode Sparse Access, native cross-turn KV reuse without P/D handshakes, and an optional exclusive host-DRAM L2 tier. Second, \emph{protocol-level, kernel-unmodified preemptive expert sharing} decouples preemption at the CUDA-Graph boundary: tile-boundary yielding stays confined to Prefill FFN, while two-gate lookahead preemption, dual-microbatch Prefill, and \texttt{cudaStreamGraphTailLaunch}~\citep{cudagraphs} preserve unmodified vendor-tuned Decode MoE libraries. In a single-layer mixed-load benchmark at batch sizes 128--512, Decode runs 1.30$\times$--1.32$\times$ faster than our persistent APK prototype with $\le{+}0.2\%$ Prefill impact (lock-free handoff invariants appear in Appendix Algorithm~\ref{alg:handoff}).
\item \textbf{Orthogonal Dual-Regime Evaluation, Attributions, and Verified Accuracy:} On an 8-GPU NVLink enterprise node under interactive long-context SLAs (Section~\ref{sec:eval}), we evaluate PD Next across two orthogonal sparse-attention MoE regimes. On KV-bound 744B GLM-5.3 NVFP4, we compare eight architectures on AgentX production trace replay and pure-HBM 128K multi-turn sweeps, alongside single-variable ablations and matched-SM-budget CUDA Green Contexts studies. On weight-bound 1.6T DeepSeek-V4-Pro NVFP4, where weight duplication makes \texttt{1P1D} infeasible, we evaluate four architectures in pure HBM with controlled scheduling ablations. End-to-end accuracy audits under $\approx$99\% HBM saturation across NIAH, GSM8K, AIME25, LongBench-v2, and 98.96\% 4F-borrowed VMM checks show no statistically significant degradation against native DP8 ($p{\ge}0.264$) and zero KV corruption.
\end{enumerate}

\section{Analytical Performance Framework and Architecture Limitations}
\label{sec:background}

\emph{Convention and running example.} The analytical results below (Propositions~\ref{prop:caploss}--\ref{prop:evict}, Corollary~\ref{cor:inversion}, Theorem~\ref{thm:roofline}, and Eqs.~\eqref{eq:capacity}--\eqref{eq:pause}) are model- and hardware-agnostic and formulated in dimensionless ratios. Concrete examples instantiate GLM-5.3 NVFP4 with FP8 KV (78 layers: 3 dense plus $L_{\text{MoE}}{=}75$ MoE layers, $E{=}256$, $k_{\text{act}}{=}8$, $H{=}6144$, $I{=}2048$, $b_w{=}0.5625$\,B/param $\Rightarrow w_{\text{exp}}{=}3HIb_w{=}21.23$\,MB, $W_F{=}407.7$\,GB; $b_{\text{kv}}{=}44.93$\,KB/tok, or 47.1\,GB per $2^{20}$ tokens; EAGLE-3 $v{=}4, v_{\text{acc}}{=}3.55$) on an 8-GPU enterprise high-HBM node with high-bandwidth intra-node NVLink interconnect. Context lengths use binary powers ($1\text{K}{=}1{,}024$), pool capacities use decimal millions, and storage sizes use decimal GB/TB (except host cgroup GiB). Complete proofs appear in Appendix~\ref{app:theory}.

\subsection{HBM Capacity, Concurrency Loss, and Target Regime}
\label{sec:bg-models}

Consider an $N$-GPU node $\mathcal{H}{=}(N,\allowbreak M_{\text{gpu}},\allowbreak BW_{\text{HBM}},\allowbreak BW_{\text{NVL}})$ running a serving architecture $\pi$ with role topology $(N_P, N_D, N_F)$. The node holds $c_F(\pi)$ copies of routed MoE weights $W_F$, non-MoE weights $W_{\text{non}}(\pi)$ (shared experts, Attention, and Multi-Token Prediction, MTP; baseline $W_{\text{non},0} \equiv W_{\text{non}}(\text{PDN})$), and KV replication factor $r_{\text{kv}}(\pi)$. Let $M_{\text{fixed}}(\pi)$ denote fixed non-Main-KV reserves in bytes, including CUDA/NCCL workspaces, staging buffers, the fixed-size Decode hot-buffer bytes $M_{\text{hot}}{=}N_D B_{\text{hot}} b_{\text{kv}}$ across $N_D$ Decode GPUs (where each Decode GPU provisions $B_{\text{hot}}{=}\gamma S_{\max}K_{\text{top}}$ tokens with over-provisioning factor $\gamma{\ge}1$ and top-$K_{\text{top}}$ sparse window), and any pre-allocated auxiliary Indexer/Draft VMM pools (Section~\ref{sec:design-kv}). Each resident session consumes $C_{\text{sess}}(\pi) = r_{\text{kv}}(\pi) b_{\text{kv}}\bar{L}(1{-}\alpha_{\text{share}}) + b_{\text{aux}}^{\text{eff}}(\pi)\bar{L}$ bytes from the node's usable Main-KV budget $M_{\text{kv}}^{\text{eff}}(\pi)$, where $\bar{L}$ is context length and $\alpha_{\text{share}}$ is cross-session sharing. Equivalently, when counting un-replicated $b_{\text{kv}}\bar{L}$ session equivalents in Eq.~\eqref{eq:caploss}, the $(1{-}1/r_{\text{kv}}(\pi))$ replication loss is accounted inside $M_{\text{frag/dup,KV}}(\pi)$, and $b_{\text{aux}}^{\text{eff}}(\pi)$ is zero whenever auxiliary KV is pre-reserved inside $M_{\text{fixed}}(\pi)$ to avoid double counting. Effective Main-KV HBM $M_{\text{kv}}^{\text{eff}}(\pi)$ bounds eviction-free concurrency $S_{\text{cap}}(\pi)$. Per-turn prefill tokens $N_{\text{comp},P}(h)$ (at hit rate $h$), effective Prefill rate $R_{P,\text{eff}}(\pi)$, and P-side queuing delay $T_{\text{queue}}(S)$ govern TTFT:
\begin{equation}
\begin{aligned}
S_{\text{cap}}(\pi) &\le \left\lfloor M_{\text{kv}}^{\text{eff}}(\pi) / C_{\text{sess}}(\pi) \right\rfloor, \\
\text{TTFT}_{\text{turn}} &\approx N_{\text{comp},P}(h) / R_{P,\text{eff}}(\pi) + T_{\text{queue}}(S).
\end{aligned}
\label{eq:capacity}
\end{equation}
PD Next unifies HBM across all P, D, and F GPUs ($c_F{=}1, r_{\text{kv}}{=}1$, zero F stranding). It exposes $M_{\text{kv}}^{\text{eff}}(\text{PDN}) = N M_{\text{gpu}} - W_F - W_{\text{non}}(\text{PDN}) - M_{\text{fixed}}(\text{PDN})$. By contrast, 1P1D ($M$P-to-1D) duplicates MoE weights ($c_F{=}M{+}1$) and splits P and D pools, while TP$N$ replicates Multi-Head Latent Attention (MLA) KV ($r_{\text{kv}}{=}N$). Local-KV AFD instead strands $M_{\text{strand},F} = N_F M_{\text{gpu}} - W_F - M_{\text{res},F}$ bytes on F GPUs after reserve $M_{\text{res},F}$.

\begin{proposition}[Concurrency-Loss Decomposition]
\label{prop:caploss}
In Main-KV session equivalents ($b_{\text{kv}}\bar{L}$), architecture $\pi$'s lost eviction-free concurrency relative to an ideal unified pool (with reserve difference $\Delta M_{\text{fixed}}(\pi) = M_{\text{fixed}}(\pi) - M_{\text{fixed}}(\text{PDN})$, where PD Next's fixed runtime, staging, $B_{\text{hot}}$, and Indexer/Draft VMM reserves are already deducted in its 23.68M-token unified Main KV budget in Section~\ref{sec:design-kv}) decomposes as $\Delta S_{\text{cap}}(\pi) = \Delta S_{\text{wt}}(\pi) + \Delta S_{\text{kv}}(\pi) + \Delta M_{\text{fixed}}(\pi)/(b_{\text{kv}}\bar{L})$, where static weight duplication and KV stranding/fragmentation/replication ($M_{\text{frag/dup,KV}}$) are:
\begin{equation}
\begin{aligned}
\Delta S_{\text{wt}}(\pi) &= \bigl((c_F(\pi){-}1)W_F + \Delta W_{\text{non}}(\pi)\bigr) / (b_{\text{kv}}\bar{L}), \\
\Delta S_{\text{kv}}(\pi) &= \bigl(M_{\text{strand},F}(\pi) + M_{\text{frag/dup,KV}}(\pi)\bigr) / (b_{\text{kv}}\bar{L}).
\end{aligned}
\label{eq:caploss}
\end{equation}
\end{proposition}

\begin{corollary}[High-HBM FP4 Capacity Inversion]
\label{cor:inversion}
Comparing non-pooled AFD ($c_F{=}1$, $M_{\text{strand},F}{=}N_F M_{\text{gpu}} - W_F - M_{\text{res},F}$) against 1P1D ($c_F{=}2$) at matched attention-weight and fragmentation overheads, stranded F-GPU HBM exceeds 1P1D's duplicated MoE weights ($\Delta S_{\text{kv}}^{\text{strand}}(\text{L-AFD}) > \Delta S_{\text{wt}}^{\text{MoE}}(\text{1P1D})$) iff
\begin{equation}
\frac{N_F M_{\text{gpu}}}{W_F} > 2 + \frac{M_{\text{res},F}}{W_F}
\quad \Longleftrightarrow \quad
M_{\text{gpu}} > \frac{2 W_F + M_{\text{res},F}}{N_F},
\label{eq:inversion}
\end{equation}
which in particular leaves strictly less non-stranded KV budget than 1P1D at matched $\Delta W_{\text{non}}$, $\Delta M_{\text{fixed}}$, and $M_{\text{frag/dup,KV}}$ (end-to-end throughput ordering additionally depends on TTFT and TPOT bounds in Eqs.~\eqref{eq:capacity} and~\eqref{eq:tpot50}). Asymmetric attention topologies add an extra $\Delta W_{\text{non}}$ term (already included in Eq.~\eqref{eq:caploss}), whose sign and magnitude can shift this comparison in either direction.
\end{corollary}

\begin{figure*}[t]
\centering
\includegraphics[width=0.96\textwidth]{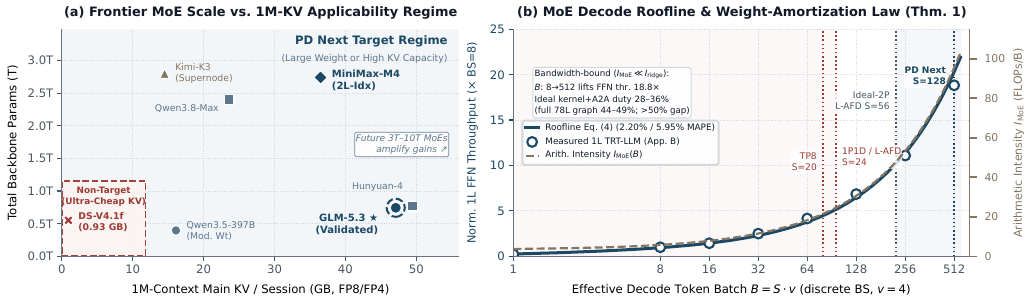}
\caption{\textbf{Applicability regime and MoE Decode Roofline (Theorem~\ref{thm:roofline}).} (a) Frontier MoE scale vs.\ $2^{20}$-token Main KV (Appendix Table~\ref{tab:models}); dashed box marks non-targets. (b) Calibrated GLM-5.3 single-layer Roofline (79\% peak HBM bandwidth utilization, $\eta_{\text{act}}{=}0.04$, 2.20\% / 5.95\% MAPE): PD Next ($S{=}128, B{=}512$) raises FFN throughput 18.8$\times$ with an estimated 64\%--72\% idle fraction for the idealized isolated Decode operator.}
\label{fig:model-regime}
\end{figure*}

In dimensionless terms, Eq.~\eqref{eq:caploss} and Eq.~\eqref{eq:inversion} define a general first-principles phase-transition scaling law over $(M_{\text{gpu}}, W_F, b_{\text{kv}}, N_F)$ that predicts architectural regime shifts across model sizes and hardware generations. Capacity inversion triggers whenever aggregate F-GPU memory exceeds twice the routed MoE weights plus F-GPU runtime reserves ($N_F M_{\text{gpu}}/W_F \gtrsim 2.3$ for $M_{\text{res},F}/W_F {\approx} 0.30$). On legacy FP8 GPUs~\citep{expertplex}, experts fill FFN HBM ($N_F M_{\text{gpu}}/W_F \lesssim 1.5$), so Eq.~\eqref{eq:inversion} does not hold. By contrast, on modern high-HBM enterprise GPUs serving GLM-5.3 NVFP4 ($N{=}8, N_F{=}4, W_F{=}407.7$\,GB), $N_F M_{\text{gpu}}/W_F$ exceeds $2.3$ by a wide margin (Figure~\ref{fig:hbm-inv}), so the inequality reverses. At $\bar{L}{=}150\text{K}$ ($b_{\text{kv}}\bar{L}{=}6.90$\,GB/session), Local-KV AFD strands $\approx$32\% of node HBM raw on 4F ($\approx$27\% net, or $\Delta S_{\text{kv}}^{\text{strand}}{\approx}90$ lost sessions). It shrinks 2D net Main KV to 8.39M tokens ($\approx$16.4\% of node HBM net from $\approx$20\% post-weight 2D HBM, vs.\ $\approx$25\% post-weight on 4D in 1P1D, whose 4D net Main KV holds $\approx$8.85M--9.40M tokens). This caps $S_{\text{cap}}(\text{2D}){\le}54$ even with ideal 2P capacity ($S_{\text{cap}}{=}24$ under 2P CP2). Native 1P1D spends $+470.9$\,GB on extra static weights ($\Delta S_{\text{wt}}{\approx}68$, including $+63.2$\,GB of extra non-MoE/MTP replicas $\Delta W_{\text{non}}$, plus CP4 duplication, giving $S_{\text{cap}}{=}24$), while TP8 loses $7/8$ of HBM to KV replication ($S_{\text{cap}}{=}20$). Figure~\ref{fig:model-regime}(a) maps frontier MoEs (Appendix Table~\ref{tab:models}): storage-full sparse models (14.5--49.5\,GB/1M) sit in PD Next's target regime, whereas DeepSeek-V4.1-Flash~\citep{deepseekv41flash} (0.93\,GB/1M) lies outside it. Scaling toward 2T--3T MoEs amplifies both sides of Eq.~\eqref{eq:caploss}. Removing multi-copy MoE weight duplication ($\Delta S_{\text{wt}}$) saves 1--2\,TB+ of HBM. At the same time, wider Expert Parallelism ($N_F$, needed for MoE compute and bandwidth efficiency) increases both stranded F-GPU HBM ($M_{\text{strand},F}$) under non-pooled AFD and multi-P duplication under $M$P-to-1D.

\noindent\textbf{Beyond Capacity Inversion: P-Pool Fragmentation and Rank-Sticky Queuing.}
Even in the weight-bound regime where $N_F M_{\text{gpu}}/W_F < 2 + M_{\text{res},F}/W_F$ (so Corollary~\ref{cor:inversion} does not invert relative to 1P1D, as on 1.6T DeepSeek-V4-Pro in Section~\ref{sec:eval-dsv4}), non-pooled AFD splits Prefill across $N_P$ disjoint local pools of size $M_{\text{kv},P}/N_P$ (P-side fragmentation $M_{\text{frag,P}}$ inside Eq.~\eqref{eq:caploss}). To preserve prefix hits, disjoint P ranks must enforce sticky rank-local routing. That inflates $T_{\text{queue}}(S)$ in Eq.~\eqref{eq:capacity}, leaving rank-bound scheduling caught between FCFS head-of-line blocking and short-request-first starvation. By contrast, unifying KV across all GPUs makes every session's prefix accessible from any P or D rank ($r_P{=}1$). This exposes the full $M_{\text{kv}}^{\text{eff}}(\text{PDN})$ pool without rank affinity and gives both phases flexible, starvation-free request dispatch.

\subsection{MoE Decode Roofline and Agent Phase Coexistence}
\label{sec:bg-roofline}

Consider a Decode batch $B{=}S{\cdot}v$ (verify width $v{=}4$, so $R_{\text{MoE}}(B)$ measures verify-token rate while accepted output rate scales by $v_{\text{acc}}/v$) on $N_F$ MoE GPUs ($E_{\text{loc}}{=}E/N_F$ experts per GPU). In the production regime ($BS{\ge}8$), we model skewed routing with an assignment-conserving Gamma--Poisson approximation (shape $\theta$, rate $\theta/\mu_0$ with $\mu_0 = Bk_{\text{act}}/(N_F E_{\text{loc}})$, conserving $\sum_e \mathbb{E}[n_e]{=}Bk_{\text{act}}/N_F$; at $B{=}1$, discrete top-$k_{\text{act}}$ selection imposes a small floor; Appendix~\ref{app:theory}). Expected active local experts follow $E_{\text{act}}(B) = E_{\text{loc}}\bigl[1 - (1 + Bk_{\text{act}}/(\theta N_F E_{\text{loc}}))^{-\theta}\bigr]$. Fitting $\theta{=}0.192$ yields an RMSE of $1.95$ experts on captured Layer-3 routing traces (empirically $\approx B^{0.364}$ over $BS{=}8..512$, used as a first-order proxy across MoE layers). Each SwiGLU expert executes $6HI$ FLOPs per token (total local compute $\text{FLOPs}_{\text{loc}} = 6HI B k_{\text{act}} / N_F$) while loading $3HIb_w$ weight bytes plus an activation traffic fraction $\eta_{\text{act}}{\approx}0.04$. These give:
\begin{equation}
\begin{aligned}
I_{\text{MoE}}(B) &= \frac{2 B k_{\text{act}}}{(1{+}\eta_{\text{act}}) N_F E_{\text{act}}(B) b_w}, \\
T_{\text{MoE},1\text{L}}(B) &\approx \tau_0 + \frac{(1{+}\eta_{\text{act}})E_{\text{act}}(B)w_{\text{exp}}}{BW_{\text{HBM,eff}}} + \frac{\text{FLOPs}_{\text{loc}}}{F_{\text{eff}}}.
\end{aligned}
\label{eq:roofline}
\end{equation}

\begin{theorem}[MoE Weight-Amortization and Capacity-to-Compute Chain]
\label{thm:roofline}
Extending $B>0$ continuously in the bandwidth-bound regime $I_{\text{MoE}}(B) \ll I_{\text{ridge}} = F_{\text{eff}}/BW_{\text{HBM,eff}}$: (i) compute utilization satisfies $U_{\text{compute}}(B) \equiv T_{\text{compute}}(B)/T_{\text{MoE},1\text{L}}(B) \le I_{\text{MoE}}(B)/I_{\text{ridge}} \le 2 B k_{\text{act}} / (N_F E_{\text{act}}(B) b_w I_{\text{ridge}})$; (ii) strict concavity of $E_{\text{act}}(B)$ lowers weight bytes/token monotonically, so $R_{\text{MoE}}(B) = B / T_{\text{MoE},1\text{L}}(B)$ increases strictly with $S{=}B/v$; and (iii) HBM capacity governs compute efficiency via $M_{\text{kv}}^{\text{eff}}(\pi) \to S_{\text{cap}}(\pi) \to I_{\text{MoE}}(S_{\text{cap}}v) \to R_{\text{MoE}}(S_{\text{cap}}v)$.
\end{theorem}

Calibrating Eq.~\eqref{eq:roofline} ($\eta_{\text{act}}{=}0.04$) against measured $E_{\text{act}}$ across $BS{=}1..512$ (Appendix Figure~\ref{fig:moe-backends}) at rated dense NVFP4 Tensor Core throughput $F_{\text{eff}}$ yields $\tau_0{=}17.18\,\mu$s and an effective HBM bandwidth $BW_{\text{HBM,eff}}$ reaching 79\% of peak (normalized ridge point $I_{\text{ridge}} = F_{\text{eff}}/BW_{\text{HBM,eff}} \approx 2.2{\times}10^3$\,FLOPs/B). This fit reaches 2.20\% MAPE with measured $E_{\text{act}}$ and 5.95\% with Appendix Eq.~\eqref{eq:eact} (Figure~\ref{fig:model-regime}(b)). At $B{=}512$ (empirical 40/64 active experts: $I_{\text{MoE}}{=}87.5$, only $\approx$4.0\% of $I_{\text{ridge}}$; Eq.~\eqref{eq:eact} gives $I_{\text{MoE}}{=}95.4$, 3.7\% compute), weight and activation traffic accounts for 85.9\% of layer time while compute stays below 3.5\% ($U_{\text{compute}}{\approx}3.5\%$, and $<1.3\%$ at $S{\le}24$). Even so, scaling $B{=}8{\to}512$ raises FFN throughput by 18.8$\times$.

This low Decode duty leaves headroom for \emph{high-hit agent Prefill}. Let per-turn Prefill compute tokens from end-to-end hit rate $h$ (where miss rate $1{-}h_0$ absorbs turn append $\Delta L$) plus cold bursts $(p_{\text{cold}}, L_{\text{cold}})$ be $N_{\text{comp},P}(h) = (1{-}h)(\bar{L}{+}\Delta L) + p_{\text{cold}}L_{\text{cold}}$. At output goodput $G$ and $O$ output tokens per turn, the Prefill token arrival rate is $\Lambda_P(G,h) = (G/O) N_{\text{comp},P}(h)$.

\begin{proposition}[High-Hit Phase Coexistence on Shared FFN]
\label{prop:coexist}
At eviction-free steady state ($S \le S_{\text{cap}}, h{=}h_0$) with step time $T_{\text{step}}(S)$, shared FFN GPUs carry an ideal roofline Decode duty $\rho_D^{\text{FFN}}(S) = L_{\text{MoE}}(T_{\text{MoE},1\text{L}}(Sv){+}\tau_{\text{A2A}}(Sv)) / T_{\text{step}}(S)$ (where $\tau_{\text{A2A}}(B)$ is per-layer EP all-to-all latency; empirical graph dispatch/synchronization adds a bounded overhead $\delta_{\text{graph}}$) and Prefill duty $\rho_P^{\text{FFN}}(G, h_0) = \Lambda_P(G, h_0) / R_{\text{FFN},P}$ (Prefill FFN rate $R_{\text{FFN},P}$, handoff $\epsilon_{\text{handoff}}$). Fluid-mean stability requires the necessary condition $\rho_P^{\text{FFN}}(G, h_0) + \rho_D^{\text{FFN}}(S) + \delta_{\text{graph}} < 1 - \epsilon_{\text{handoff}}$, which PD Next realizes in practice via dual-microbatch Prefill and bounded preemption (Section~\ref{sec:design-preempt}).
\end{proposition}

At full GLM-5.3 \texttt{2P2D4F} load ($S{=}128$), the ideal single-layer MoE+A2A roofline occupies $\rho_D^{\text{FFN}}{\approx}28\%$--$36\%$ (16.1--22\,ms) of a 57--62\,ms step. Including per-layer CUDA Graph dispatch, prologue/epilogue barriers, and 4-rank P2P tail synchronization, the measured full 78-layer pure-4F D512 graph P50 is 28.20\,ms (44\%--49\% of the 57--63.6\,ms step). That leaves $>$50\% FFN headroom. Warm steady-state Prefill at $h_0{=}98.47\%$ (warm-turn hit rate excluding injected cold bursts; for all-request hit rates such as AgentX, set $p_{\text{cold}}{=}0$) adds $\rho_P^{\text{FFN}}{\approx}7.5\%$ on WA and $\approx 11.5\%$--$12.0\%$ on WB at measured WB throughput. Total measured FFN duty stays at 52\%--57\% on WA and 56\%--61\% on WB ($\ll 1$). Even when trailing Turn-0 128K prefills overlapping the Turn-3 window are amortized across 15 turns (matching Appendix Eq.~\eqref{eq:dp8quad}'s $2\text{K}+128\text{K}/15$ accounting), $\rho_P^{\text{FFN}}$ rises to $\approx 35\%$ (WA). Measured total FFN duty still stays at $\approx 79\%$--$84\% < 1$.

\begin{proposition}[Eviction-Induced Coexistence Breakdown]
\label{prop:evict}
If exceeding $S_{\text{cap}}(\pi)$ induces LRU thrashing and reduces the hit rate to $h'(S)<h_0$, Prefill compute increases by a factor of
\begin{equation}
\Phi(h_0 \to h') = \frac{(1 - h')(\bar{L}+\Delta L) + p_{\text{cold}}L_{\text{cold}}}{(1 - h_0)(\bar{L}+\Delta L) + p_{\text{cold}}L_{\text{cold}}},
\label{eq:amplify}
\end{equation}
and the system breaches coexistence (Proposition~\ref{prop:coexist}) whenever $\Phi(h_0 \to h') > (1 - \epsilon_{\text{handoff}} - \delta_{\text{graph}} - \rho_D^{\text{FFN}}(S)) / \rho_P^{\text{FFN}}(G, h_0)$.
\end{proposition}

With $p_{\text{cold}}{=}0$, Eq.~\eqref{eq:amplify} simplifies to $(1{-}h')/(1{-}h_0)$. This multiplies Prefill compute by $7.58\times$ on Native 1P1D ($98.06\%\to 85.3\%$, raising TTFT to $33.3$\,s) and by $62.2\times$ on \texttt{TP8} ($98.48\%\to 5.4\%$, breaching $\rho_P{+}\rho_D{>}1$). Narrow-$S_{\text{cap}}$ P/D disaggregation therefore relies on reactive autoscaling to survive concurrency spikes, whereas unified pooling preserves high-hit coexistence.

\subsection{End-to-End Goodput Bound and Architecture Limitations}
\label{sec:bg-limits}

Combining Propositions~\ref{prop:caploss}--\ref{prop:evict} and Theorem~\ref{thm:roofline}, the modeled concurrency ceiling is $S^\star(\pi) = \min\bigl(S_{\text{cap}}, S_{\text{TTFT}}, S_{\text{TPOT}}, S_{\text{slot}}\bigr)$ (where $S_{\text{slot}}$ is the engine's Decode slot limit and $T_{\text{think}}$ is client inter-turn think time). At any feasible $S$, steady-state goodput is
\begin{equation}
G_{\text{th}}(\pi,S) = \frac{S\, O}{\overline{\text{TTFT}}(\pi,S) + O\,\overline{\text{TPOT}}(\pi,S) + T_{\text{think}}}.
\label{eq:goodput}
\end{equation}
For the sampled points $\mathcal F_\pi$ passing the stated criteria, define $S_{\rm pass}=\max\mathcal F_\pi$ and $S_{\rm peak}\in\arg\max_{S\in\mathcal F_\pi}G_{\rm meas}(\pi,S)$. They can differ. On WB, DP4+CA peaks at 56 but still passes at 60.
For isolated-Decode systems, median latency decomposes into five physical terms (Appendix~\ref{app:theory}):
\begin{equation}
\begin{aligned}
\text{TPOT}_{50}(\pi, S) &= t_{D,0} + c_D\sqrt{S/N_D} + \mathbb{I}_{\text{AFD}}c_{\text{AF}} \\
&\quad + L_{\text{MoE}}\bigl(T_{\text{MoE},1\text{L}}(Sv){+}\tau_{\text{A2A}}(Sv)\bigr)/v_{\text{acc}} \\
&\quad + \left[1{-}S_{\text{loc},D}/S\right]_+ c_{\text{NVL}},
\end{aligned}
\label{eq:tpot50}
\end{equation}
with indicator $\mathbb{I}_{\text{AFD}}{\in}\{0,1\}$ and tail constraint $\eta_{90}(\pi)\text{TPOT}_{50} \le \text{TPOT}_{\max}$. For colocation (\texttt{DP8}), Prefill occupancy $\rho \approx \lambda\tau_{\text{int}}$ inflates Decode latency (closed-form quadratic root in Appendix Eq.~\eqref{eq:dp8quad}):
\begin{equation}
\label{eq:pause}
\text{TPOT}_{\text{eff}}(\text{DP8}, S) \approx t_0(S) / (1 - \rho) \quad (\rho < 1).
\end{equation}
Equations~\eqref{eq:capacity}--\eqref{eq:pause} account for the failure modes of existing architectures. \emph{1P1D and Large EP} pay $\Delta S_{\text{wt}}$ ($M$P-to-1D duplicates $M{\cdot}W_F$), while wide EP also requires large batches and widens the fault blast radius~\citep{megascale}. For that reason, even rack-scale supernode deployments for 750B-class MoEs favor compact 4-GPU P/D replicas over wide-EP domains~\citep{crossflow}. \emph{TP8} hits $S_{\text{cap}}$ under $r_{\text{kv}}{=}8$ KV replication. \emph{DP8} couples P/D Attention~\citep{sglangcookbook,deepseekv3} and hits $S_{\text{TPOT}}$ via Eq.~\eqref{eq:pause}~\citep{sarathiserve}. \emph{SM Partitioning}~\citep{duetserve,muxwise,nvidiamps} leaves quotas mismatched to MoE skew and HBM/L2 unisolated (prior PDMux and Green Contexts designs trail AFD by $1.28\times$--$1.66\times$~\citep{expertplex}). Finally, \emph{Local-KV AFD} runs into Corollary~\ref{cor:inversion} and APK lock-in.

\emph{Model scope and notation.} Eqs.~\eqref{eq:caploss}--\eqref{eq:inversion} and~\eqref{eq:amplify} are exact accounting identities, while Eq.~\eqref{eq:roofline} and $(c_{\text{AF}}, c_{\text{NVL}}, \tau_{\text{A2A}})$ calibrate to isolated microbenchmarks (EAGLE-3's 3-step draft executes locally on D GPUs, so only the $v{=}4$ verify step enters F-GPU MoE). Taken together, the capacity-inversion phase-transition law, closed-form Gamma--Poisson Roofline, and coupled P/D/F steady-state framework form a zero-refit predictive model and quantitative deployment guide for steady-state throughput feasibility, capacity/eviction thresholds, and Decode TPOT curves (modeling scope is summarized in Section~\ref{sec:conclusion}). In Section~\ref{sec:eval}, closed-loop AgentX client concurrency $C$ corresponds to active concurrency $S$ in Eq.~\eqref{eq:capacity}, and lookahead lead time $L$ ($\mu$s) is distinct from context length $\bar{L}$ (tokens). We fit $(t_{D,0},c_D)$ on 16 isolated-Decode WA points and $\tau_{\text{int,WA}}$ on 12 separate DP8 WA points. We estimate $\eta_{90}(\pi)$ by architecture class on WA, excluding \texttt{Cfg-5b} and \texttt{Cfg-3b} throughout calibration. We evaluate six settings without refitting and check throughput separately at 8K. These checks include blind prediction of Hardened Local-KV's $S{=}56$ 2D wall, \texttt{DP8}'s $S{=}48{\to}52$ cold-burst crossover, and held-out 1P1D DP4+CA Decode curves. We also run zero-fit first-principles cross-model checks on 1.6T DeepSeek-V4-Pro (Appendix~\ref{app:theory}), while measuring end-to-end throughput directly in Section~\ref{sec:eval}.

\section{PD Next System Design}
\label{sec:design}

\begin{figure*}[t]
\centering
\includegraphics[width=\textwidth]{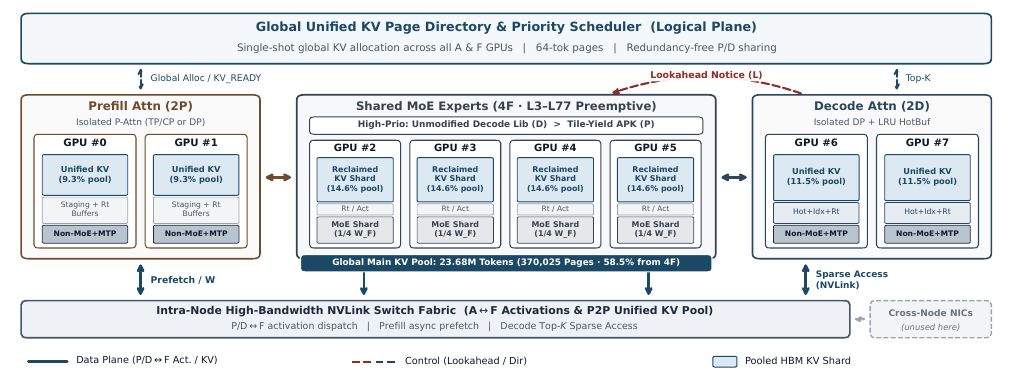}
\caption{\textbf{PD Next architecture (GLM-5.3 NVFP4, 8-GPU enterprise \texttt{2P2D4F} node).} Isolated P/D Attention (dense L0--L2 + MTP) and preemptive MoE (4F, L3--L77) unify all HBM over intra-node NVLink (23.68M-token / 370,025-page unified Main KV pool; 58.5\% reclaimed from 4F; cross-node NICs unused) while decoupling Decode onto unmodified libraries.}
\label{fig:overview}
\end{figure*}

\textbf{Design Rationale: Share F (MoE), Isolate A (Attention).}
PD Next shares MoE FFN (F) for three reasons: expert weights dominate HBM (407.7\,GB on GLM-5.3; 1--2\,TB+ for 2T--3T MoEs), Decode leaves $>$50\% of FFN duty idle even after full-model graph overheads (Proposition~\ref{prop:coexist}), and regular Grouped GEMMs yield cleanly at tile boundaries. Attention (A) remains isolated on dedicated P and D GPUs because its variable-length kernels, sparse indexers, and P/D parallelisms differ across phases. On our 8-GPU enterprise \texttt{2P2D4F} node (2P DP2 + 2D DP2 + 4F), leading dense layers (L0--L2) are replicated on P and D so that 4F hosts exclusively MoE layers (L3--L77).

\subsection{Global Unified KV Pool and Sparse Access}
\label{sec:design-kv}

\textbf{Unified Memory Partitioning and Sizing.}
Across $(N_P, N_D, N_F)$ GPUs (with weights $W_P, W_D$ per GPU and $W_F$ total), sparse-attention serving with EAGLE-3~\citep{eagle3} maintains \emph{Main KV} ($b_{\text{kv}}$), \emph{Indexer KV}, and \emph{Draft KV} ($b_{\text{aux}}$). Pooling spare HBM across all $N_P{+}N_D{+}N_F$ GPUs under a single logical page directory (Figure~\ref{fig:overview}; Appendix Figure~\ref{fig:kvflow}) exposes $M_{\text{non-wt}}^{\text{PDNext}} = (N_P{+}N_D{+}N_F)M_{\text{gpu}} - N_P W_P - N_D W_D - W_F$. Decode non-weight HBM is divided into three parts: (a) a per-Decode-GPU LRU local hot KV buffer sized as $B_{\text{hot}} = \gamma \cdot S_{\max} \cdot K_{\text{top}}$ tokens ($\gamma{=}4$ absorbs cross-step Top-$K$ churn and prefetch overlap; node-wide $M_{\text{hot}} = N_D B_{\text{hot}} b_{\text{kv}}$ bytes in Section~\ref{sec:bg-models}); (b) local Indexer/Draft KV and scratchpads; and (c) Decode's Main KV shards, which join the Prefill and FFN shards in one Global Unified Main KV Pool.

\emph{GLM-5.3 instantiation on our 8-GPU enterprise node.} Audited weights total 659.5\,GB (saving 470.9\,GB vs.\ 1,130.4\,GB in 1P1D): $W_F{=}407.7$\,GB, and $W_P{=}W_D$ at TP1. Both roles load non-routed weights and BF16 MTP from the same checkpoint. Fixed reserves deduct runtime/NCCL workspaces, 2P staging buffers, and 2D local allocations (Indexer/Draft Virtual Memory Management (VMM) pools, a $2^{20}$-token per-D-GPU LRU hot buffer (each D rank provisions for global $S_{\max}{=}128, K_{\text{top}}{=}2{,}048, \gamma{=}4$), and attention scratchpads). The remaining HBM forms a 23.68M-token Global Unified Main KV Pool (370,025 64-token pages): 18.5\% from 2P, 58.5\% reclaimed from 4F, and 23.0\% from 2D (rounded per-GPU shares appear in Figure~\ref{fig:overview}).

\textbf{$O(1)$ Lifecycle Mechanics.}
Unifying P, D, and F HBM reclaims F-GPU memory, supports native cross-turn Decode KV reuse, and removes P/D handshake queuing~\citep{mooncake,distserve,splitwise}:
\begin{itemize}
\item \emph{Directory and local-first placement:} A shared-memory table maps $(\text{session\_id}, \text{page})$ (64-token pages) to $(\text{gpu\_id}, \text{slot})$. New pages are placed in the owning D GPU's Main KV shard ($\approx$85K pages across 2D) before spilling round-robin onto F and P.
\item \emph{Prefill pre-allocation vs.\ Decode append:} Prefill reserves pages upfront, overlaps Layer-$\ell{+}1$ asynchronous hit prefetch with Layer-$\ell$ Attention via CUDA events, writes new KV directly into global pages, and passes \texttt{KV\_READY} to Decode. Decode then appends incrementally and commits atomically on turn completion.
\item \emph{Read-only hot-buffer LRU and admission safety:} Decode probes $B_{\text{hot}}$ before issuing NVLink \emph{Sparse Access} gathers~\citep{shadowkv,hisparse}. Because historical Main KV is immutable, hot-buffer eviction is a read-only drop. Globally, inactive prefixes use LRU, active Decode pages stay pinned, and new arrivals queue when the pool is full.
\item \emph{Share- vs.\ Full-Indexer:} Some models, including GLM-5.3, pair periodic \emph{Full-Indexer} anchor layers ($L_{\text{full}}$ layers that recompute Top-$K$ indices) with \emph{Share-Indexer} follower layers that reuse anchor indices. Share-Indexer layers prefetch ahead and hide remote gather latency, whereas the $L_{\text{full}}$ Full-Indexer layers expose $L_{\text{full}}{\cdot}t_{\text{gather}}$ ($\approx$50--200\,$\mu$s per Full-Indexer layer). On GLM-5.3, this accounts for the measured $+4.1\%$--$+8.8\%$ Decode step overhead at 35\%--67.6\% remote NVLink spill (Section~\ref{sec:eval-ablation}; $<$2\% when local).
\item \emph{Optional Exclusive CPU L2 Tier:} When sustained multi-tenant traces push the cross-session working set beyond single-node HBM (23.68M tokens on our node), PD Next attaches an optional 4-NUMA exclusive host-DRAM L2 pool (1,000\,GiB / 22.18M unique tokens on our server, net of block metadata and page-alignment overhead; 45.9M combined unique tokens with zero DP sharding). Full-duplex asynchronous DMA threads use dual-stream staging and watermark hysteresis to spill inactive HBM pages to host DRAM and restore prefix hits ahead of Prefill. This runs off the Decode critical path with zero stop-the-world stalls (Section~\ref{sec:eval-agentx}). Pure-HBM deployments disable this tier (no host KV cache; Section~\ref{sec:eval-e2e}).
\end{itemize}

\subsection{Preemptive Expert Sharing: Decoupling and Lookahead}
\label{sec:design-preempt}

\textbf{Decoupling Decode onto Unmodified Libraries.}
Coupling both phases inside one custom APK~\citep{expertplex} creates \emph{backend lock-in} and reactive preemption wait. On captured GLM-5.3 Layer-3 traces (CUDA Graph ON, Appendix Figure~\ref{fig:moe-backends}), unmodified TRT-LLM-Gen (25.38--162.67\,$\mu$s across $BS{=}1..512$) outperforms native DeepGEMM~\citep{deepgemm} by 1.03$\times$--1.48$\times$, CuTeDSL v1 by 1.28$\times$--1.81$\times$, and CUTLASS~\citep{cutlass} by 1.49$\times$--2.05$\times$. Under the identical \texttt{2P2D4F} disaggregated D-only boundary, TRT-LLM outperforms our persistent DeepGEMM APK prototype by 31.8--53.2\,$\mu$s, and by 1.30$\times$--1.32$\times$ under mixed P+D load with Lookahead (Figure~\ref{fig:ablation-preempt}(c)). Because \texttt{DecodeGraph} wraps an opaque MoE graph segment with lightweight device-side prologue and epilogue nodes, PD Next supports any unmodified CUDA-Graph-capturable MoE library without kernel source edits; \texttt{TRT-LLM-Gen} is our fastest current instantiation rather than a hard lock-in.

\begin{figure}[t]
\centering
\includegraphics[width=\columnwidth]{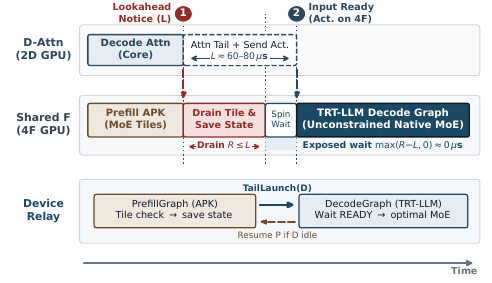}
\caption{\textbf{Two-gate lookahead preemption and device-side tail launch timeline.} Decode emits lookahead $L_{\text{LA}}$ ($60$--$80\,\mu$s on GLM-5.3; plotted as $L$ in Figures~\ref{fig:lookahead}/\ref{fig:ablation-preempt}) during its attention tail so Prefill drains at a tile boundary before activations land. Unmodified TRT-LLM Decode then launches with $\approx 0\,\mu$s wait (lock-free state machine in Appendix Algorithm~\ref{alg:handoff}).}
\label{fig:lookahead}
\end{figure}

\textbf{Two-Gate Lookahead Preemption and Dual-Microbatch Prefill.}
PD Next separates the two phases into \emph{two independent CUDA Graphs} (Figure~\ref{fig:lookahead}; full lock-free state machine in Appendix Algorithm~\ref{alg:handoff}): Prefill yields at tile boundaries, while \texttt{DecodeGraph} wraps unmodified TRT-LLM MoE with a lightweight Prologue and Epilogue. Gate 1 (\texttt{notify\_decode\_intent}) fires after core attention and before \texttt{o\_proj}, giving $L_{\text{LA}}{\approx}60$--$80\,\mu$s of lead time ahead of \texttt{INPUT\_READY} to drain Prefill CTAs in time $R_f$. Gate 2 (\texttt{INPUT\_READY}) then releases MoE execution once activations arrive on F. After aligning 2D DP2 attention tails, Gate~1 broadcasts uniformly across all 4F ranks so that $\max_f R_f \le L_{\text{LA}}$ drains every F rank before \texttt{INPUT\_READY}. This absorbs cross-rank drain jitter ahead of Gate~2. Across $\mathcal{F}$ ($R{=}\max_{f\in\mathcal{F}} R_f$) with prologue overhead $\delta_{\text{launch}}{\approx}1$--$2\,\mu$s, exposed Decode wait is $T_{\text{wait}}(L_{\text{LA}}) = \max(R - L_{\text{LA}}, 0) + \delta_{\text{launch}}$, which drops to $\approx 0\,\mu$s whenever $L_{\text{LA}} \ge R$. Device-side \texttt{cudaStreamGraphTailLaunch}~\citep{cudagraphs} chains busy-state graph handoffs without host round-trips, while an idle F GPU wakes via a lightweight host-proxy/doorbell launch. Unified last-CTA drain dispatch and symmetric Dekker \texttt{CAS}+\texttt{membar\_sys} transitions (Appendix Algorithm~\ref{alg:handoff}) prevent drain deadlocks, lost wakeups, and stale-cursor replays. Cross-rank layer barriers on Prefill Attention ensure all 4F GPUs finish Layer $\ell$ before Layer $\ell{+}1$ is enqueued. Pairing \emph{dual-microbatch Prefill} (P1/P2) with single-batch Decode (D) keeps P busy during F-waits and fills Decode-Attention gaps on F without starving Prefill (Appendix Figure~\ref{fig:dualmb}).

\subsection{Scale-Out and Host-Tiered Capacity}
\label{sec:design-ext}

Supernodes can pool KV across racks (subject to rack-scale AFD payoff~\citep{fastafd} and FFN skew~\citep{afore}). Over cross-node RDMA, asynchronous Prefill prefetch hides network latency, whereas Decode Sparse Access faces a multi-fold intra-node NVLink vs.\ cross-node RDMA latency gap (Section~\ref{sec:eval-ablation}). This motivates intra-node pinning of Full-Indexer layers on GLM-5.3, whereas MiniMax-M4~\citep{minimaxm4} hides all layers through 2L-ahead indexing. On high-HBM nodes where aggregate GPU HBM approaches or exceeds usable host DRAM ($\approx 1{:}1$ host-to-device memory ratio), inclusive Decode offloading (HiSparse~\citep{hisparse}) caps capacity at $\max(C_{\text{host}}, C_{\text{dev}}){=}1$ (normalized to GPU HBM, where $C_{\text{host}}{\approx}C_{\text{dev}}{\approx}1$). It also introduces PCIe TPOT cliffs (Appendix Figure~\ref{fig:cpu}). By contrast, exclusive GPU+CPU addressing raises the combined ceiling to $C_{\text{host}}{+}C_{\text{dev}}$ when kept off the Decode critical path~\citep{xpool}, as in PD Next's optional exclusive L2 tier (Section~\ref{sec:eval-agentx}). Single-node working sets within 23.68M tokens run purely in HBM with no host KV cache (Section~\ref{sec:eval-e2e}).

\section{Evaluation}
\label{sec:eval}

\subsection{Platform, Baselines, and Accuracy Verification}
\label{sec:eval-setup}

All experiments run on an 8-GPU enterprise production high-HBM server with native FP4/FP8 Tensor Cores, a high-bandwidth intra-node NVLink switch fabric, an $\approx 1{:}1$ aggregate GPU-HBM-to-usable-host-RAM ratio, and high-speed RDMA NICs for cross-node microbenchmarks. The primary model is GLM-5.3~\citep{glm53model} (NVFP4 weights, FP8 KV, 3 dense plus 75 MoE layers, 64-token pages, EAGLE-3~\citep{eagle3} with 3 draft / 4 verify), which exposes a 23.68M-token (370,025-page) Global Unified Main KV Pool under PD Next. All systems are implemented and evaluated on SGLang~\citep{sglang}. PD Next and the primary baselines invoke identical \texttt{TRT-LLM} Attention and NVFP4 MoE kernels (\texttt{Native 1P1D} uses \texttt{FlashMLA}~\citep{flashmla}, while \texttt{HiSparse} and its D-side pure-HBM control \texttt{Cfg-H0} use \texttt{flashmla\_kv}). We run two end-to-end suites under standardized interactive AgentX SLAs: a \emph{strict tier} of P90 TTFT $\le$10\,s and P90 TPOT $\le$20\,ms ($\ge$50\,tok/s/user), and a \emph{standard tier} of P90 TTFT $\le$10\,s and P90 TPOT $\le$33\,ms ($\ge$30\,tok/s/user). We report normalized throughput alongside exact SLA latencies, KV pool capacities, and cache hit rates (with multi-tier sensitivity down to $\le$10\,ms in Section~\ref{sec:eval-ablation}). All normalized ratios are computed from unrounded throughput measurements. First, we replay the official submission-valid 900\,s AgentX production trace~\citep{agentx2026}, the benchmark's enforced minimum compliant replay window (prompts up to 755K tokens, 1,000\,GiB CPU L2 except for 1P1D+HiSparse; Section~\ref{sec:eval-agentx}). Second, we evaluate controlled pure-HBM multi-turn workloads with a 128K prefix and 15 turns ($\approx$2K append plus 1K output per turn, spanning 150K--180K context). This suite runs PD Next with no host KV cache and real unpinned EAGLE-3 acceptance across eight architectures, including symmetric \texttt{1P1D (DP4+CA, 600\,GB)} plus control \texttt{Cfg-H0} (Section~\ref{sec:eval-e2e}).

\textbf{End-to-End 78-Layer Accuracy Verification under Saturated HBM and CPU L2 Reload.}
We validate the full 78-layer PD Next stack against unmodified Native DP8 under identical real EAGLE-3 decoding ($T{=}1.0$, $\text{top\_}p{=}0.95$, up to 1M context on NIAH; Table~\ref{tab:accuracy}). \emph{Every} accuracy evaluation runs only after pre-saturating the Global Unified KV Pool to $\approx$99\% HBM occupancy. Test requests therefore continuously exercise cross-GPU NVLink Sparse Access, physical LRU page recycling, exclusive Host CPU L2 offload/reload, LRU hot-buffer eviction, and preemptive 4F expert sharing. Under these full-stress conditions, PD Next matches Native DP8 on NIAH (128K/512K/900K $\times$ 3 depths: 100.0\%, 9/9, $+0.00$\,pp). On full GSM8K (1,319 items), it scores 96.29\% vs.\ 96.97\% ($-0.68$\,pp, 95\% CI $[-2.06, +0.70]$\,pp, Fisher $p{=}0.388$) at 1.65$\times$ higher output throughput ($C{=}64$); manual inspection showed that the 3 vs.\ 0 format-invalid outputs stem from formatting variance rather than KV corruption. On full AIME25 (30$\times$4 runs with thinking enabled), PD Next scores 99.17\% vs.\ 96.67\% avg@4 ($+2.50$\,pp, bootstrap 95\% CI $[-1.67, +6.67]$\,pp, paired $t$ $p{=}0.264$, 30/30 pass@4 on both arms).

To quantify pool saturation and cross-tier data integrity on long contexts, we further run an 80-item stratified sample of LongBench-v2~\citep{longbenchv2} (32K--512K tokens, thinking enabled, identical prompts across both arms, 0 failures). Across 323 ten-second telemetry samples during the LongBench-v2 window (Appendix Table~\ref{tab:longbench-detail}), global Main HBM occupancy stays between 98.41\% and 99.90\% (mean 99.45\%, 100\% of samples $\ge$95\%), and cross-P/F borrowed pages average 283,710 (peak 284,662, or 77.1\%--78.0\% of all allocated pages). Over the same window, 14.24M net new prompt tokens force a physical eviction/reload lower bound of 14.16M tokens (221,264 pages). Inactive prefill prefixes and completed sessions cycle through eviction and CPU L2 reload while active Decode pages stay pinned per Section~\ref{sec:design-kv}. Under this sustained saturation, PD Next ties Native DP8 at 65.00\% (52/80 vs.\ 52/80, exact McNemar $p{=}1.000$, bootstrap 95\% CI $[-8.75, +10.00]$\,pp using the identical deterministic 8-level extractor in Appendix Table~\ref{tab:longbench-detail}). Under the strict official regex, PD Next scores 60.00\% vs.\ 55.00\% ($p{=}0.388$), and on the 256K--512K bucket it scores 75.00\% vs.\ 65.00\%. Manual inspection of all 14 discordant responses (7 vs.\ 7 under $T{=}1.0$ sampling) found no evidence of KV corruption or page mismatch. Although $N{=}80$ naturally yields a wider $[-8.75, +10.00]$\,pp confidence interval on LongBench-v2, full-dataset GSM8K ($N{=}1{,}319$, 95\% CI $[-2.06, +0.70]$\,pp) and manual review of the 14 discordant answers reinforce the result. All four exact and paired tests yield $p{\ge}0.264$. These results show no statistically significant accuracy loss under active cross-GPU sparse access and CPU L2 offload/reload.

\begin{table}[t]
\centering
\caption{\textbf{End-to-end 78-layer accuracy verification against Native DP8 under $\approx$99\% pre-saturated HBM, active cross-GPU NVLink sparse access, and CPU L2 offload/reload (GLM-5.3 NVFP4, FP8 KV, real EAGLE-3 3/4, $T{=}1.0$, $\text{top\_}p{=}0.95$).} LongBench-v2 telemetry logs 98.41\%--99.90\% global HBM occupancy (77.1\%--78.0\% cross-P/F borrowed pages, $\ge$221K pages cycled). All four exact/paired tests yield $p{\ge}0.264$ (no statistically significant degradation).}
\label{tab:accuracy}
\scriptsize
\setlength{\tabcolsep}{2.2pt}
\resizebox{\columnwidth}{!}{%
\begin{tabular}{@{}llrrrr@{}}
\toprule
\textbf{Benchmark} & \textbf{Protocol (Count)} & \textbf{DP8} & \textbf{PD Next} & \textbf{$\Delta$ [95\% CI] (pp)} & \textbf{$p$-value} \\
\midrule
NIAH & 128K/512K/900K $\times$ 3 (9) & 100.0\% & 100.0\% & +0.00 [0.0, 0.0] & 1.000 \\
GSM8K & Full test, $C{=}64$ (1,319) & 96.97\% & 96.29\%$^\dagger$ & $-$0.68 [$-$2.1, +0.7] & 0.388 \\
AIME25 & 30$\times$4 thinking, $C{=}32$ (120) & 96.67\% & 99.17\%$^\S$ & +2.50 [$-$1.7, +6.7] & 0.264 \\
LongBench-v2 & 32K--512K, 99.5\% pool (80) & 65.00\% & 65.00\%$^\ddagger$ & +0.00 [$-$8.8, +10.0] & 1.000 \\
\bottomrule
\end{tabular}%
}
\vspace{1pt}
{\par\raggedright\noindent\scriptsize $^\dagger$ 3 format-invalid outputs on PD Next vs.\ 0 on DP8 (96.50\% on valid outputs). $^\S$ AIME25 hits 30/30 (100\%) pass@4 with 0 truncations/failures on both arms. $^\ddagger$ Identical deterministic 8-level extractor on both arms (Appendix Table~\ref{tab:longbench-detail}); official strict regex: 60.00\% vs.\ 55.00\% ($+$5.00\,pp, $p{=}0.388$); 256K--512K bucket: 75.00\% vs.\ 65.00\%.\par}
\end{table}

\subsection{Production Trace Replay: AgentX 900 s (8 Architectures)}
\label{sec:eval-agentx}

\begin{figure*}[t]
\centering
\includegraphics[width=\textwidth]{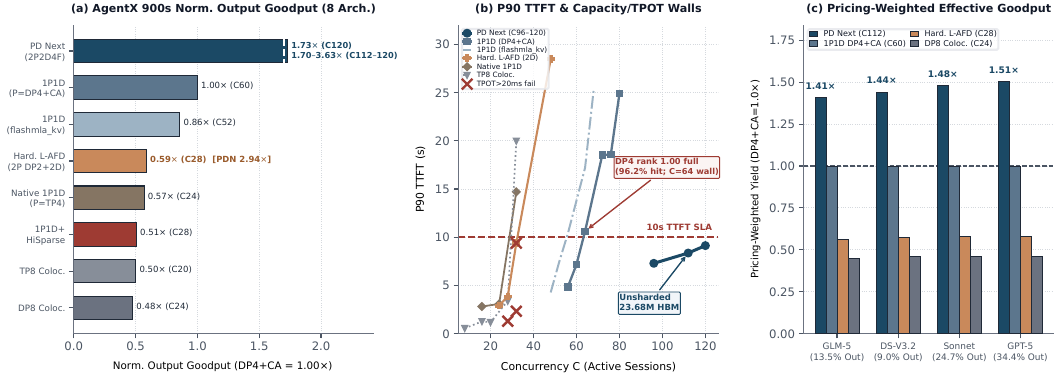}
\caption{\textbf{900\,s AgentX production trace replay across eight architectures (8-GPU enterprise node, GLM-5.3 NVFP4, 1,000\,GiB CPU L2 [1,141\,GiB for \texttt{HiSparse}], following the official AgentX protocol).} (a) Peak output throughput normalized to the strongest baseline (\texttt{1P1D DP4+CA} $C{=}60 = 1.00\times$) under the unified SLA (P90 TTFT $\le$10\,s, TPOT $\le$20\,ms, zero failures/OOM): PD Next reaches 1.73$\times$ ($C{=}120$), beating seven baselines by 1.70$\times$--3.63$\times$ (2.94$\times$ over hardened Local-KV AFD). (b) P90 TTFT sweep exposing the $C{=}64$ DP4 bucket-overflow cliff of \texttt{1P1D (DP4+CA)} despite a 96.2\% cache hit rate, the $C{=}56$ TTFT wall of \texttt{1P1D (flashmla\_kv)}, and TPOT$>$20\,ms failure points (red crosses: DP8 at $C{=}28$, HiSparse at $C{=}32$, and hardened Local-KV AFD at $C{=}32$ with 30.10\,ms TPOT). (c) Pricing-weighted effective goodput normalized to \texttt{1P1D (P=DP4+CA)} $C{=}60$ across four public pricing kernels (live bucket telemetry in Appendix Table~\ref{tab:agentx-peaks}).}
\label{fig:agentx-900s}
\end{figure*}

To evaluate real variable-length multi-turn traffic beyond fixed-length benchmarks, we follow the official submission-valid 900\,s AgentX replay protocol~\citep{agentx2026}, the enforced minimum compliant duration in AIPerf/AgentX where full default profiles extend to 1,800--3,600\,s (\url{https://inferencex.semianalysis.com/infx/agentx}; within the 900\,s replay window, average input length is 108K--128K tokens vs.\ 219K over full unbounded sessions, with peak prompts up to 743K--755K tokens). Because sustained 15-minute multi-user traces exceed single-node HBM capacity, all architectures other than 1P1D+HiSparse run with a 1,000\,GiB host-DRAM L2 tier (\texttt{1P1D+HiSparse} uses 568\,GiB P + 573\,GiB D = 1,141\,GiB, conservatively favoring the baseline) under the strict interactive SLA (P90 TTFT $\le$10\,s, P90 TPOT $\le$20\,ms, zero failures/OOM). Disaggregated 1P1D baselines use a balanced \texttt{4P+4D} split, because a 2-GPU Prefill instance cannot fit 407.7\,GB of MoE weights, non-MoE weights, and 755K-token Prefill activations/KV caches on a single 8-GPU node. Alongside colocation and standard 1P1D baselines, we include three targeted controls: a cache-aware disaggregated baseline \texttt{1P1D (P=DP4+CA, D=DP4)} with DP-aware prefix affinity, a same-backend D-side pure-HBM control \texttt{1P1D (flashmla\_kv)} isolating HiSparse on AgentX, and hardened \texttt{Local-KV AFD} (\texttt{2P DP2} + 2D local KV + 4F preemptive TRT-MoE). The last control matches PD Next's topology and 4F engine without unified KV pooling.

\textbf{End-to-End Throughput Gains.}
Figure~\ref{fig:agentx-900s}(a) summarizes the normalized 900\,s results (anchored to the strongest baseline, \texttt{1P1D P=DP4+CA} at $C{=}60 = 1.00\times$). Under the unified SLA, PD Next scales to $C{=}120$ with zero stop-the-world L2 stalls (9.13\,s P90 TTFT, 15.64\,ms P90 TPOT, 93.53\% measured / 95.55\% theoretical hit rate). It reaches 1.73$\times$ peak normalized output throughput and stops at $C{=}120$ as TTFT approaches 10\,s. At $C{=}112$ (8.36\,s TTFT, 15.60\,ms TPOT, 94.32\% measured / 95.66\% theoretical hit rate), it reaches 1.70$\times$ output throughput along with peak total throughput and pricing-weighted yield. Across the seven baselines' SLA-passing maxima, PD Next ($C{=}112$--$120$) leads by:
\begin{itemize}
\item \textbf{1.70$\times$--1.73$\times$ output} (1.33$\times$ total at $C{=}112$, 1.23$\times$ at $C{=}120$; 1.87$\times$--2.00$\times$ concurrency, 4.18$\times$--4.40$\times$ per-P-GPU miss throughput) over the strongest baseline, \texttt{1P1D (P=DP4+CA, D=DP4)} ($C{=}60$, 7.17\,s TTFT, 10.23\,ms TPOT);
\item \textbf{1.98$\times$--2.01$\times$ output} (1.50$\times$ total at $C{=}112$, 1.39$\times$ at $C{=}120$; 2.15$\times$--2.31$\times$ concurrency) over same-backend pure-HBM \texttt{1P1D (flashmla\_kv)} ($C{=}52$, 0.86$\times$, 7.47\,s TTFT, 10.08\,ms TPOT);
\item \textbf{2.90$\times$--2.94$\times$ output} (2.25$\times$--2.43$\times$ total, 4.00$\times$--4.29$\times$ concurrency) over hardened \texttt{Local-KV AFD} ($C{=}28$, 0.59$\times$, 3.85\,s TTFT, 11.34\,ms TPOT). This matched-topology comparison measures the system-level gain, including potential effects of cache policy and scheduling;
\item \textbf{2.99$\times$--3.63$\times$ output} (2.44$\times$--3.37$\times$ total) over \texttt{Native 1P1D} ($C{=}24$, 0.57$\times$), \texttt{1P1D+HiSparse} ($C{=}28$, 0.51$\times$), \texttt{TP8} ($C{=}20$, 0.50$\times$; $C{=}24$ fails 1 request), and \texttt{DP8} ($C{=}24$, 0.48$\times$).
\end{itemize}

\textbf{Mechanistic Diagnosis: DP=4 Bucket Overflow, 2D Local-HBM Inversion, and AgentX HiSparse Attribution.}
Live pool telemetry (\texttt{kv\_pool\_peaks}, Appendix Table~\ref{tab:agentx-peaks}) explains why the strongest disaggregated baseline \texttt{1P1D (P=DP4+CA)} hits a hard $C{=}64$ wall (Figure~\ref{fig:agentx-900s}(b)). Although 4D holds $\approx$8.85M tokens of aggregate HBM across its four GPUs, DP=4 hard-partitions it into four non-borrowing 2.21M-token buckets. On real AgentX traces with 743K--755K tail prompts, landing 3--4 long sessions on a single Decode DP rank saturates that rank to \texttt{token\_usage\_max = 1.00} at $C{=}64$. Admission backpressure then pushes P90 TTFT to 10.62\,s even though prefix cache hit rate remains 96.24\%. Even if a hypothetical pooled-4D 1P1D eliminated DP=4 bucket skew via cross-D borrowing, 4P+4D disaggregation still loses 470.9\,GB ($\approx$10.5M tokens) to P/D weight duplication (leaving only $\approx$8.85M tokens on 4D vs.\ PD Next's 23.68M unified HBM pool) and retains cross-instance RDMA copies. Hardened \texttt{Local-KV AFD} runs into the HBM capacity inversion of Corollary~\ref{cor:inversion}: with 2D restricted to 8.39M local tokens while 4F HBM sits stranded, 755K-token tails exhaust 2D local HBM right past $C{=}28$. P90 TPOT rises from 11.34\,ms ($C{=}28$) to 30.10\,ms ($C{=}32$, P99 88.14\,ms) and 61.24\,ms ($C{=}48$, TTFT 28.46\,s). Comparing pure-HBM \texttt{1P1D (flashmla\_kv)} ($C{=}52$, 10.08\,ms TPOT) against \texttt{1P1D+HiSparse} ($C{=}28$, 17.70\,ms TPOT, failing at $C{=}32$ with 20.39\,ms) shows on live production traces that D-side CPU HiSparse reduces SLA-compliant output by 40.9\% on the same \texttt{flashmla\_kv} backend. \texttt{Native 1P1D} (TP4 without sharding) replicates its 1,000\,GiB host L2 four ways into only 5.49M unique tokens, overflowing at $C{=}32$ ($-4.24$\,pp hit drop, 14.71\,s TTFT). PD Next avoids all four failure modes: its unsharded 23.68M-token global HBM pool and unified 22.18M-token exclusive L2 tier (45.9M combined unique tokens) absorb 750K-token tails without single-rank backpressure.

\textbf{Pricing-Weighted Effective Goodput.}
Because multi-turn agent workloads combine cached hits, uncached prefills, and generated tokens with 5$\times$--10$\times$ cost asymmetry, comparing raw miss-inclusive throughput can reward cache-miss recomputation (``miss arbitrage''). To report a value-normalized serving yield free of miss arbitrage, we weight each run's input and output throughput using its \emph{theoretical} prefix hit rate rather than measured hits: $\text{Yield} \propto \text{In}{\cdot}\text{TheoHit}{\cdot}P_{\text{hit}} + \text{In}{\cdot}(1{-}\text{TheoHit}){\cdot}P_{\text{miss}} + \text{Out}{\cdot}P_{\text{out}}$. We lead with GLM-5's native pricing kernel ($1{:}5{:}20$) and extend across DeepSeek-V3.2 ($1{:}10{:}15$), Claude Sonnet 4/4.5 ($1{:}10{:}50$), and OpenAI GPT-5 ($1{:}10{:}80$) schedules for cross-model sensitivity (Figure~\ref{fig:agentx-900s}(c)). Across these schedules, PD Next ($C{=}112$) delivers 1.41$\times$--1.51$\times$ the pricing-weighted yield of \texttt{1P1D (P=DP4+CA)} ($C{=}60$), 1.62$\times$--1.75$\times$ of \texttt{1P1D (flashmla\_kv)} ($C{=}52$), 2.50$\times$--2.60$\times$ of hardened \texttt{Local-KV AFD} ($C{=}28$), and 2.71$\times$--3.44$\times$ of the remaining four baselines. Even after normalizing for the 1.06\,pp theoretical-hit difference caused by more cold sessions entering the 900\,s window at $C{=}112$ vs.\ $C{=}60$ (evaluating both at matched $\text{TheoHit}{=}96.72\%$), PD Next retains 1.35$\times$--1.44$\times$ higher weighted yield over \texttt{1P1D (DP4+CA)} (1.37$\times$ GLM-5, 1.35$\times$ DS-V3.2, 1.40$\times$ Sonnet, 1.44$\times$ GPT-5). Across the four kernels, the yield gain rises from 1.41$\times$ on GLM-5 (13.5\% output share) and 1.44$\times$ on DeepSeek-V3.2 (9.0\% output share, 10$\times$ miss-to-hit weight) to 1.48$\times$ on Claude Sonnet (24.7\% output share) and 1.51$\times$ on GPT-5 (34.4\% output share).

\subsection{Controlled Pure-HBM PD Next vs.\ Host-Cached Baselines}
\label{sec:eval-e2e}

\begin{figure*}[t]
\centering
\includegraphics[width=\textwidth]{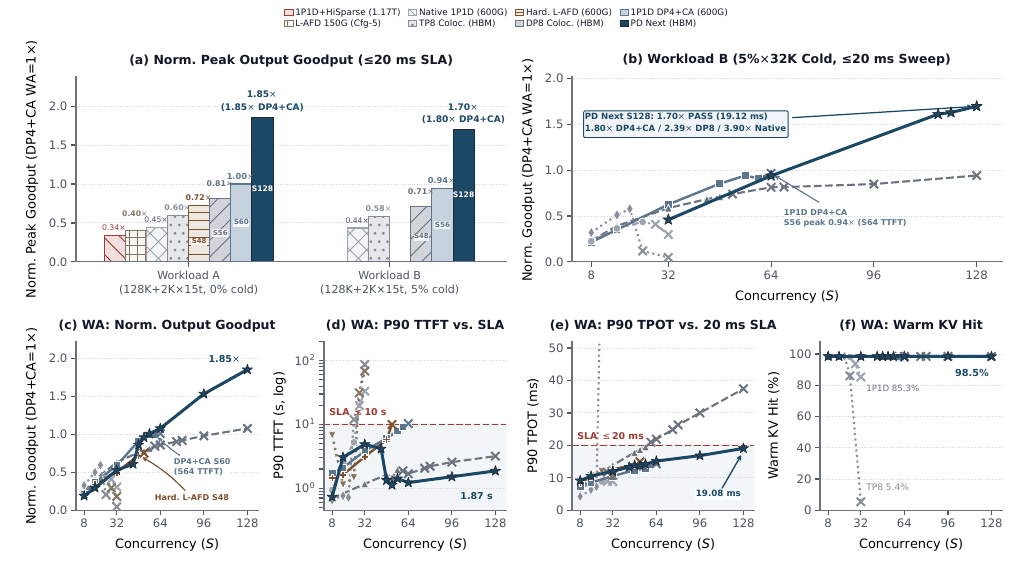}
\caption{\textbf{Normalized peak SLA-compliant goodput and pure-HBM sweeps across Workloads A and B (8-GPU enterprise node, GLM-5.3 NVFP4, real EAGLE-3; P90 TTFT $\le$10\,s, TPOT $\le$20\,ms).} (a) Normalized to the strongest WA baseline (\texttt{1P1D DP4+CA} WA $S{=}60 = 1.00\times$): with no host KV cache, PD Next reaches 1.85$\times$ (WA, 19.08\,ms; 1.85$\times$--5.46$\times$ over seven baselines including 600\,GB \texttt{1P1D DP4+CA}, DP8, and 600\,GB Hardened L-AFD) and 1.70$\times$ (WB, 19.12\,ms; 1.80$\times$--3.90$\times$ over four baselines including \texttt{1P1D DP4+CA}'s 0.94$\times$ peak at $S{=}56$). (b)--(f) Full concurrency sweeps showing normalized goodput, exact P90 TTFT, P90 TPOT, and warm KV hit rates.}
\label{fig:e2e-wa}
\end{figure*}

To isolate pure-HBM capacity inversion (no host KV cache), real unpinned EAGLE-3 acceptance, and single-variable architectural attribution, we benchmark eight systems (plus D-side pure-HBM control \texttt{1P1D-PureHBM} [\texttt{Cfg-H0}]; Appendix Table~\ref{tab:configs}) on two controlled 128K-prefix, 15-turn workloads: \emph{128K-Steady (WA)} (\texttt{0\% cold}) and \emph{128K-ColdBurst (WB)} (\texttt{5\%$\times$32K cold}). Metrics cover the \emph{business window} (Turn 3 onset to first session completion, inter-turn think time $T_{\text{think}}{=}3.8$\,s). We compare PD Next (\texttt{Cfg-6}, \texttt{2P2D4F}, DP2 P, no host KV cache, 23.68M-token pool) against seven baselines: DP8 and TP8 colocation (\texttt{Cfg-1/2}, no host KV cache), Native 1P1D (\texttt{Cfg-3}, 600\,GB P HiCache), and symmetric \texttt{1P1D (DP4+CA)} (\texttt{Cfg-3b}, \texttt{4P DP4+CA} + \texttt{4D DP4}, 600\,GB DP4-sharded P HiCache on identical \texttt{TRT-LLM} kernels). The matrix also includes \texttt{1P1D+HiSparse} (\texttt{Cfg-H}, 1.17\,TB RAM, \texttt{flashmla\_kv}) with its same-backend D-side pure-HBM control \texttt{1P1D-PureHBM} (\texttt{Cfg-H0}), \texttt{Local-KV 150G} (\texttt{Cfg-5}), and \emph{Hardened Local-KV} (\texttt{Cfg-5b}, with \texttt{2P DP2}, 600\,GB write-back P HiCache, \texttt{2D DP2}, and \texttt{4F}). Both \texttt{Local-KV 150G (Cfg-5)} and \texttt{Hardened Local-KV (Cfg-5b)} share the same preemptive \texttt{4F TRT-MoE} engine as PD Next (with \texttt{Hardened Local-KV} also matching \texttt{2P DP2}). However, they retain disjoint P/D KV spaces, P-side host HiCache, and P/D handshakes without PD Next's unified KV pool or dual-microbatch P/F overlap (isolated individually in Section~\ref{sec:eval-ablation}). PD Next runs DP2 on 2P because dual-microbatch overlap hides Prefill compute without CP communication. WA/WB pass labels use latency thresholds alone. All passing runs complete with zero failures (except TP8's 1--2 transient timeouts at $S{=}16$--$20$), and repeated internal runs show $<$0.2\% output-throughput variance. AgentX additionally requires zero failures.

\textbf{No Host KV Cache vs.\ 150\,GB--1.17\,TB Offload.}
Figure~\ref{fig:e2e-wa} summarizes peak SLA-compliant normalized goodput (anchored to the strongest 128K-Steady baseline, \texttt{1P1D DP4+CA} WA $S{=}60 = 1.00\times$) across both workloads. On 128K-Steady (WA) at $S{=}128$, PD Next reaches 1.85$\times$ normalized output goodput with 1.87\,s P90 TTFT, 19.08\,ms P90 TPOT (0.92\,ms margin below 20\,ms), and 98.47\% prefix hit rate. This beats \texttt{1P1D (DP4+CA)} ($S{=}60$, 1.00$\times$, 600\,GB RAM) by 1.85$\times$ (2.13$\times$ concurrency), DP8 ($S{=}56$, 0.81$\times$) by 2.28$\times$, and Hardened Local-KV (\texttt{Cfg-5b}, $S{=}48$, 0.72$\times$, 600\,GB RAM) by 2.56$\times$ (2.45$\times$ vs.\ $S{=}52$). Against the remaining baselines, it leads TP8 ($S{=}20$, 0.60$\times$) by 3.11$\times$, Native 1P1D ($S{=}24$, 0.45$\times$) by 4.15$\times$, Local-KV 150G (\texttt{Cfg-5}, $S{=}24$, 0.40$\times$) by 4.59$\times$, and 1P1D+HiSparse (\texttt{Cfg-H}, $S{=}24$, 0.34$\times$) by 5.46$\times$.

On 128K-ColdBurst (WB, 5\%$\times$32K cold bursts), PD Next clears all five sweep points up to $S{=}128$ at 1.70$\times$ normalized output goodput (3.48\,s TTFT, 19.12\,ms TPOT, 98.46\% warm hit). It beats \texttt{1P1D (DP4+CA)} ($S{=}56$ peak 0.94$\times$; passing up to $S{=}60$ at 0.91$\times$) by 1.80$\times$ (1.87$\times$ vs.\ $S{=}60$, 2.13$\times$ concurrency), DP8 ($S{=}48$, 0.71$\times$) by 2.39$\times$, TP8 ($S{=}20$, 0.58$\times$) by 2.93$\times$, and Native 1P1D ($S{=}24$, 0.44$\times$) by 3.90$\times$. Because the business window begins at the earliest Turn-3 arrival, trailing Turn-0 128K prefills transiently lift WA P90 TTFT to 3.06--4.88\,s at $S{=}16$--$44$. Isolating warm turns (Turns 5--15) removes this bump completely (712.8\,ms at $S{=}8$ to 1,813--1,890\,ms at $S{=}128$). Across all $S$, steady-vs.-business P90 TPOT deltas remain $\le$0.32\,ms ($\le$0.06\,ms for $S{\ge}52$).

\begin{figure*}[t]
\centering
\includegraphics[width=0.98\textwidth]{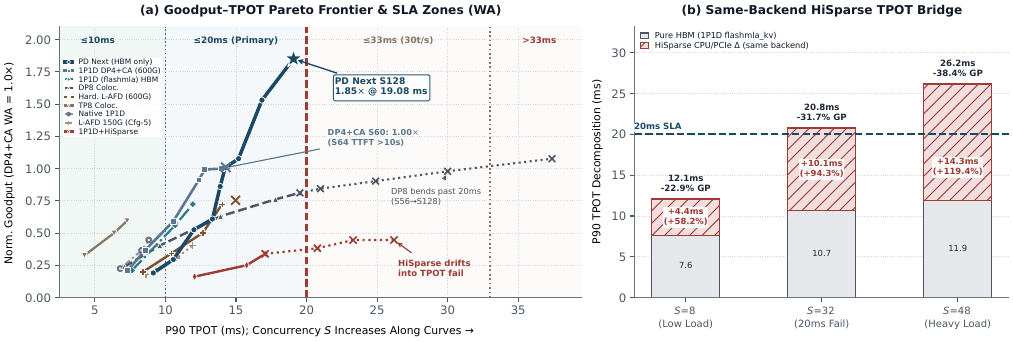}
\caption{\textbf{Normalized Goodput--TPOT Pareto frontier and same-backend HiSparse attribution (WA, 8-GPU enterprise node, GLM-5.3 NVFP4).} (a) Sweeps ($S{=}8\to 128$, normalized to \texttt{1P1D DP4+CA} WA $S{=}60 = 1.00\times$): PD Next leads at $\le$20/33\,ms (1.85$\times$ at 19.08\,ms), \texttt{1P1D DP4+CA} hits its $S{=}64$ TTFT wall after 1.00$\times$ ($S{=}60$), DP8 crosses 20\,ms, Native 1P1D and Hardened L-AFD hit TTFT or HBM limits, and 1P1D+HiSparse shifts right relative to same-backend pure-HBM \texttt{Cfg-H0}. (b) Same-backend (\texttt{flashmla\_kv}) TPOT bridge (\texttt{Cfg-H0}$\to$\texttt{Cfg-H}): enabling D-side CPU HiSparse adds $+4.44$ to $+14.26$\,ms ($+58.2\%$ to $+119.4\%$) TPOT and cuts $S{=}48$ goodput by 38.4\% (Appendix Figure~\ref{fig:cpu}).}
\label{fig:pareto-hisparse}
\end{figure*}

\textbf{Failure Attribution and HiSparse Decoupling.}
Figure~\ref{fig:pareto-hisparse}(a) isolates each baseline's bottleneck. \emph{TP8} exhausts HBM past $S{=}20$ (Eq.~\eqref{eq:caploss}, $r_{\text{kv}}{=}8$); hit rate drops to 5.4\%, amplifying Prefill compute via Proposition~\ref{prop:evict} (Eq.~\eqref{eq:amplify}) and pushing TTFT to 85--87\,s at $S{=}32$. \emph{DP8} maintains a 98.5\% hit rate, yet crosses 20\,ms TPOT at $S{=}60$ (WA) and $S{=}52$ (WB) under Prefill stalls (Eq.~\eqref{eq:pause}), climbing to 37--46\,ms at $S{=}128$. \emph{Native 1P1D} overflows its 4$\times$-replicated P-side HiCache at $S{=}28$ (Eq.~\eqref{eq:amplify}, TTFT 20--37\,s). \emph{\texttt{1P1D (DP4+CA)}} last meets the 10\,s TTFT target at 60 and first exceeds it at 64 in the main window across WA (600\,GB L2), WB (600\,GB L2), and AgentX (1,000\,GiB L2). Although DP4 sharding keeps zero HiCache drops (98.06\% warm hit), 4D HBM saturation (peaking at 96\%--99.4\%, with WB L2 at 94.2\%, sharded $M_{\text{frag/dup,KV}}$ in Eq.~\eqref{eq:caploss}) triggers D$\to$P admission backpressure. P/D RDMA handshakes, 600\,GB P HiCache PCIe round-trips, isolated per-rank DP4 session pinning, and lack of Dual-MB P/F overlap compound this pressure. Together they inflate $T_{\text{queue}}(S)$ (Eq.~\eqref{eq:capacity}) and raise the total P queue to 56--60 on WA and 60--69 on WB (cf.\ AgentX \texttt{P Queue Max} 47/41 in Appendix Table~\ref{tab:agentx-peaks}). Thus 4P \texttt{1P1D (DP4+CA)} breaches TTFT at $S{=}64$ (10.32\,s WA; Turns 5--15 10.74\,s; 11.17\,s WB, with Turns 5--15 already 10.05\,s at $S{=}60$). By contrast, 2P PD Next sustains 1.87\,s at $S{=}128$ via backpressure-free unified HBM and zero-copy cross-turn reuse.

On \texttt{2P2D4F}, Local-KV 150G (\texttt{Cfg-5}) stalls at $S{=}24$ (0.40$\times$): its write-through L2 cache (3.30M tokens $<$ 4.19M L1) evicts at $S{=}28$, pushing TTFT from 1.46 to 68.72\,s. Even when hardened to \texttt{2P DP2} plus 600\,GB write-back (Hardened Local-KV [\texttt{Cfg-5b}]), passing concurrency stops at $S{=}48$ (0.72$\times$ at 14.01\,ms, 2D HBM at 89\%/84\%). A clean $S{=}52$ run edges past 10\,s TTFT (0.75$\times$ at 14.97\,ms, 10.01\,s TTFT, 2D at 89\%/90\%). At $S{=}56$, Turn 12 hits the 2D HBM limit (0.99/0.99 utilization, 386/627 free pages), even though 2P holds a 91.5\% all-turn hit rate and more than half of the unified pool's potential capacity sits stranded on 4F. Because Hardened Local-KV keeps resident multi-turn sessions on 2D HBM without cross-GPU borrowing, it collides directly with the 2D HBM ceiling at $S{=}56$. The 2.45$\times$--2.56$\times$ speedup over Hardened Local-KV combines three end-to-end gains: unified pooling removes the $S{=}56$ 2D HBM wall predicted by Corollary~\ref{cor:inversion}, eliminating P/D handshakes and CPU HiCache PCIe queuing removes the $S{=}52$ 10\,s TTFT breach, and dual-microbatch P/F overlap sustains high Prefill throughput. Adding 573\,GB of D-side CPU HiSparse on 1P1D (\texttt{1P1D+HiSparse} [\texttt{Cfg-H}], 1.17\,TB RAM, zero OOM) keeps a 98.06\% hit rate (TTFT $\le$2.67\,s) but crosses 20\,ms TPOT at $S{=}32$ (26.20\,ms at $S{=}48$). Comparing \texttt{1P1D+HiSparse (Cfg-H)} against its same-backend D-side pure-HBM control \texttt{1P1D-PureHBM (Cfg-H0)} (\texttt{flashmla\_kv}, HiSparse OFF; partitioned 600\,GB P host cache keeping 98.06\% hit and 3.66\,s P90 TTFT at $S{=}48$; Figure~\ref{fig:pareto-hisparse}(b), Appendix Figure~\ref{fig:cpu}) isolates CPU offloading cleanly. On identical kernels, enabling D-side HiSparse inflates $S{=}48$ TPOT from 11.94 to 26.20\,ms ($+$14.26\,ms / $+$119.4\%) and cuts goodput by 38.4\% ($0.72\times\to 0.45\times$).

\subsection{Ablations, Preemption, Scaling, and Model Validation}
\label{sec:eval-ablation}

\begin{figure*}[t]
\centering
\includegraphics[width=\textwidth]{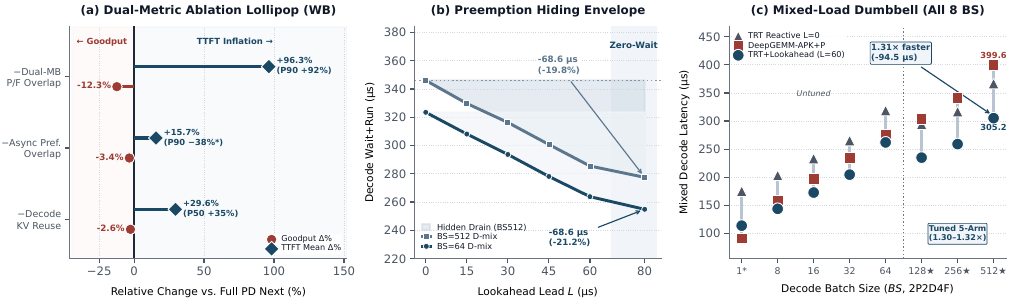}
\caption{\textbf{Mechanism ablations and lookahead preemption (\texttt{2P2D4F}, GLM-5.3 NVFP4).} (a) Controlled WB ($S{=}128$) single-variable relative ablation lollipop ($^\ast$cold-burst cadence). (b) Shaded savings ($L_{\text{LA}}{=}0\to 80\,\mu$s) showing near-$1{:}1$ wait hiding. (c) 8-BS dumbbell at $L_{\text{LA}}{=}60\,\mu$s vs.\ $L_{\text{LA}}{=}0$ and APK+P ($1^\ast$: 4-tok TRT bucket; $^\star$tuned 5-arm $BS{=}128$--$512$: 1.30$\times$--1.32$\times$; untuned default tactics at $BS{=}1$--$64$).}
\label{fig:ablation-preempt}
\end{figure*}

\textbf{1. Single-Variable Ablation and Lookahead Preemption.}
Figure~\ref{fig:ablation-preempt}(a) reports controlled single-variable ablations on WB at $S{=}128$ using a separate matched-instrumentation profiling build (0 failures, matched warmup and cache flush across all four arms, P90 TPOT 20.39--20.88\,ms, baseline 0.93$\times$ of the uninstrumented WB peak) to isolate relative per-mechanism deltas. Removing Dual-MB P/F Overlap (which realizes Proposition~\ref{prop:coexist}) degrades performance most ($-12.3\%$ output goodput; mean and P90 TTFT rise by $+96.3\%$ and $+91.7\%$). Removing Async Prefetch costs $-3.4\%$ goodput and $+15.7\%$ mean TTFT (the lower $-37.8\%$ P90 reflects slower prefill intake shifting when the 5\% cold bursts fall relative to the Turn-3 window), and removing Decode KV Reuse costs $-2.6\%$ goodput ($+29.6\%$ mean / $+35.1\%$ P50 TTFT from recomputing prior-turn outputs). All instrumented arms exceed 20\,ms and support relative cost comparisons only.

Sweeping lookahead $L_{\text{LA}}{=}0\to 80\,\mu$s under full Prefill (Figure~\ref{fig:ablation-preempt}(b)--(c)) hides Decode wait near $1{:}1$ up to 68.6\,$\mu$s ($323.5\to 254.9\,\mu$s at $BS{=}64$; $346.0\to 277.5\,\mu$s at $BS{=}512$). Mixed Prefill stays within $-1.9\%$ to $+0.4\%$ of solo latency. With tuned tactics across production batches ($BS{=}128$--$512$, $L_{\text{LA}}{=}60\,\mu$s), TRT+Lookahead beats APK+P at these batch sizes by 1.30$\times$--1.32$\times$ (234.8/259.0/305.2 vs.\ 304.2/341.5/399.6\,$\mu$s; 46\%--56\% from the TRT kernel and 44\%--54\% from net Lookahead hiding; matched P-solo 5.381 vs.\ 5.630\,ms, mixed P $\le{+}0.2\%$). Because $L_{\text{LA}}{=}60\,\mu$s pre-triggering also overlaps graph-launch and activation lead-in ahead of \texttt{INPUT\_READY}, mixed TRT+Lookahead runs $\approx$28\,$\mu$s below the non-lookahead \texttt{2P2D4F} D-only reference $B0$ (262.2/288.2/334.8\,$\mu$s; Appendix Figure~\ref{fig:moe-backends}). At smaller batches ($BS{=}8$--$64$), it leads by 1.05$\times$--1.15$\times$, while at $BS{=}1$ the minimum 4-tok TRT bucket trails 1-row APK (113.7 vs.\ 90.9\,$\mu$s). Across the full 78-layer serving loop (Appendix Figure~\ref{fig:app-extra}(b)), concurrent fixed-foreground 128K Prefill adds only $+0.39\%$--$+3.55\%$ P50 Decode step perturbation (up to $+4.77\%$ under 64K cold-miss, keeping $\epsilon_{\text{handoff}}$ small in Proposition~\ref{prop:coexist}). Single-layer microbenchmarks recover $68.6$--$94.5\,\mu$s/layer ($68.6\,\mu$s from lookahead hiding alone at $L_{\text{LA}}{=}80\,\mu$s, and $69.4$--$94.5\,\mu$s combined TRT+Lookahead advantage over APK+P across $BS{=}128$--$512$). Under additive 75-layer scaling via Eq.~\eqref{eq:tpot50} ($v_{\text{acc}}{\approx}3.54$), this corresponds to $\approx 1.45$--$2.00$\,ms/tok of projected TPOT headroom. That headroom matters directly when 128K-Steady and 128K-ColdBurst sit within 0.88--0.92\,ms of the 20\,ms ceiling at $S{=}128$ (19.08--19.12\,ms; scope noted in Section~\ref{sec:conclusion}).

\textbf{Spatial SM Partitioning (CUDA Green Contexts) vs.\ Full-GPU Preemption.}
To test whether hardware SM partitioning can substitute for time-multiplexed preemption on shared FFN GPUs, we run an isolated matched-SM-budget single-GPU Layer-3 replay on the same GLM-5.3 NVFP4 skewed routing traces (identical TRT-LLM Decode and DeepGEMM Prefill kernels, CUDA Graph ON across all 18 points with exhaustive per-split tactic tuning across 584--1,200 tactics, and zero host launch bubbles; Appendix Figure~\ref{fig:green-ctx} and Table~\ref{tab:green-ctx}). Rather than building a custom end-to-end Green-Contexts serving engine, which risks strawman scheduler or runtime overheads, this zero-bubble layer replay measures F-GPU contention for the tested splits, kernels and routing traces. It provides an optimistic performance envelope for Green Contexts, since any full serving engine incurs at least these HBM/L2 and SM-idling penalties plus cross-rank coordination overhead. Under 100\% concurrent wave overlap (A1, $BS{=}128/256/512$), static CUDA Green Context splits span Prefill-heavy (\texttt{78\%/22\%}, \texttt{67\%/33\%}), balanced (\texttt{50\%/50\%}), and Decode-heavy (\texttt{28\%/72\%}, \texttt{22\%/78\%}) P/D shares of the matched SM budget. All splits still suffer severe shared HBM, L2, and on-chip interconnect contention: they inflate Decode P50 by $+12.5\%$--$+32.3\%$ above same-SM solo execution and cut Prefill throughput to $0.16\times$--$0.46\times$ on Decode-heavy and balanced splits relative to 100\%-SM solo. By contrast, full-GPU time-multiplexed preemption incurs only $+5.5\%$--$+9.8\%$ wave-to-wave L2 eviction, with Prefill latency within $-1.1\%$ to $-0.06\%$. We also run a 2,000-step 4-phase asynchronous replay extracted from AgentX $C{=}112$ (A2: 6.78M Prefill tokens, 241 phase transitions, measuring full wall-clock makespan and effective Prefill throughput including all preemption pauses). Prefill-heavy and balanced static splits (\texttt{78\%/22\%}--\texttt{50\%/50\%}) waste 23.2\%--32.9\% of SM capacity and elevate Decode P90 by 1.37$\times$--2.37$\times$ (234.8--406.5 vs.\ 171.8\,$\mu$s). Via Eq.~\eqref{eq:tpot50} at 75 MoE layers and $v_{\text{acc}}{=}3.55$, this adds $+1.33$--$+4.96$\,ms/tok and would put WA $S{=}128$ above 20\,ms under linear extrapolation. Conversely, giving Decode $>$50\% of SMs (\texttt{28\%/72\%} and \texttt{22\%/78\%}) keeps Decode P90 at 197.6 / 183.6\,$\mu$s (still above PD Next's 171.8\,$\mu$s) only by starving Prefill. That inflates total makespan by $+87.4\%$ / $+133.7\%$ (1,589.1 / 1,981.9 vs.\ 848.2\,ms), cuts effective Prefill throughput to 0.53$\times$ / 0.43$\times$, and leaves 56.5\% / 64.6\% of SM capacity idle. Even dynamically reconfigurable \texttt{Reconfig\_GC} (241 phase switches incurring 7.10\,ms GPU drain plus 616.5\,ms cumulative host stream-sync wait) still spikes to 410.9\,$\mu$s P90 and 433.4\,$\mu$s P99 (2.39$\times$ / 2.52$\times$, $+5.05$\,ms/tok) during cold Prefill bursts. PD Next's full-GPU preemption achieves 0.0\% idle SM waste, the lowest Decode tail latency (159.4/171.8/172.2\,$\mu$s P50/P90/P99), the shortest makespan (848.2\,ms vs.\ 861.2--1,981.9\,ms), and the highest effective Prefill throughput (1.00$\times$ vs.\ 0.43$\times$--0.98$\times$).

\begin{figure*}[t]
\centering
\includegraphics[width=0.98\textwidth]{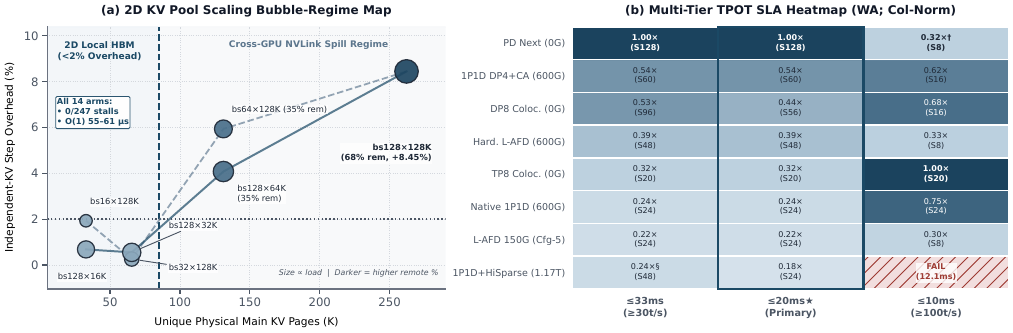}
\caption{\textbf{Global KV Pool 2D physical scaling and multi-tier TPOT SLA operating envelope (8-GPU enterprise node, GLM-5.3 NVFP4).} (a) 14-arm bubble-regime map (7 workload pairs $\times$ 2 arms [Shared-120K vs.\ Independent-128K] = 14 arms; bubbles plot Independent-KV overhead): local HBM stays $<2\%$ overhead; remote NVLink spill scales smoothly to $+8.45\%$--$+8.81\%$ with 0/247 stalls and $O(1)$ lookup. (b) Column-normalized WA SLA heatmap ($\le$33/20/10\,ms, TTFT $\le$10\,s; each cell shows throughput normalized to that tier's peak and max passing concurrency; $^\dagger$\texttt{2P2D4F} sits at 10.56\,ms at $S{=}16$, projecting to \texttt{2P6D8F}; $^\S$1P1D+HiSparse sweep capped at $S{=}48$).}
\label{fig:kvpool-2d}
\end{figure*}

\textbf{2. Global KV Pool 2D Scaling (14 Arms) and Interconnects.}
Across 14 arms, we pair Shared-120K (20.2K pages) against Independent-128K (262K unique pages, a $12.96\times$ working-set expansion with 67.6\% remote NVLink; Figure~\ref{fig:kvpool-2d}(a)). Every arm records 0/247 stalls and $O(1)$ lookup at 55--61\,$\mu$s ($<$0.1\% per step). Local 2D shards ($\approx$85K pages) incur $<$2\% overhead ($+0.26\%$--$+1.93\%$). Remote NVLink spill rises to $+4.08\%$--$+5.94\%$ at $\approx 35\%$ remote pages and $+8.45\%$--$+8.81\%$ ($57.02\to 62.04$\,ms) at 67.6\% remote. On Prefill (8K--900K, Appendix Figure~\ref{fig:prefill-ic}(a)), Cold Miss overhead is $+1.20\%$ at 128K and $+0.070\%$ at 900K, with Warm Hit latency at 310--520\,ms. Across nodes (Appendix Figure~\ref{fig:prefill-ic}(b)), cross-node RDMA transfer latency exceeds intra-node NVLink M1 by 3.86$\times$--4.23$\times$ at 6\,MB (6.49$\times$ for M3/M1 at 96\,MB) and M2 by 5.62$\times$--7.13$\times$ at 96\,MB.

\textbf{3. Multi-Tier SLA, Short-Context Trade-Off, and Out-of-Sample Model Validation.}
Unlike legacy 50--200\,ms SLAs~\citep{hexgen3,expertplex,mooncake,megascale,distserve,sarathiserve}, 2026 benchmarks~\citep{agentx2026} sweep 50, 33, 20, and 10\,ms tiers (Figure~\ref{fig:kvpool-2d}(b)). At 33 and 20\,ms, PD Next leads at $S{=}128$ (1.00$\times$ tier peak; $1.85\times$ over \texttt{1P1D DP4+CA}; $S_{\text{slot}}{=}128$ reflects pre-allocated $B_{\text{hot}}$ and CUDA-Graph capture bounds, so the $\le$33\,ms margin is conservative), and its margin over DP8 widens from $1.89\times$ to $2.28\times$. At 10\,ms, single-node \texttt{2P2D4F} drops to $S{=}8$ (0.32$\times$ of TP8's 10\,ms peak; $S{=}16$ sits at 10.56\,ms). Reaching $\le$10\,ms at high goodput projects analytically from measured single-node operator and NVLink parameters to coherent Decode-rich scale-up supernodes (e.g., \texttt{2P6D8F}~\citep{fastafd}, Appendix Table~\ref{tab:theory-val}), which reclaim all 8F HBM into a unified KV pool rather than incurring the linear F-GPU waste of non-pooled AFD~\citep{expertplex} (Section~\ref{sec:conclusion}). Under non-binding KV capacity (8K/1K, $S{=}64$, Appendix Figure~\ref{fig:app-extra}(c)), 2D trails 4D DP4 by 29.3\% (0.71$\times$ relative output throughput). Moderate-weight models (such as GLM-5.3 NVFP4, relative to 2T--3T MoEs) can route short bursts to 4-GPU replicas (Appendix Figure~\ref{fig:routing}), whereas 1T--3T MoEs preclude such small replicas. The 10\,ms reference is the latency-qualified TP8 peak. This comparison does not apply the AgentX zero-failure filter.

\begin{figure*}[t]
\centering
\includegraphics[width=0.96\textwidth]{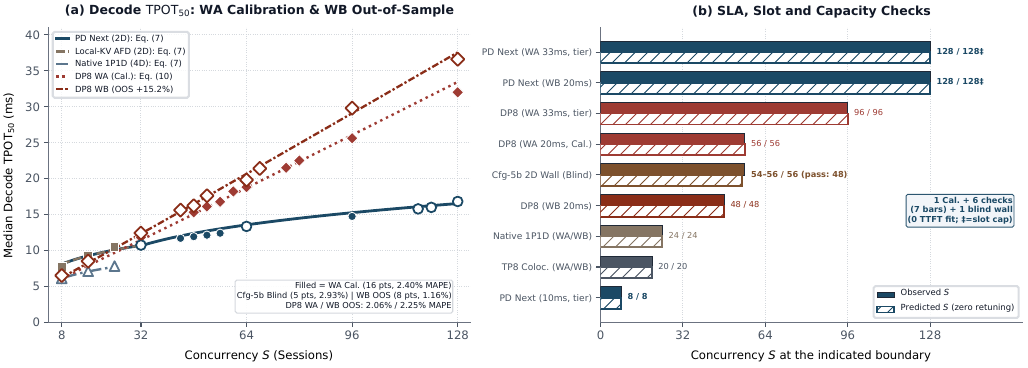}
\caption{\textbf{Zero-retuning checks of Decode $\text{TPOT}_{50}$ and concurrency boundaries (GLM-5.3 NVFP4, 8-GPU enterprise node).} (a) Decode $\text{TPOT}_{50}$ across all pre-eviction sweep points: filled markers denote WA calibration excluding \texttt{Cfg-5b} and \texttt{Cfg-3b} (16 isolated-Decode points, 2.40\% MAPE; 12 DP8 WA points via Eq.~\eqref{eq:dp8quad}, 2.06\% MAPE); zero-retuning out-of-sample checks cover all 5 blind \texttt{Cfg-5b} points (2.93\% MAPE), all 8 unseen Workload B isolated-Decode points (hollow markers, 1.16\% MAPE), and all 10 DP8 WB points via first-principles $+15.2\%$ cold-burst scaling (2.25\% MAPE); 14 additional blind \texttt{Cfg-3b} WA/WB out-of-sample (OOS) points (6.29\% / 7.28\% MAPE; last passing at $S{=}60$ in the main window, first exceeding the TTFT target at 64) are reported in text. (b) Predicted and observed concurrency at distinct boundaries across 1 WA calibration anchor (\texttt{DP8 WA}), 6 workload and SLA checks without refitting with direct per-request $\text{TPOT}_{50}$ or capacity verification (plotted as 7 system bars; $^\ddagger$2 hitting the configured engine slot cap $S_{\text{slot}}{=}128$), and 1 first-principles blind 2D HBM wall check (\texttt{Cfg-5b} at $S{=}56$; SLA pass $S{=}48$), with zero TTFT fitting (Appendix Tables~\ref{tab:theory-params}--\ref{tab:theory-val}, which also list a separate 8K short-context throughput boundary check).}
\label{fig:model-val}
\end{figure*}

We fit $(t_{D,0},c_D)$ on 16 isolated-Decode WA points and $\tau_{\text{int,WA}}$ on 12 separate DP8 WA points. We estimate $\eta_{90}(\pi)$ by architecture class on WA. Calibration excludes \texttt{Cfg-5b} and \texttt{Cfg-3b} (2.40\% MAPE across all 16 SLA-passing points; 2.06\% across all 12 DP8 WA points; Appendix~\ref{app:theory}, Figure~\ref{fig:model-val}(a), Table~\ref{tab:theory-params}). Without retuning, the model predicts all 5 blind Hardened Local-KV (\texttt{Cfg-5b}) points within 2.93\% MAPE and all 14 unseen \texttt{1P1D (DP4+CA)} (\texttt{Cfg-3b}) WA/WB points within 6.29\% / 7.28\% MAPE. On unseen 128K-ColdBurst (WB), it predicts all 8 isolated-Decode points within 1.16\% MAPE and all 10 DP8 points within 2.25\% MAPE, matching the exact $S{=}48{\to}52$ cutoff. With zero TTFT fitting, it matches 1 WA calibration anchor, 6 workload and SLA checks without refitting with direct per-request $\text{TPOT}_{50}$ or capacity verification (2 hitting the configured $S_{\text{slot}}{=}128$ cap), the blind Hardened Local-KV (\texttt{Cfg-5b}) 2D HBM wall, and a separate 8K short-context throughput boundary check (Figure~\ref{fig:model-val}(b), Appendix Table~\ref{tab:theory-val}). Specifically, it matches unseen 128K-ColdBurst ($S^\star{=}128$ at 19.00\,ms predicted vs.\ 19.12\,ms measured), the 33/10\,ms SLA tiers, and Hardened Local-KV's $S_{\text{cap}}{=}54$--$56$ 2D HBM wall ($S{=}52$ TPOT$_{50}$ 11.95 vs.\ 11.96\,ms, TPOT$_{90}$ 13.74 vs.\ 14.97\,ms). Across all 15 pure-HBM PD Next runs, measured $v_{\text{acc}}$ spans $3.491$--$3.553$ ($S{=}128$ peaks $3.534$--$3.542$, $<$0.5\% from 3.55) and $\eta_{90}$ spans $1.114$--$1.169$ ($S{=}128$ peaks $1.138$ on WB and $1.149$ on WA).

\subsection{Cross-Model Generalization: 1.6T Weight-Bound Hybrid Sparse MoE}
\label{sec:eval-dsv4}

\begin{figure*}[t]
\centering
\includegraphics[width=\textwidth]{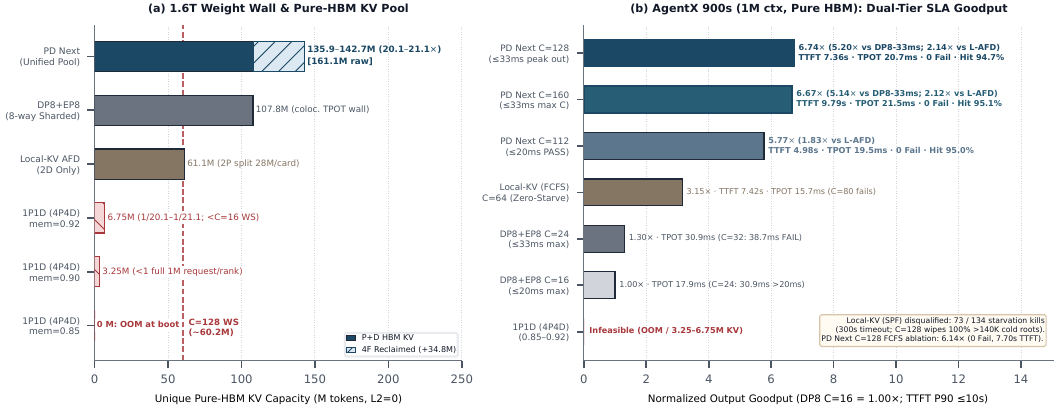}
\caption{\textbf{Cross-model generalization on 1.6T DeepSeek-V4-Pro NVFP4 (61L hybrid \texttt{C4+C128+SWA}, 1M context, pure HBM \texttt{L2=0}, official 900\,s AgentX replay at matched $v_{\text{acc}}{=}3.55$).} (a) Unique pure-HBM KV capacity across four architectures: duplicating 1.6T weights leaves \texttt{1P1D (4P4D)} at 0\,M (OOM at 0.85) or 3.25M--6.75M even at 0.90--0.92, whereas PD Next's unified VMM pool exposes 135.9M--142.7M online (161.1M raw, with 34.8M reclaimed from 4F). (b) Normalized output goodput (\texttt{DP8+EP8} $C{=}16 = 1.00\times$) under strict P90 TTFT $\le$10\,s across both strict ($\le$20\,ms) and standard ($\le$33\,ms) AgentX TPOT tiers (full concurrency sweep and \texttt{FCFS} ablation in Appendix Table~\ref{tab:dsv4-agentx}).}
\label{fig:dsv4-agentx}
\end{figure*}

To test whether PD Next generalizes beyond KV-bound models, we evaluate \textbf{DeepSeek-V4-Pro NVFP4} (1.6T total parameters, 61 MoE layers, $E{=}384$, $k_{\text{act}}{=}6$, hybrid \texttt{30$\times$C4 + 31$\times$C128 + SWA128} sparse attention, 1M context, FP8 KV, 256-token pages) on the identical 8-GPU enterprise node. All surviving arms run the official 900\,s AgentX replay in pure HBM (\texttt{L2=0}), with identical \texttt{EAGLE3} at verified $v_{\text{acc}}{=}3.55$, uniform 8-worker tokenization, and \texttt{-{}-swa-full-tokens-ratio 0.015} (Figure~\ref{fig:dsv4-agentx}, Appendix Table~\ref{tab:dsv4-agentx}). DeepSeek-V4-Pro occupies the orthogonal \emph{weight-bound, ultra-compressed-KV} regime of Corollary~\ref{cor:inversion}: its routed expert footprint is $2.14\times$ larger than GLM-5.3 ($N_F M_{\text{gpu}}/W_F < 2.30$), while its hybrid sparse KV is $\approx 5\times$--$9\times$ more compact per token. Across four architectures under strict P90 TTFT $\le$10\,s and zero starvation, three distinct walls emerge:

\begin{enumerate}
\item \textbf{Weight-Duplication Wall (\texttt{1P1D 4P4D}):} Replicating 1.6T weights across P and D ($\Delta S_{\text{wt}}$ in Eq.~\eqref{eq:caploss}) consumes 86.9\% of physical HBM per GPU (87.9\% of allocatable HBM) and causes an immediate boot OOM at default \texttt{-{}-mem-fraction-static=0.85}. Even pushed aggressively to 0.90 and 0.92, aggregate 4D KV capacity is only 3.25M and 6.75M tokens (0.81M and 1.69M per DP rank, or 1/41.8--1/43.9 and 1/20.1--1/21.1 of PD Next's 135.9M--142.7M online pure-HBM pool, with 161.1M raw and 34.8M reclaimed from 4F). At 0.90, a single rank cannot fit even one 1M-context request, and at 0.92 aggregate 4D KV falls below half of the $C{=}16$ working set. Thus 8-GPU \texttt{1P1D} is infeasible.
\item \textbf{Colocation Interference Wall (\texttt{DP8+EP8}):} 8-way sharding fits weights cleanly (107.8M sharded KV) and enjoys lighter per-GPU weight reads at low load (9.61\,ms P50 at $C{=}16$). However, co-executed Prefill interference (Eq.~\eqref{eq:pause}) breaks Decode SLA: P90 TPOT jumps from 17.94\,ms at $C{=}16$ (its sole $\le$20\,ms passing point, $1.00\times$ baseline) to 30.85\,ms at $C{=}24$ (its $\le$33\,ms ceiling, $1.30\times$ output). At $C{=}32$--$48$, P90 TPOT climbs to 38.73--46.72\,ms and misses both standard AgentX tiers.
\item \textbf{Local-KV Fragmentation \& Rank-Sticky Scheduling Dilemma (\texttt{Local-KV AFD 2P2D4F}):} Housing a single expert copy on 4F resolves the boot OOM and P/D interference (keeping P90 TPOT $<$20\,ms through $C{=}112$). Yet disjoint local pools match Section~\ref{sec:bg-models}'s P-pool fragmentation analysis beyond Corollary~\ref{cor:inversion}: with 28.0M/GPU on 2P (4.85$\times$--5.1$\times$ smaller than PD Next's 135.9M--142.7M online reachable prefix pool), 61.1M on 2D, and unpooled 4F ($M_{\text{frag,P}}$ in Eq.~\eqref{eq:caploss}), they force sticky rank-local routing and trigger split-2P cache eviction past $C{=}112$ (Eq.~\eqref{eq:amplify}; KV hit drops $-$1.27 to $-$1.43\,pp below theoretical; $\text{Miss}/\text{EffNew} = 1.22\times$--$1.30\times$). Stock \texttt{FCFS} stays starvation-free, but $<$1\% giant cold prompts inflate $T_{\text{queue}}(S)$ (Eq.~\eqref{eq:capacity}). It therefore caps at $C{=}64$ ($3.15\times$ output vs.\ DP8 $C{=}16$, TTFT P90 7.42\,s) and fails even $\le$33\,ms at $C{=}80$ with 14.38\,s TTFT. SGLang's strong short-request-first (\texttt{SPF}) baseline prioritizes short prompts to preserve local cache hits, which instead starves long cold prompts past the 300\,s disaggregation timeout. That kills 73 requests at $C{=}112$ (66 warmup + 7 profiling, 24.6\% of warmup trees damaged, TTFT P99 86.98\,s) and 134 requests at $C{=}128$ (105 warmup + 29 profiling, 31.2\% of warmup trees damaged, with 100\% of $>$140K cold roots timed out). Dropped long prompts create survivorship-biased P90 TTFT while total throughput stalls. Zero-starvation \texttt{Local-KV AFD} therefore caps at $C{=}64$ across both $\le$20\,ms and $\le$33\,ms tiers.
\end{enumerate}

\textbf{PD Next Unified Pure-HBM Pool, Location-Agnostic Scheduling Attribution, and End-to-End Accuracy.}
PD Next integrates \texttt{C4+C128+SWA} (with uniform 1.5\% full-token SWA cap) into a unified 8-GPU VMM pool exposing 135.9M--142.7M unique online tokens (161.1M raw, with 34.8M reclaimed from 4F; \texttt{L2=0}) and lightweight tail-state IPC ($\approx$18.4\,MiB/req, zero-copy P$\to$D). Because the global unified pool makes every session's KV accessible from any P or D rank without rank affinity ($r_P{=}1$), Prefill and Decode gain full scheduling flexibility while sustaining zero-eviction prefix hit rates (96.22\% at $C{=}64$ through 95.13\% at $C{=}160$, within $-$0.37 to $-$0.59\,pp of theoretical; zero profiling failures across all sweep points). On the matched-configuration $C{=}64$ pair isolating unified-pool sparse-access read amplification ($c_{\text{NVL}}$ in Eq.~\eqref{eq:tpot50}), PD Next incurs only \textbf{$+$1.37\,ms/tok P50} (14.12$\to$15.49\,ms; \textbf{$+$1.16\,ms/tok / $+$7.4\% P90}, 15.70$\to$16.86\,ms) while already cutting P90 TTFT by \textbf{52.0\%} (7.42$\to$3.56\,s) vs.\ \texttt{Local-KV (FCFS)} $C{=}64$. Across the full concurrency sweep of PD Next ($C{=}64{\to}192$, Appendix Table~\ref{tab:dsv4-agentx}), SLA-compliant output peaks at $C{=}112$ under $\le$20\,ms ($5.77\times$) and at $C{=}128$ under $\le$33\,ms ($6.74\times$ vs.\ \texttt{DP8} $C{=}16$, $5.20\times$ vs.\ \texttt{DP8} $C{=}24$), while $C{=}160$ achieves the maximum $\le$33\,ms passing concurrency ($6.67\times$ output, $6.97\times$ DeepSeek-native yield); $C{=}192$ raises total throughput further with zero failures but breaches the 10\,s TTFT bound (13.60\,s). Using DeepSeek's native pricing kernel ($1{:}10{:}15$) as the primary value metric:
\begin{itemize}
\item \textbf{Strict tier (P90 TTFT $\le$10\,s, TPOT $\le$20\,ms):} PD Next peaks at \textbf{$C{=}112$} (4.98\,s TTFT, 19.50\,ms TPOT, 95.02\% hit, 0 failures). It delivers \textbf{5.77$\times$} output throughput and \textbf{5.86$\times$} DeepSeek-native yield over \texttt{DP8+EP8} $C{=}16$ (7.0$\times$ concurrency), and \textbf{1.83$\times$} output (\textbf{1.68$\times$} yield) over zero-starvation \texttt{Local-KV AFD} $C{=}64$.
\item \textbf{Standard tier (P90 TTFT $\le$10\,s, TPOT $\le$33\,ms; also $\le$25\,ms):} PD Next scales to \textbf{$C{=}160$} (9.79\,s TTFT, 21.52\,ms TPOT, 95.13\% hit, 0 failures) before hitting 2P TTFT saturation at $C{=}192$ (13.60\,s TTFT, 22.72\,ms TPOT). At $C{=}160$, it reaches \textbf{6.67$\times$} output and \textbf{6.97$\times$} DeepSeek-native yield over \texttt{DP8+EP8} $C{=}16$ (\textbf{5.14$\times$} output over \texttt{DP8+EP8} $C{=}24$), and \textbf{2.12$\times$} output (\textbf{2.00$\times$} yield) over zero-starvation \texttt{Local-KV AFD} $C{=}64$. Granular total throughput and Claude/GPT-5 pricing-weighted yields appear in Appendix Table~\ref{tab:dsv4-agentx}.
\item \textbf{Unified-pool vs.\ location-agnostic scheduling ablation ($C{=}128$):} Even under plain \texttt{FCFS} (no dispatch specialization), PD Next at $C{=}128$ passes the 33\,ms tier with zero failures but misses the 20\,ms tier (3,919/0, TTFT P90 7.70\,s, Hit 94.66\%), already reaching \textbf{6.14$\times$} output vs.\ \texttt{DP8} $C{=}16$ and \textbf{$\approx$1.95$\times$} vs.\ \texttt{Local-KV} $C{=}64$. Using the pool's rank-free prefix accessibility ($r_P{=}1$) for location-agnostic cross-P dispatch on the matched runtime adds a further \textbf{$+$5.1\%} output (6.14$\times\to$6.45$\times$, 4,064/0) and reduces P90 TTFT by \textbf{30.0\%} (7.70$\to$5.39\,s) with zero starvation, a scheduling freedom unavailable to disjoint-pool \texttt{Local-KV AFD}.
\end{itemize}

Theorem~\ref{thm:roofline} explains why high-concurrency 1.6T Decode flattens onto a $\approx$20--23\,ms plateau across $C{=}112$--$192$. At $B{\ge}192$ ($C{\ge}48$, $v{=}4$), near-balanced $E{=}384$ routing saturates active experts ($1{-}(1{-}6/384)^{192} \ge 95.1\%$, the weak-skew $\theta{\gg}1$ limit of Appendix Eq.~\eqref{eq:eact}). Streaming $2.14\times$ larger 4F weights then raises the irreducible HBM weight-read floor by $+$4.9\,ms/tok relative to 100\%-expert-saturated GLM-5.3 ($\approx$4.6$\to$9.5\,ms/tok; $+$6.6\,ms/tok above GLM-5.3's 62.5\%-active $B{=}512$ read time), atop heavier non-MoE layers (4-stream residual, tri-path \texttt{SWA/C4/C128}, $H{=}7168$). Once expert activation saturates, Eq.~\eqref{eq:roofline}'s dominant MoE weight-read term flattens to a constant ceiling. That leaves only sublinear $O(\sqrt{S})$ Attention and $O(\log S)$ A2A growth in Eq.~\eqref{eq:tpot50} (cross-model zero-fit checks appear in Appendix~\ref{app:theory}). Finally, we verify end-to-end dual-arm accuracy under clean deterministic greedy decoding ($T{=}0.0$, real unpinned \texttt{EAGLE3 3/1/4}, zero simulation). PD Next matches Native \texttt{DP8+EP8} on full 5-shot GSM8K (1,255/1,319 = 95.15\% vs.\ 1,257/1,319 = 95.30\%, $\Delta{=}{-}0.15$\,pp, 97.42\% per-item agreement, McNemar $p{=}0.864$, 0 errors/NaN) and 24-prompt 64K--512K NIAH (24/24 = 100.0\% vs.\ 24/24 = 100.0\%). Forcing 256K/512K NIAH onto 4F-borrowed VMM pages shows 4/4 (100.0\%) exact recall with \textbf{98.96\%} (6,088/6,152 pages = 1.56M tokens) physically resident on 4F GPUs and no evidence of cross-GPU corruption in these four probes.

\section{Related Work}
\label{sec:related}

\textbf{P/D Disaggregation and SM Partitioning.}
Systems such as DistServe~\citep{distserve}, Splitwise~\citep{splitwise}, Mooncake~\citep{mooncake}, MegaScale-Infer~\citep{megascale}, HexGen-3~\citep{hexgen3}, PPD/AMPD~\citep{ppd,ampd}, and Crossflow~\citep{crossflow} isolate P and D phases or route excess Prefill across compact P/D replicas, but still duplicate MoE weights and split KV pools across instances. DuetServe~\citep{duetserve} and MuxWise/PDMux~\citep{muxwise} share GPUs through SM quotas (MPS or Green Contexts~\citep{nvidiamps}), which miss MoE routing skew, leave HBM and L2 bandwidth unisolated (measured in Section~\ref{sec:eval-ablation}), and couple Attention layouts. Prior PDMux and Green Contexts implementations trail shared-expert AFD by 1.28$\times$--1.66$\times$~\citep{expertplex}.

\textbf{AFD and Shared Experts.}
Step-3~\citep{step3} and MegaScale-Infer~\citep{megascale} introduced attention--FFN separation. FastAFD~\citep{fastafd} characterizes rack-scale NVLink AFD payoff boundaries without unified KV pooling or unmodified Decode library decoupling, while AFORE~\citep{afore} mitigates FFN expert load skew via overlapped reconfiguration (complementary to PD Next). ExpertPlex~\citep{expertplex} shares experts via custom APKs on FP8 GPUs. Building on Prefill tile-yielding, PD Next reverses high-HBM FP4 capacity inversion (Corollary~\ref{cor:inversion}) with a P/D/F Global Unified KV Pool. It also decouples Decode onto unmodified libraries (TRT-LLM~\citep{trtllm} over DeepGEMM~\citep{deepgemm} and CUTLASS~\citep{cutlass}) via lookahead tail launch ($\approx 0\,\mu$s wait).

\textbf{Sparse Attention and KV Pooling.}
MLA/DSA~\citep{mla,dsa}, KDA~\citep{kda}, and MSA2~\citep{minimaxm4} pair sparse attention compute with full-history KV storage, while ShadowKV~\citep{shadowkv}, HiSparse~\citep{hisparse}, and ECHO~\citep{echo} offload KV caches to host DRAM. XM-Sparse~\citep{xmsparse} pools sparse KV across scale-up memory domains via remote memory mapping, but still operates over separate P/D weight replicas. It does not unify P, D, and F logical address allocation into one cross-turn directory, resolve F-GPU HBM inversion, or preemptively share experts onto unmodified Decode kernels. Concurrent Dec.\ 2026 preprints explore exclusive GPU+CPU tiering (XPool;~\citealp{xpool}) and NVLink P/D KV borrowing (UnifiedKV;~\citealp{unifiedkv}). XPool focuses on orthogonal multi-tier GPU+CPU pooling over standard model replicas without addressing AFD MoE weight duplication, F-GPU HBM reclamation, or backend-agnostic expert preemption. UnifiedKV differs from PD Next in three structural ways. It is built on traditional P/D disaggregation (for example, via PP2 splitting within an 8-GPU NVLink domain and $>$55K LoC of vLLM integration) and keeps disjoint P/D address spaces. To free Prefill HBM for cold Decode prompt pages, it offloads unreferenced Prefill prefix caches to an external multi-node host-DRAM store (2.4\,TB / 600\,GB per node in its evaluation). First, on high-HBM nodes where aggregate GPU HBM approaches or exceeds usable host DRAM ($\approx 1{:}1$ memory ratio), CPU memory cannot supply abundant redundancy for Prefill to yield HBM when both P and D are under pressure. Second, Decode-generated KV stays in D local HBM with no in-HBM Decode-to-Prefill reuse, so cross-turn sharing still traverses host-DRAM RDMA instead of a unified logical page directory. Third, P/D disaggregation still duplicates full MoE (plus P/D non-MoE) weights across P and D ($\Delta S_{\text{wt}}$, Eq.~\eqref{eq:caploss}), with zero F-GPU HBM to reclaim. That overhead reaches $\approx$471\,GB on GLM-5.3 NVFP4, $\approx$700+\,GB on FP8-weight GLM-5.3, and 1--2\,TB+ on 2T--3T MoEs such as Kimi-K3. PD Next instead unifies P, D, and F logical page allocation under one directory, with single-shot global allocation and zero-copy in-HBM cross-turn P/D sharing. For HBM-resident workloads, it reclaims 58.5\% of its 23.68M-token unified KV pool from 4F using no host KV cache. When multi-tenant traces exceed single-node HBM, it attaches an optional off-critical-path exclusive CPU L2 tier (Section~\ref{sec:eval-agentx}). Both modes pair pooling with backend-agnostic preemption onto unmodified TRT-LLM. UnifiedKV's per-layer tables and overlapped retrieval remain orthogonal to \emph{Fused Sparse Access}. Because UnifiedKV and XPool appeared as concurrent Dec.\ 2026 preprints on separate stacks (e.g., vLLM/PP2), we do not re-implement them on our SGLang NVFP4 engine. Instead, our symmetric \texttt{1P1D (DP4+CA)} baseline and theoretical pooled-4D weight-duplication bound isolate the cost of duplicated weights under our placement assumptions. They do not bound the throughput of either complete system.

\section{Limitations and Conclusion}
\label{sec:conclusion}

\textbf{Limitations and Scope.}
Four explicit boundaries define the scope of our empirical evaluation and analytical model. First, all end-to-end experiments run on a single 8-GPU NVLink enterprise node across two orthogonal sparse-attention MoE regimes (KV-bound 744B GLM-5.3 NVFP4 and weight-bound 1.6T DeepSeek-V4-Pro NVFP4). Projections for 2T--3T MoEs and coherent multi-node scale-up supernodes (e.g., \texttt{2P6D8F} for $\le$10\,ms SLAs) are analytical extrapolations from measured single-node operator and NVLink parameters rather than multi-node measurements. Second, non-KV-bound short contexts (8K/1K, $-29.3\%$ output throughput, evaluated as a throughput boundary check without separately logged per-request $\text{TPOT}_{50}$) and single-node $\le$10\,ms SLAs bound single-node \texttt{2P2D4F} gains. Third, our fluid-mean analytical framework predicts steady-state throughput feasibility, capacity-inversion and KV-eviction thresholds, and Decode TPOT curves. It deliberately leaves finite-concurrency burst queuing TTFT (such as \texttt{1P1D DP4+CA}'s 10\,s TTFT transition (60 passes, 64 fails in the main window)) outside the fluid-mean closure. Fourth, end-to-end Lookahead TPOT headroom ($\approx$1.45--2.00\,ms/tok) comes from additive 75-layer scaling of single-layer microbenchmarks. A direct full-78-layer end-to-end $L_{\text{LA}}{=}0$ ablation, multi-node NVLink supernode deployment with FFN load balancing~\citep{fastafd,afore}, lifting $S_{\text{slot}}{=}128$ on GLM-5.3, and exploratory \emph{Fused Sparse Access} (Appendix Figure~\ref{fig:fused}) remain future work.

\textbf{Conclusion.}
As frontier MoE serving moves to high-HBM, low-precision scale-up hardware and long-context multi-turn agents, KV capacity and phase isolation must be modeled jointly from first principles. Section~\ref{sec:background}'s dimensionless capacity-inversion phase-transition law, Gamma--Poisson routed-expert Roofline, and coupled P/D/F steady-state model predict capacity and latency limits across held-out workloads and SLA tiers on our 8-GPU platform and capture cross-model regime transitions without refitting (with cross-hardware trends analyzed analytically). Together, they yield concrete deployment rules showing when disaggregation, colocation, or unified AFD dominates. Guided by this analysis, PD Next unifies all Attention and FFN HBM under a \emph{Global Unified KV Pool with Sparse Access}, removing both KV-bound F-GPU stranding and weight-bound per-P pool fragmentation. At the CUDA-Graph boundary, \emph{protocol-level, kernel-unmodified preemptive co-residency} isolates Decode latency without giving up vendor-tuned MoE libraries. Across orthogonal 744B KV-bound and 1.6T weight-bound MoE regimes, PD Next outperforms existing disaggregated, colocated, CPU-offloaded, and local-KV AFD baselines in SLA-compliant concurrency and output goodput (1.73$\times$--1.85$\times$ over cache-aware 1P1D and up to 5.46$\times$ overall on GLM-5.3; 5.77$\times$ at $\le$20\,ms ($C{=}112$), and under $\le$33\,ms 5.20$\times$ at $C{=}128$ (peak output; 6.74$\times$ vs.\ \texttt{DP8} $C{=}16$) and 5.14$\times$ at $C{=}160$ (maximum compliant concurrency; 6.67$\times$ vs.\ \texttt{DP8} $C{=}16$) vs.\ same-tier \texttt{DP8+EP8} on DeepSeek-V4-Pro), with no statistically significant accuracy loss.

{\small\raggedright
\setlength{\bibsep}{0.5pt}
\bibliographystyle{abbrvnat}
\bibliography{refs}
}

\clearpage
\appendix
\onecolumn
\section{Formal Derivations, Calibration, and Out-of-Sample Model Validation}
\label{app:theory}

This appendix provides complete proofs, parameter provenance, and separated calibration vs.\ zero-retuning out-of-sample validation for Section~\ref{sec:background} (Propositions~\ref{prop:caploss}--\ref{prop:evict}, Corollary~\ref{cor:inversion}, Theorem~\ref{thm:roofline}, and Eqs.~\eqref{eq:capacity}--\eqref{eq:pause}), alongside predicted-vs.-measured validation (Table~\ref{tab:theory-val} and main-body Figure~\ref{fig:model-val}).

\textbf{Proof Sketch of Proposition~\ref{prop:caploss} and Corollary~\ref{cor:inversion}.}
For an $N$-GPU node ($M_{\text{node}} = N M_{\text{gpu}}$), a zero-redundancy unified pool holds one routed MoE copy ($c_F{=}1$), baseline non-MoE weights $W_{\text{non},0}$, and zero F-GPU stranding ($M_{\text{strand},F}{=}0$). That leaves $M_{\text{kv}}^{\text{ideal}} = M_{\text{node}} - W_F - W_{\text{non},0} - M_{\text{fixed}}(\text{PDN})$. Any architecture $\pi$ with $c_F(\pi)$ MoE copies, non-MoE delta $\Delta W_{\text{non}}(\pi) = W_{\text{non}}(\pi) - W_{\text{non},0}$, stranded F-GPU HBM $M_{\text{strand},F}(\pi)$, fragmented/replicated KV loss $M_{\text{frag/dup,KV}}(\pi)$, and fixed-reserve delta $\Delta M_{\text{fixed}}(\pi) = M_{\text{fixed}}(\pi) - M_{\text{fixed}}(\text{PDN})$ loses aggregate un-replicated KV bytes $\Delta M_{\text{kv}}(\pi) = (c_F(\pi){-}1)W_F + \Delta W_{\text{non}}(\pi) + M_{\text{strand},F}(\pi) + M_{\text{frag/dup,KV}}(\pi) + \Delta M_{\text{fixed}}(\pi)$. Measuring capacity loss in non-shared Main-KV session equivalents $b_{\text{kv}}\bar{L}$ ($\alpha_{\text{share}}{=}0, b_{\text{aux}}^{\text{eff}}{=}0$) yields Eq.~\eqref{eq:caploss}. Comparing non-pooled AFD ($c_F{=}1$, $M_{\text{strand},F} = N_F M_{\text{gpu}} - W_F - M_{\text{res},F}$) against 1P1D ($c_F{=}2$, $M_{\text{strand},F}{=}0$) at matched attention-weight and fragmentation overheads gives $M_{\text{strand},F} > W_F \iff M_{\text{gpu}} > (2W_F + M_{\text{res},F})/N_F$ (Corollary~\ref{cor:inversion}). On GLM-5.3 NVFP4 ($L_{\text{MoE}}{=}75, E{=}256, H{=}6144, I{=}2048, b_w{=}0.5625$\,B/param), $w_{\text{exp}} = 3HIb_w = 21.2337$\,MB and $W_F = 75{\times}256\,w_{\text{exp}} = 407.69$\,GB. This matches our byte-audited 407.7\,GB to four significant figures. PD Next's $\approx$71\% non-weight HBM partitions into $\approx$46\% net Main KV (23.68M tokens) and $\approx$25\% fixed reserves $M_{\text{fixed}}(\text{PDN})$ (2D local hot buffer $B_{\text{hot}}$, Indexer/Draft VMM pools, CUDA/NCCL graphs, activation/staging workspaces, and allocator safety headroom). At uniform $\bar{L}{=}150\text{K}{=}153{,}600$\,tokens ($b_{\text{kv}}\bar{L}{=}6.90$\,GB/session), $+470.9$\,GB of weight overhead yields $\Delta S_{\text{wt}}{\approx}68$, stranding the 4F HBM share (58.5\% of the 23.68M-token unified pool) forfeits $\Delta S_{\text{kv}}^{\text{strand}}{\approx}90$, and 2D's 8.39M-token net local Main KV pool caps $S_{\text{cap}}(\text{2D}){\le}54$.

\textbf{Proof of Theorem~\ref{thm:roofline} (Conservative Gamma--Poisson \& Weight Amortization).}
On each of $N_F$ F-GPUs hosting $E_{\text{loc}}{=}E/N_F$ experts, an effective Decode batch $B{=}S{\cdot}v$ routes $\bar{m} = B k_{\text{act}} / N_F$ token-expert assignments locally. Modeling per-expert selection intensity as $\lambda_e \sim \text{Gamma}(\theta, \theta / \mu_0)$ (shape $\theta$, rate $\theta/\mu_0$) with mean $\mu_0 = \bar{m}/E_{\text{loc}}$ strictly conserves total expected local assignments ($\sum_{e=1}^{E_{\text{loc}}} \mathbb{E}[n_e] = \bar{m}$) and yields zero-hit probability $\mathbb{P}(n_e{=}0) = \mathbb{E}[e^{-\lambda_e}] = (1 + \mu_0/\theta)^{-\theta}$, hence expected active local experts
\begin{equation}
E_{\text{act}}(B) = E_{\text{loc}}\left[1 - \left(1 + \frac{B k_{\text{act}}}{\theta\, N_F E_{\text{loc}}}\right)^{-\theta}\right].
\label{eq:eact}
\end{equation}
Extending $B>0$ continuously and differentiating shows $E_{\text{act}}'(B) > 0$ and $E_{\text{act}}''(B) < 0$ for all $B>0, \theta>0$, so $E_{\text{act}}(B)$ is strictly increasing and strictly concave with $E_{\text{act}}(0){=}0$; therefore $E_{\text{act}}(B)/B$ is strictly decreasing in $B$. Since per-GPU MoE compute is $\text{FLOPs}_{\text{loc}}(B) = 6HI\,\bar{m}$ and HBM traffic is $(1{+}\eta_{\text{act}}) E_{\text{act}}(B)\cdot 3HIb_w$ ($\eta_{\text{act}}{\approx}0.04$ activation traffic), $3HI$ cancels to give $I_{\text{MoE}}(B) = 2 B k_{\text{act}} / \bigl((1{+}\eta_{\text{act}}) N_F E_{\text{act}}(B) b_w\bigr)$, which is strictly increasing in $B$. By definition, compute utilization satisfies the exact identity
\[
U_{\text{compute}}(B) \equiv \frac{T_{\text{compute}}(B)}{T_{\text{MoE},1\text{L}}(B)} = \frac{I_{\text{MoE}}(B)}{I_{\text{ridge}}}\cdot\frac{T_{\text{HBM}}(B)}{T_{\text{MoE},1\text{L}}(B)} \le \frac{I_{\text{MoE}}(B)}{I_{\text{ridge}}} \le \frac{2 B k_{\text{act}}}{N_F E_{\text{act}}(B) b_w I_{\text{ridge}}},
\]
because $T_{\text{HBM}}(B) \le T_{\text{MoE},1\text{L}}(B)$ and $1{+}\eta_{\text{act}} \ge 1$. In addition, $R_{\text{MoE}}(B) = B / T_{\text{MoE},1\text{L}}(B)$ has strictly positive derivative in $B$ because $\tau_0/B$ and $E_{\text{act}}(B)/B$ strictly decrease while $T_{\text{compute}}(B)/B$ is constant. Substituting $B = S_{\text{cap}}(\pi) v$ yields the capacity-to-compute chain.

\textbf{Derivation of Proposition~\ref{prop:coexist} (Fluid-Mean Phase Coexistence).}
Over any eviction-free steady-state interval of length $T \gg T_{\text{step}}(S)$ at concurrency $S \le S_{\text{cap}}$ and sustained output goodput $G$, the shared FFN GPUs execute $T/T_{\text{step}}(S)$ Decode steps, each consuming $L_{\text{MoE}}(T_{\text{MoE},1\text{L}}(Sv){+}\tau_{\text{A2A}}(Sv))$ ideal roofline seconds plus bounded per-step graph-dispatch/synchronization overhead $\delta_{\text{graph}} T_{\text{step}}(S)$, for a long-run Decode duty fraction $\rho_D^{\text{FFN}}(S) + \delta_{\text{graph}}$. Simultaneously, $(G/O)T$ turn completions arrive, requiring $\Lambda_P(G,h_0)T = (G/O)N_{\text{comp},P}(h_0)T$ Prefill FFN tokens processed at rate $R_{\text{FFN},P}$ (duty fraction $\rho_P^{\text{FFN}}(G,h_0) = \Lambda_P/R_{\text{FFN},P}$), while preemptive phase handoffs consume fraction $\epsilon_{\text{handoff}}$. Because Prefill and Decode share the same $N_F$ GPUs mutually exclusively, work conservation requires the total busy fraction to stay strictly below unity, $\rho_P^{\text{FFN}}(G,h_0) + \rho_D^{\text{FFN}}(S) + \delta_{\text{graph}} + \epsilon_{\text{handoff}} < 1$, for long-run queue stability; finite-concurrency burst queuing $T_{\text{queue}}(S)$ (which governs \texttt{Cfg-3b}'s TTFT transition (60 passes, 64 fails in the main window)) is deliberately left outside this zero-TTFT-fitting closure.

\textbf{Closed-Form \texttt{DP8} Colocation Interference (Eq.~\eqref{eq:dp8quad}).}
Coupling Eq.~\eqref{eq:pause} ($t = t_0 / (1-\rho)$, with $t_0, t$ in s/tok to match $T_{\text{fix}}, \tau_{\text{int}}$ in seconds) with Little's Law $\rho = S\tau_{\text{int}} / (T_{\text{fix}} + O\,t)$ ($T_{\text{fix}} = \overline{\text{TTFT}} + T_{\text{think}} \approx 4.8$\,s on \texttt{DP8}) yields the closed-form quadratic root
\begin{equation}
O\,t^2 + \bigl(T_{\text{fix}} - S\tau_{\text{int}} - O\,t_0\bigr)t - t_0 T_{\text{fix}} = 0, \qquad
t^\star_{\text{DP8}}(S) = \frac{-(T_{\text{fix}} - S\tau_{\text{int}} - O\,t_0) + \sqrt{(T_{\text{fix}} - S\tau_{\text{int}} - O\,t_0)^2 + 4 O t_0 T_{\text{fix}}}}{2O}.
\label{eq:dp8quad}
\end{equation}
On Workload A, fitting $\tau_{\text{int,WA}}{=}0.226$\,s/turn matches all 12 \texttt{DP8} $\text{TPOT}_{50}$ sweep points ($S{=}8..128$) within 2.06\% MAPE. On unseen Workload B, adding 5\%$\times$32K cold bursts increases amortized 15-turn prefill compute by a first-principles factor $1 + (0.05{\cdot}32\text{K}) / (2\text{K} + 128\text{K}/15) = 1.152$ ($+15.2\%$, reflecting steady-state Turn-0/warm overlap in the Turn-3 business window), giving $\tau_{\text{int,WB}}{=}0.260$\,s/turn; this generalizes without retuning out-of-sample across all 10 \texttt{DP8} WB points within 2.25\% MAPE and predicts the exact $S{=}48{\to}52$ cutoff.

\textbf{Parameter Provenance, Explicit Validation Point Sets, and Idealizations.}
Table~\ref{tab:theory-params} separates first-principles constants, isolated microbenchmark calibrations, and WA-fitted scalars. To maintain strict separation between calibration and out-of-sample (OOS) evaluation, the Decode $\text{TPOT}_{50}$ validation separates calibration from OOS sets across \emph{every} pre-eviction isolated-Decode sweep point in Figure~\ref{fig:e2e-wa} (excluding eviction-onset Native 1P1D $S{=}28$ at 93.7\%--94.5\% hit / 20--22\,s TTFT and all overflow collapses): (i) \emph{16 WA calibration points excluding \texttt{Cfg-5b} and \texttt{Cfg-3b}} (2.40\% MAPE, all SLA-passing): PD Next ($S{=}8,16,32,44,48,52,56,64,96,128$; 10 pts), Native 1P1D ($S{=}8,16,24$; 3 pts), and Local-KV AFD ($S{=}8,16,24$; 3 pts); (ii) \emph{5 held-out blind \texttt{Cfg-5b} OOS points} ($S{=}8,16,32,48,52$; 2.93\% MAPE, never seen during fitting); (iii) \emph{14 held-out blind \texttt{1P1D (DP4+CA)} (\texttt{Cfg-3b}) OOS points} ($S{=}8,16,32,48,56,60,64$ across WA/WB; 6.29\% WA / 7.28\% WB MAPE, never seen during fitting; last passing at $S{=}60$ in the main window, first exceeding the TTFT target at 64); and (iv) \emph{8 unseen WB OOS points} (1.16\% MAPE, all SLA-passing): PD Next ($S{=}32,64,116,120,128$; 5 pts) and Native 1P1D ($S{=}8,16,24$; 3 pts). Six simplifying idealizations apply: (i) stationary per-layer routing skew (with EP4 barrier latency governed by the slowest straggler $\max_f E_{\text{act},f}$, whose small positive offset over rank-0/mean is absorbed into $\tau_{\text{A2A}}$); (ii) constant mean EAGLE-3 acceptance $v_{\text{acc}}$ (with 3-step draft executing locally on D GPUs so only the $v{=}4$ verify step enters 4F MoE) and architecture-class P90 tail multipliers $\eta_{90}(\pi)$; (iii) step-function LRU thrashing past $S_{\text{cap}}$; (iv) sublinear $\sqrt{S/N_D}$ Attention/Draft scaling and saturating $c_{\text{NVL}}$ overhead over the latency/gather-amortized $S{\le}128$ regime; (v) EP4-calibrated $\tau_{\text{A2A}}(B)$ reused as a first-order proxy for EP8 \texttt{DP8}; and (vi) Proposition~\ref{prop:coexist} states a fluid-mean necessary coexistence bound. In \texttt{Cfg-5}/\texttt{Cfg-5b}, 2D deducts local Indexer/Draft metadata from its 8.39M-token local pool, whereas PD Next reserves dedicated 2D VMM space for global Indexer/Draft metadata, the local LRU hot buffer, and runtime scratchpads while pooling all remaining 8-GPU HBM into the 23.68M-token global Main KV pool.

\textbf{Zero-Fit First-Principles Cross-Model Check on 1.6T DeepSeek-V4-Pro.}
Because DeepSeek-V4-Pro replaces GLM-5.3's 78L pure DSA with 61L hybrid \texttt{30$\times$C4+31$\times$C128+SWA128}, a 4-stream residual, and $H{=}7168$, we deliberately do \emph{not} reuse GLM-5.3's fitted Attention scalars $(t_{D,0}, c_D)$ to predict absolute DeepSeek-V4-Pro TPOT. Instead, Section~\ref{sec:eval-dsv4} tests four zero-fit first-principles predictions of Section~\ref{sec:background}: (1) \emph{No-inversion sign check (Corollary~\ref{cor:inversion})}: with $2.14\times$ larger routed expert weights ($N_F M_{\text{gpu}}/W_F < 2.30$), capacity does not invert (\texttt{Local-KV} 61.1M 2D vs.\ \texttt{1P1D} 0M--6.75M); (2) \emph{P-side fragmentation (Eq.~\eqref{eq:caploss} \& Eq.~\eqref{eq:capacity})}: \texttt{Local-KV} shrinks per-rank reachable P prefix cache $4.85\times$--$5.1\times$ (28.0M vs.\ 135.9M--142.7M online unified) and forces sticky rank routing that inflates $T_{\text{queue}}(S)$ ($C{=}64{\to}80$ TTFT wall under \texttt{FCFS}) or starves cold roots under \texttt{SPF}; (3) \emph{Theorem~\ref{thm:roofline} saturated read floor \& Eq.~\eqref{eq:tpot50} $c_{\text{NVL}}$ isolation}: $2.14\times W_F$ adds $+$4.9\,ms/tok at full expert saturation (vs.\ $+$1.37\,ms/tok P50 / $+$1.16\,ms/tok P90 measured unified-pool sparse-access overhead at $C{=}64$); and (4) \emph{Eq.~\eqref{eq:pause} colocation amplification}: \texttt{DP8+EP8} TPOT inflates superlinearly from 9.61/17.94\,ms ($C{=}16$) to 25.7/46.7\,ms ($C{=}48$).

\begin{table*}[ht]
\centering
\caption{\textbf{Parameter provenance for Section~\ref{sec:background} analytical model (GLM-5.3 NVFP4 on an 8-GPU enterprise high-HBM node).} Hardware/memory terms are first-principles or isolated microbenchmarks; only $(t_{D,0}, c_D)$ (fitted strictly on 16 non-\texttt{Cfg-5b}/\texttt{Cfg-3b} WA points), $\tau_{\text{int,WA}}$ (12 separate DP8 WA points), and architecture-class $\eta_{90}(\pi)$ are fitted on WA, with zero retuning for \texttt{Cfg-5b}, \texttt{Cfg-3b}, Workload B, 33/10\,ms tiers, or 8K short context.}
\label{tab:theory-params}
\scriptsize
\setlength{\tabcolsep}{3.5pt}
\begin{tabular}{@{}>{\raggedright\arraybackslash}p{2.0cm}>{\raggedright\arraybackslash}p{3.0cm}>{\raggedright\arraybackslash}p{6.2cm}>{\raggedright\arraybackslash}p{5.1cm}@{}}
\toprule
\textbf{Tier} & \textbf{Parameters} & \textbf{Calibrated Value (GLM-5.3 / 8-GPU Node)} & \textbf{Source / Provenance} \\
\midrule
First principles & $W_F$, $w_{\text{exp}}$, $b_{\text{kv}}$, $F_{\text{eff}}$, $M_{\text{gpu}}$ & $407.7$\,GB, $21.23$\,MB, $44.93$\,KB/tok, rated dense NVFP4 $F_{\text{eff}}$, high-HBM class $M_{\text{gpu}}$ & Exact checkpoint bytes \& server class (Sec.~\ref{sec:background}) \\
Microbenchmark & $\theta$; $\tau_0, BW_{\text{HBM,eff}}$; $\tau_{\text{A2A}}(B)$ & $\theta{=}0.192$ (RMSE $1.95$ exp.); $17.18\,\mu$s, 79\% peak HBM BW ($\eta_{\text{act}}{=}0.04$, $I_{\text{ridge}}{\approx}2.2{\times}10^3$); $15.6{+}4.1\log_2 B\,\mu$s & Fig.~\ref{fig:moe-backends} (1L TRT-LLM-Gen, 2.20\%/5.95\% MAPE; EP4$-$1G $29.7$--$61.3\,\mu$s) \\
Microbenchmark & $c_{\text{AF}}$, $c_{\text{NVL}}$, $S_{\text{loc},D}(\bar{L})$ & $c_{\text{AF}}{=}1.48$\,ms/tok ($75{\times}2{\times}35\,\mu\text{s}/3.55$); $c_{\text{NVL}}{=}2.05$\,ms/tok; $S_{\text{loc},D}{\approx}33$ (160K mean) / $664$ (8K) & Fig.~\ref{fig:kvpool-2d}(a) \& Fig.~\ref{fig:prefill-ic}(b) (NVLink 1-hop) \\
WA Calibration & $(t_{D,0}, c_D)$, $v_{\text{acc}}$, $\eta_{90}(\pi)$ & $(2.344, 0.860)$\,ms/tok (2.40\% MAPE, 16 non-\texttt{Cfg-5b}/\texttt{Cfg-3b} WA pts); $v_{\text{acc}}{=}3.55$; $\eta_{90}{=}1.15$ (isolated-Decode) / $1.17$ (\texttt{DP8}) & Multi-arch WA sweeps excl.\ \texttt{Cfg-5b}/\texttt{Cfg-3b} (Fig.~\ref{fig:e2e-wa}; arch.-class $\eta_{90}$) \\
WA Colocation & $\tau_{\text{int,WA}}$ ($\to\tau_{\text{int,WB}}$), $T_{\text{fix}}$ & $\tau_{\text{int,WA}}{=}0.226$\,s/turn (2.06\% MAPE, 12 pts; WB $+15.2\%\Rightarrow 0.260$\,s), $T_{\text{fix}}{\approx}4.8$\,s ($T_{\text{think}}{=}3.8$\,s; \texttt{DP8} uses $N_F{=}8, O{=}1024$) & WA DP8 sweep (Eq.~\eqref{eq:dp8quad}) \\
\bottomrule
\end{tabular}
\end{table*}

\begin{table*}[ht]
\centering
\caption{\textbf{Latency and concurrency checks by event type.} WB changes the workload. The 33 and 10\,ms tiers reuse WA measurements. Of the six checks in (b) excluding 8K, two reach the 128-slot cap, providing lower bounds on uncapped capacity. The 8K test fixes $S{=}64$. For \texttt{Cfg-5b}, the prediction concerns memory capacity and the observed column gives the last SLA pass. TTFT is not fitted.}
\label{tab:theory-val}
\footnotesize
\setlength{\tabcolsep}{3pt}\renewcommand{\arraystretch}{1.18}
\raggedright
\begin{tabular}{@{}>{\raggedright\arraybackslash}p{88pt}>{\raggedright\arraybackslash}p{87pt}>{\raggedright\arraybackslash}p{49pt}>{\raggedright\arraybackslash}p{49pt}>{\raggedright\arraybackslash}p{106pt}>{\raggedright\arraybackslash}p{91pt}@{}}
\toprule
System & Mechanism & Pred.\ $S$ & Obs.\ $S$ & TPOT (P90 unless noted) & Outcome \\
\midrule
\multicolumn{6}{l}{\emph{(a) Workload A ($\le$20\,ms) Calibration Reference (Figure~\ref{fig:e2e-wa})}} \\
WA ($\le$20\,ms) $\cdot$ TP8 / Native 1P1D / L-AFD & $S_{\text{cap}}$ ($r_{\text{kv}}{=}8$ / CP4 / CP2 cache) & 20 / 24 / 24 & 20 / 24 / 24 & 7.3 / 8.8 / 11.9\,ms (non-TPOT wall) & Exact $S_{\text{cap}}$ cliff match \\
WA ($\le$20\,ms) $\cdot$ DP8 Coloc. & $S_{\text{TPOT}}$ (Eq.~\eqref{eq:dp8quad}, $\tau_{\text{int}}{=}0.226$\,s) & 56 & 56 & 19.77 / 20.86 vs.\ 19.53 / 20.99\,ms ($S{=}56/60$) & Calibration anchor ($S{=}56{\to}60$) \\
\textbf{WA ($\le$20\,ms) $\cdot$ PD Next} & $S_{\text{slot}}{=}128$ (0.9\,ms TPOT margin) & \textbf{128} & \textbf{128} & 19.00 vs.\ 19.08\,ms ($-0.4\%$) & Exact match at slot cap \\
\midrule
\multicolumn{6}{l}{\emph{(b) Checks Without Refitting (6 Long-Context / Multi-Tier SLA Regimes \& 8K Short-Context Boundary Check)}} \\
WB ($\le$20\,ms) $\cdot$ TP8 / Native 1P1D & $S_{\text{cap}}$ ($r_{\text{kv}}{=}8$ / CP4 P-cache) & 20 / 24 & 20 / 24 & 7.7 / 8.8\,ms (non-TPOT wall) & Exact OOS $S_{\text{cap}}$ match \\
WB ($\le$20\,ms) $\cdot$ DP8 Coloc. & $S_{\text{TPOT}}$ (Eq.~\eqref{eq:dp8quad}, $+15.2\%\Rightarrow 0.260$\,s) & 48 & 48 & 19.22 / 20.47 vs.\ 19.49 / 20.64\,ms ($S{=}48/52$) & Exact OOS $S{=}48{\to}52$ cutoff (2.25\% MAPE) \\
\textbf{WB ($\le$20\,ms) $\cdot$ PD Next} & $S_{\text{slot}}{=}128$ (2D Attn + NVL spill) & \textbf{128} & \textbf{128} & 19.00 vs.\ 19.12\,ms at $S{=}128$ ($-0.6\%$) & Exact OOS match (1.16\% Decode MAPE) \\
WA ($\le$33\,ms) $\cdot$ DP8 / PD Next & Relaxed interference / $S_{\text{slot}}{=}128$ & 96 / 128 & 96 / 128$^\ddagger$ & 30.0 / 19.08\,ms (pass) & WA tier check ($^\ddagger$slot cap) \\
WA ($\le$10\,ms) $\cdot$ PD Next & $S_{\text{TPOT}}$ (2D Attn + $c_{\text{AF}}$) & 8 & 8 & 10.63 vs.\ 10.56\,ms at $S{=}16$ & WA $\le$10\,ms cutoff \\
8K Short Context ($S{=}64$, 2D vs.\ 4D; boundary)$^\dagger$ & Non-binding KV ($S_{\text{loc}}{=}664$) + $c_{\text{AF}}$ & Fixed & 64 & Pred.\ 4D vs.\ 2D $\text{TPOT}_{50}$: 9.65 vs.\ 12.56\,ms ($-$23.2\%) & Short-context throughput boundary check ($-$29.3\% thr.) \\
\midrule
\multicolumn{6}{l}{\emph{(c) Held-Out Blind Validation (\texttt{Cfg-5b}, Excluded from Fit) \& Analytical Supernode Projection}} \\
WA ($\le$20\,ms) $\cdot$ Hard.\ L-AFD (\texttt{Cfg-5b}) & $S_{\text{cap}}(\text{2D})$ (8.39M Main KV cap) & 54--56 & 48$^\S$ (SLA) & $S{=}52$: 13.74 vs.\ 14.97\,ms ($\text{TPOT}_{50}$: 11.95 vs.\ 11.96) & 2.93\% MAPE. First TTFT miss at 52, memory wall at 56. \\
\texttt{2P6D8F} Supernode ($\le$10\,ms) & 6D/8F eliminates remote spill & 28 & \emph{projection} & 9.97\,ms (analytical) & Reclaims full 8F HBM into unified pool \\
\bottomrule
\end{tabular}

\vspace{1pt}
{\par\noindent\scriptsize $^\dagger$ 8K short-context per-request $\text{TPOT}_{50}$ was not separately logged; verification compares against the measured 2D vs.\ 4D output throughput ratio ($-$29.3\%). $^\S$ \texttt{Cfg-5b} (excluded from $(t_{D,0}, c_D)$ calibration) passes $\le$10\,s TTFT at $S{=}48$ (P90 TPOT 14.01 vs.\ 13.54\,ms pred., 2D 89\%/84\%), edges past 10\,s at clean $S{=}52$ (10.01\,s, TPOT$_{50}$ 11.96 vs.\ 11.95\,ms pred., TPOT$_{90}$ 14.97 vs.\ 13.74\,ms pred.), and hits the 2D HBM limit at $S{=}56$ Turn 12 (0.99/0.99, 386/627 free pages; Corollary~\ref{cor:inversion}).}
\end{table*}

\clearpage
\section{Architectural Diagrams, MoE Backends, and Lookahead Preemption Law}
\label{app:moe-lookahead}

\begin{figure}[ht]
\centering
\includegraphics[width=0.72\textwidth]{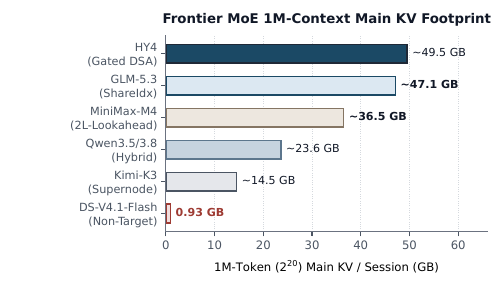}
\caption{\textbf{Frontier MoE 1M-context ($2^{20}$-token) per-session Main KV spectrum.} DeepSeek-V4.1-Flash ($<$1\,GB) is a compute/communication-bound non-target outlier, while sparse-attention MoEs occupy the 14.5--49.5\,GB/1M target regime (Qwen3.5/3.8 bar shows the $\approx$23.6\,GB Qwen3.8-Max reference point within the 16.1--24.7+\,GB family range; complementing Figure~\ref{fig:model-regime} and Table~\ref{tab:models}).}
\label{fig:model-ep}
\end{figure}

\begin{figure*}[ht]
\centering
\includegraphics[width=\textwidth]{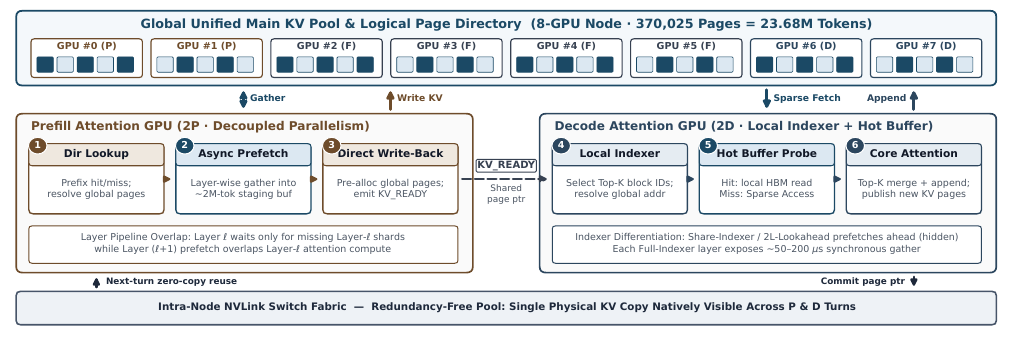}
\caption{\textbf{Detailed 6-stage Global Unified KV Pool dataflow across Prefill, Shared FFN, and Decode GPUs (instantiated for GLM-5.3 NVFP4 weights, FP8 KV on an 8-GPU enterprise node).} All 8 GPUs (2P+4F+2D) contribute HBM Main KV shards (370,025 64-token pages = 23.68M tokens in this instance) under one logical page directory. Prefill asynchronously prefetches hit blocks layer-by-layer into a bounded workspace and writes directly to pre-allocated global pages; Decode probes its LRU local hot buffer, sparsely fetches misses, and publishes new KV back for redundancy-free cross-turn sharing.}
\label{fig:kvflow}
\end{figure*}

\begin{figure}[ht]
\centering
\includegraphics[width=0.72\textwidth]{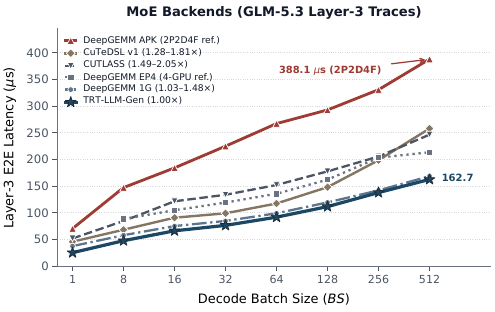}
\caption{\textbf{Single-layer NVFP4 MoE backend comparison on captured GLM-5.3 Layer-3 routing traces} (CUDA Graph ON, BF16$\to$BF16 E2E, $\cos\ge 0.99$, $\text{rel\_}\ell_2\le 0.05$). Unmodified TRT-LLM-Gen outperforms native DeepGEMM 1G by 1.03$\times$--1.48$\times$, CuTeDSL v1 by 1.28$\times$--1.81$\times$, and CUTLASS by 1.49$\times$--2.05$\times$. \emph{Measurement boundary note:} The standalone kernel series (\texttt{TRT-LLM-Gen} 1G, \texttt{DeepGEMM} Native 1G/EP4, \texttt{CuTeDSL}, \texttt{CUTLASS}) measure isolated MoE execution without 2D$\leftrightarrow$4F disaggregation transport, whereas \texttt{DeepGEMM Persistent APK (D-only)} (292.9/330.8/388.1\,$\mu$s at $BS{=}128/256/512$) is measured on the full 8-GPU \texttt{2P2D4F} disaggregated datapath (Gate~2 publish to D-side \texttt{merge\_done}, already including 2D$\leftrightarrow$4F NVLink round-trip and persistent-kernel loop overhead). Consequently, it matches the 5-arm \texttt{2P2D4F} APK D-only reference ($A5$: 294.0/332.7/388.0\,$\mu$s) within $<$0.6\% run-to-run variance, while moving \texttt{TRT-LLM-Gen} from 1G standalone (111.7/138.0/162.7\,$\mu$s) to the matched \texttt{2P2D4F} D-only datapath ($B0$: 262.2/288.2/334.8\,$\mu$s) adds $+$150--172\,$\mu$s of 2D$\leftrightarrow$4F communication, polling/launch, and D-side merge overhead; under the identical \texttt{2P2D4F} D-only boundary, TRT still outperforms APK by 31.8--53.2\,$\mu$s (Figure~\ref{fig:ablation-preempt}(c)).}
\label{fig:moe-backends}
\end{figure}

\begin{figure*}[ht]
\centering
\includegraphics[width=0.96\textwidth]{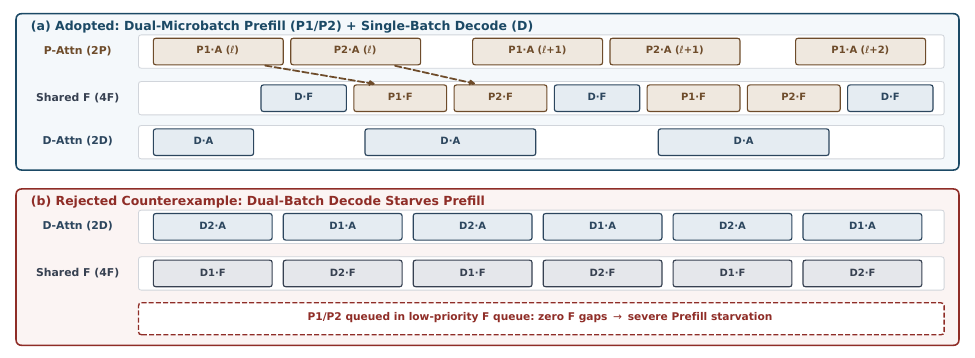}
\caption{\textbf{Anti-starvation dual-microbatch Prefill pipelining.} (a) \emph{Adopted:} Dual-microbatch Prefill (P1/P2) overlaps P-Attention with F-wait and continuously fills idle Decode gaps on shared F GPUs (e.g., 4F). (b) \emph{Rejected counterexample:} Dual-batch Decode keeps high-priority F tasks continuously queued on shared F GPUs, starving low-priority Prefill.}
\label{fig:dualmb}
\end{figure*}

Figures~\ref{fig:model-ep}--\ref{fig:dualmb}, Algorithm~\ref{alg:handoff}, and Table~\ref{tab:models} provide supplementary architectural diagrams, the complete lock-free preemption state machine, frontier model KV accounting, and kernel-level analyses referenced in Sections~\ref{sec:background}--\ref{sec:design}. Specifically, they cover the frontier model 1M-context Main KV spectrum (Table~\ref{tab:models} and Figure~\ref{fig:model-ep}), the 6-stage Global Unified KV Pool dataflow (Figure~\ref{fig:kvflow}), NVFP4 MoE backend comparisons on captured GLM-5.3 Layer-3 traces (Figure~\ref{fig:moe-backends}), event-driven device-side lookahead preemption and tail-launch handoff (Algorithm~\ref{alg:handoff}), and anti-starvation dual-microbatch Prefill pipelining (Figure~\ref{fig:dualmb}). Kernel-level NVFP4 MoE backend timings and 8-GPU \texttt{2P2D4F} lookahead lead sweeps ($L_{\text{LA}}{=}0\to 80\,\mu$s) are visualized in Figure~\ref{fig:moe-backends} and main-body Figure~\ref{fig:ablation-preempt}(b)--(c).

\begin{table*}[ht]
\centering
\caption{\textbf{Frontier MoE 1M-context ($2^{20}$-token) KV accounting, attention/indexer architecture, and PD Next suitability} (complementing Figure~\ref{fig:model-regime} and Figure~\ref{fig:model-ep}; specifications compiled from published model cards and technical reports; HY4's $\approx$49.5\,GB point in Figures~\ref{fig:model-regime} and~\ref{fig:model-ep} is the midpoint of its 47--52\,GB range).}
\label{tab:models}
\scriptsize
\setlength{\tabcolsep}{3pt}\renewcommand{\arraystretch}{1.18}
\raggedright
\begin{tabular}{@{}>{\raggedright\arraybackslash}p{90pt}>{\raggedright\arraybackslash}p{56pt}>{\raggedright\arraybackslash}p{105pt}>{\raggedright\arraybackslash}p{79pt}>{\raggedright\arraybackslash}p{72pt}>{\raggedright\arraybackslash}p{68pt}@{}}
\toprule
Model & Total / active & Attention and indexer & KV / 1M & Bottleneck & Suitability \\
\midrule
MiniMax-M4~\citep{minimaxm4} & 2.74T / 66B & 68L MSA2 + all-layer 2L-ahead Indexer & $\approx$36.5\,GB (BF16 $\approx$73\,GB) & Huge MoE + large KV & Prime (Scale-Up \& Out) \\
GLM-5.3~\citep{glm53model} & 744B / 40B & 78L pure DSA (MLA) + Full/Share Indexer & $\approx$47.1\,GB (BF16 $\approx$94\,GB) & Dual weight + KV & Prime (1st Validation) \\
Hunyuan-4 (HY4)~\citep{hunyuan4} & 770B / 49B & 78L Gated DSA + IndexCache & $\approx$47--52\,GB (FP4 $\approx$24\,GB) & Dual weight + KV & Prime \\
Qwen3.5 / 3.8~\citep{qwen35} & 397B--2.4T & 3:1 Gated DeltaNet + Full/QSA (GQA) & $\approx$16.1--24.7+\,GB & Sparse layers dom.\ KV & High (Max variants) \\
Kimi-K3~\citep{kimik3model} & 2.8T / 104B & 69L KDA linear + 24L Gated MLA & $\approx$14.5\,GB (BF16 $\approx$29\,GB) & 2.8T MoE; no lookahead & Supernode-Preferred \\
\midrule
\textit{DeepSeek-V4.1-Flash}~\citep{deepseekv41flash} & 552B + 196B Engram & 40L causal + CSA2 cross-layer + FP4 KV & $\approx$0.93\,GB ($<$1\,GB) & Compute/comm first & Non-Target (Excluded) \\
\bottomrule
\end{tabular}

\end{table*}

\begin{algorithm}[ht]
\caption{Event-Driven Lookahead Preemption on Shared F GPU}
\label{alg:handoff}
\begin{algorithmic}[1]
\STATE \textbf{Setup:} Pre-capture per-layer graph handle arrays \texttt{PrefillGraph[$\ell$]} (tile-yielding APK, no cross-GPU collective inside, reading active $(\ell_P, mb, \text{cursor})$ from a device-side descriptor slot) and \texttt{DecodeGraph[$\ell$]} (Prologue+TRT-LLM MoE with device-side NVLink P2P EP4 collectives compatible with \texttt{tail-launch}+Epilogue) across MoE layers $\ell{\in}[3,77]$; atomic \texttt{state}$\in\{\text{IDLE},\text{P},\text{DRAIN},\text{D}\}$; lock-free device ring queue of Prefill tasks $(\ell_P, mb)$ and per-microbatch \texttt{saved\_cursor[$mb$]} ($mb{\in}\{P_1,P_2\}$, initialized to sentinel \texttt{-1} / separate valid bit so an empty slot is strictly distinct from a zero-progress tile-0 cursor); Prefill Attention waits for all 4F GPUs to finish Layer $\ell$ before enqueueing Layer $\ell{+}1$. After aligning 2D DP2 attention tails, producers broadcast monotonic $(\texttt{LA\_EP}, \ell_D)$ uniformly to all 4F ranks (preventing EP4 collective deadlock or premature spin) or enqueue $(\text{P}, \ell_P, mb)$, issue \texttt{membar\_sys}, and awaken an \texttt{IDLE} F GPU via a lightweight host-proxy/doorbell Event~1 launch (busy handoffs and device-side re-checks stay device-side via \texttt{tail-launch}).
\STATE \textbf{Event 1 (Idle F / Device Re-Check):} If \texttt{LA\_EP}$>$\texttt{done\_ep} or \texttt{RDY\_EP}$>$\texttt{done\_ep}, try CAS $\text{IDLE}\to\text{D}$ (on success, launch \texttt{DecodeGraph[$\ell_D$]}; on CAS failure, discard safely); else if P queued (peek-then-CAS, dequeued only on CAS success), try CAS $\text{IDLE}\to\text{P}$ (on success, reset \texttt{active\_ctas}$\leftarrow G_{\text{grid}}$ \& launch \texttt{PrefillGraph[$\ell_P$]}).
\STATE \textbf{Event 2 (\texttt{PrefillGraph[$\ell_P$]} APK Loop):} \textbf{while} unclaimed MoE tiles remain \textbf{do}
  \IF{device-visible \texttt{LA\_EP}$>$\texttt{done\_ep}}
    \STATE CAS $\text{P}\to\text{DRAIN}$; \textbf{break} \COMMENT{checked \emph{before} claiming next tile so cursor stays contiguous}
  \ENDIF
  \STATE Atomically claim next MoE tile and compute/commit its output
\STATE \textbf{end while}
\IF{last exiting CTA (\texttt{atomicSub(\&active\_ctas, 1)==1})}
  \IF{\texttt{state==DRAIN}}
    \STATE Save contiguous \texttt{saved\_cursor[$mb$]}; CAS $\text{DRAIN}\to\text{D}$; tail-launch \texttt{DecodeGraph[$\ell_D$]}
  \ELSE
    \STATE Clear \texttt{saved\_cursor[$mb$]}; \textbf{if} \texttt{load\_and\_clear\_any(saved\_cursor[$P_1..P_2$]) $\to$ active\_desc} \textbf{then} reset \texttt{active\_ctas}$\leftarrow G_{\text{grid}}$; tail-launch \texttt{PrefillGraph[$\ell_P$]} \textbf{else} CAS $\text{P}\to\text{IDLE}$; \texttt{membar\_sys}; device re-check Event~1 (\texttt{tail-launch})
  \ENDIF
\ENDIF
\STATE \textbf{Event 3 (\texttt{DecodeGraph[$\ell_D$]} \& Epilogue):} Spin-wait \texttt{RDY\_EP}$>$\texttt{done\_ep}; run TRT-LLM MoE (EP4 syncs $\mathcal{F}$); write D buf; \texttt{membar\_sys}; inc \texttt{done\_ep}
\IF{\texttt{LA\_EP}$>$\texttt{done\_ep} \textbf{or} \texttt{RDY\_EP}$>$\texttt{done\_ep}}
  \STATE Tail-launch \texttt{DecodeGraph[$\ell_D'$]}
\ELSIF{\texttt{load\_and\_clear\_any(saved\_cursor[$P_1..P_2$]) $\to$ active\_desc}}
  \STATE Restore $(\ell_P,mb,\mathrm{cursor})$ together from \texttt{active\_desc}
  \STATE \texttt{atomicExch(\&state, P)}; reset \texttt{active\_ctas}$\leftarrow G_{\text{grid}}$; tail-launch \texttt{PrefillGraph[$\ell_P$]}
\ELSE
  \STATE CAS $\text{D}\to\text{IDLE}$; \texttt{membar\_sys}; device re-check Event~1 (\texttt{tail-launch})
\ENDIF
\end{algorithmic}
\vspace{2pt}
{\par\noindent\scriptsize \emph{Memory-ordering and progress invariants:} (i) \texttt{LA\_EP}, \texttt{RDY\_EP}, and \texttt{done\_ep} use system-scope acquire/release loads/stores (\texttt{ld.acquire.sys} / \texttt{st.release.sys}), and 2D never advances to layer $\ell_D{+}1$ until all 4F GPUs publish \texttt{done\_ep}, preventing slot overwrites; (ii) \texttt{saved\_cursor[$mb$]} is persisted by the last exiting CTA after all active CTAs finish their claimed tiles, preserving a strictly contiguous claimed/unclaimed boundary; (iii) if a new \texttt{LA\_EP} arrives immediately after \texttt{atomicExch(\&state, P)} in Event~3, the tail-launched \texttt{PrefillGraph} observes \texttt{LA\_EP}$>$\texttt{done\_ep} on its first loop check and drains safely before claiming any tile; (iv) Event~2 checks \texttt{saved\_cursor[$P_1..P_2$]} upon normal completion before returning to \texttt{IDLE}, preventing any previously preempted peer microbatch from stranding until the next Decode wakeup.}
\end{algorithm}

\begin{figure*}[ht]
\centering
\includegraphics[width=0.98\textwidth]{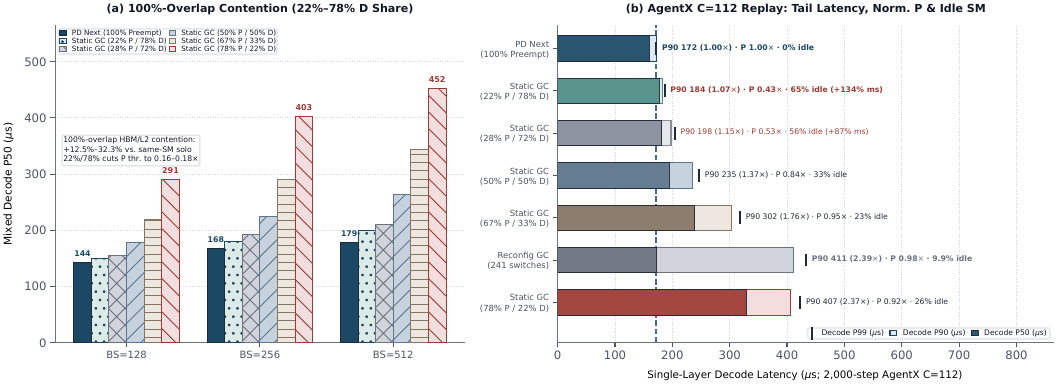}
\caption{\textbf{Matched-SM-budget hardware comparison: CUDA Green Contexts spatial partitioning (22\%--78\% D shares) vs.\ PD Next full-GPU lookahead preemption (single-GPU GLM-5.3 NVFP4 Layer-3 skewed trace, CUDA Graph ON, exhaustive per-split tactic tuning; Table~\ref{tab:green-ctx}).} (a) A1 100\%-overlap spatial concurrency inflates Decode P50 by $+$12.5\%--$+$32.3\% over same-SM solo via shared HBM/L2/NoC contention (vs.\ $+$5.5\%--$+$9.8\% wave-to-wave L2 eviction under full-GPU preemption) while slashing Prefill throughput to 0.16$\times$--0.46$\times$ on Decode-heavy/balanced splits. (b) A2 2,000-step 4-phase AgentX $C{=}112$ async replay: Prefill-heavy/balanced splits waste 23.2\%--32.9\% SMs and raise Decode P90 1.37$\times$--2.37$\times$; Decode-heavy splits (\texttt{28\%/72\%}, \texttt{22\%/78\%}) inflate makespan $+$87.4\%/$+$133.7\% and waste 56.5\%--64.6\% SMs idle; dynamic \texttt{Reconfig\_GC} still spikes 2.39$\times$ P90 / 2.52$\times$ P99 during bursts; PD Next achieves 0\% idle SM, lowest tail latency, and highest normalized effective Prefill throughput (1.00$\times$).}
\label{fig:green-ctx}
\end{figure*}

\begin{table*}[ht]
\centering
\caption{\textbf{Matched-SM-budget CUDA Green Contexts (Prefill-heavy, balanced, and Decode-heavy splits) vs.\ PD Next full-GPU preemption on GLM-5.3 NVFP4 Layer-3 skewed routing (isolated single-GPU harness, CUDA Graph ON, exhaustive per-split TRT-LLM tactic tuning across 584--1,200 tactics).} By replaying identical zero-bubble CUDA-Graph kernels without custom-engine scheduler overhead, this study avoids strawman implementation bias and sets an optimistic performance envelope (HBM/L2 contention and idle SMs for the tested configurations) for Green Contexts. All configurations share an identical hardware SM budget via \texttt{cuDevSmResourceSplitByCount} (reported as P/D \% shares of the matched budget; 100\% solo Decode P50 at $BS{=}128/256/512$: 130.72/157.34/169.65\,$\mu$s; solo Prefill 4,096 tok: 360.75\,$\mu$s $= 1.00\times$). Prefill throughput is normalized to PD Next ($=1.00\times$); end-to-end $\Delta\text{TPOT}$ translates single-layer P90 deltas during sustained burst windows via Eq.~\eqref{eq:tpot50}'s MoE scaling factor ($75 \cdot \Delta T_{1\text{L}} / v_{\text{acc}}$ at $v_{\text{acc}}{=}3.55$).}
\label{tab:green-ctx}
\scriptsize
\setlength{\tabcolsep}{2.6pt}
\resizebox{\textwidth}{!}{%
\begin{tabular}{@{}llrrrrrrr@{}}
\toprule
\multicolumn{9}{c}{\textbf{(a) A1: 100\%-Overlap Concurrent Contention vs.\ Full-GPU Lookahead Preemption ($BS{=}128/256/512$, P chunk 4,096)}} \\
\midrule
BS & Scheduler (P/D share) & D P50 ($\mu$s) & D vs.\ same & D vs.\ full & P P50 ($\mu$s) & P vs.\ same & P rate & Overlap \\
\midrule
128 & \textbf{PD Next (100\% Preempt)} & \textbf{143.52} & --- & \textbf{+9.79\%} & \textbf{356.78} & \textbf{$-$1.10\%} & \textbf{1.00$\times$} & Time-mux (0\% contention) \\
128 & Static GC (22\% / 78\%) & 149.10 & +12.49\% & +14.06\% & 2,185.22 & +78.07\% & 0.16$\times$ & 100\% spatial (54/786 waves) \\
128 & Static GC (28\% / 72\%) & 155.01 & +17.08\% & +18.58\% & 1,683.66 & +73.29\% & 0.21$\times$ & 100\% spatial (62/653 waves) \\
128 & Static GC (50\% / 50\%) & 177.55 & +29.29\% & +35.83\% & 874.27 & +51.33\% & 0.41$\times$ & 100\% spatial (61/296 waves) \\
128 & Static GC (67\% / 33\%) & 218.72 & +32.27\% & +67.32\% & 621.73 & +31.71\% & 0.57$\times$ & 100\% spatial (60/171 waves) \\
128 & Static GC (78\% / 22\%) & 291.01 & +29.45\% & +122.62\% & 498.02 & +19.54\% & 0.72$\times$ & 100\% spatial (59/102 waves) \\
\midrule
256 & \textbf{PD Next (100\% Preempt)} & \textbf{167.98} & --- & \textbf{+6.76\%} & \textbf{358.51} & \textbf{$-$0.62\%} & \textbf{1.00$\times$} & Time-mux (0\% contention) \\
256 & Static GC (22\% / 78\%) & 179.42 & +12.65\% & +14.03\% & 2,147.22 & +74.97\% & 0.17$\times$ & 100\% spatial (62/717 waves) \\
256 & Static GC (28\% / 72\%) & 191.90 & +18.92\% & +21.96\% & 1,516.38 & +56.07\% & 0.24$\times$ & 100\% spatial (62/475 waves) \\
256 & Static GC (50\% / 50\%) & 224.83 & +28.31\% & +42.89\% & 803.42 & +39.06\% & 0.45$\times$ & 100\% spatial (61/214 waves) \\
256 & Static GC (67\% / 33\%) & 289.95 & +29.06\% & +84.28\% & 583.78 & +23.67\% & 0.61$\times$ & 100\% spatial (60/121 waves) \\
256 & Static GC (78\% / 22\%) & 402.66 & +28.67\% & +155.91\% & 485.34 & +16.49\% & 0.74$\times$ & 100\% spatial (59/71 waves) \\
\midrule
512 & \textbf{PD Next (100\% Preempt)} & \textbf{178.96} & --- & \textbf{+5.49\%} & \textbf{360.53} & \textbf{$-$0.06\%} & \textbf{1.00$\times$} & Time-mux (0\% contention) \\
512 & Static GC (22\% / 78\%) & 199.84 & +13.32\% & +17.80\% & 2,025.73 & +65.07\% & 0.18$\times$ & 100\% spatial (62/607 waves) \\
512 & Static GC (28\% / 72\%) & 210.05 & +17.10\% & +23.81\% & 1,540.64 & +58.57\% & 0.23$\times$ & 100\% spatial (62/442 waves) \\
512 & Static GC (50\% / 50\%) & 263.23 & +27.46\% & +55.16\% & 785.82 & +36.02\% & 0.46$\times$ & 100\% spatial (61/183 waves) \\
512 & Static GC (67\% / 33\%) & 343.78 & +26.38\% & +102.64\% & 581.50 & +23.19\% & 0.62$\times$ & 100\% spatial (60/101 waves) \\
512 & Static GC (78\% / 22\%) & 451.84 & +17.77\% & +166.34\% & 450.66 & +8.17\% & 0.80$\times$ & 100\% spatial (58/59 waves) \\
\midrule
\bottomrule\end{tabular}}\par\medskip\resizebox{\textwidth}{!}{\begin{tabular}{@{}llrrrrrrr@{}}\toprule
\multicolumn{9}{c}{\textbf{(b) A2: AgentX $C{=}112$ 2,000-Step 4-Phase Async Replay (6.78M P Tokens, 241 Phase Switches, 0 Mid-Run Sync for Static/PDN)}} \\
\midrule
\multicolumn{2}{l}{Scheduler} & Time (ms) & D P50/90 ($\mu$s) & D P99 ($\mu$s) & 75L P90 (ms) & $\Delta$TPOT & P rate & Idle / drain \\
\midrule
\multicolumn{2}{l}{\textbf{PD Next (100\% Preempt)}} & \textbf{848.17 (1.000$\times$)} & \textbf{159.42 / 171.81} & \textbf{172.19} & \textbf{12.89} & \textbf{+0.00\,ms/tok} & \textbf{1.00$\times$} & \textbf{0.00\% / 0.00\,ms} \\
\multicolumn{2}{l}{Reconfig\_GC (241 switches)} & 861.16 (1.015$\times$) & 172.03 / \textbf{410.93} & \textbf{433.41} & 30.82 & \textbf{+5.05\,ms/tok} & 0.98$\times$ & 9.86\% / 7.10\,ms$^\dagger$ \\
\multicolumn{2}{l}{Static GC (22\% / 78\%)} & \textbf{1,981.93 (2.337$\times$)} & 176.91 / 183.56 & 186.56 & 13.77 & +0.25\,ms/tok & \textbf{0.43$\times$} & \textbf{64.56\%} / 0.00\,ms \\
\multicolumn{2}{l}{Static GC (28\% / 72\%)} & \textbf{1,589.10 (1.874$\times$)} & 181.62 / 197.60 & 204.42 & 14.82 & +0.54\,ms/tok & \textbf{0.53$\times$} & \textbf{56.45\%} / 0.00\,ms \\
\multicolumn{2}{l}{Static GC (50\% / 50\%)} & 1,007.78 (1.188$\times$) & 194.86 / 234.78 & 246.85 & 17.61 & +1.33\,ms/tok & 0.84$\times$ & 32.90\% / 0.00\,ms \\
\multicolumn{2}{l}{Static GC (67\% / 33\%)} & 892.19 (1.052$\times$) & 239.30 / 302.37 & 318.08 & 22.68 & +2.76\,ms/tok & 0.95$\times$ & 23.19\% / 0.00\,ms \\
\multicolumn{2}{l}{Static GC (78\% / 22\%)} & 920.38 (1.085$\times$) & 329.01 / \textbf{406.50} & \textbf{423.08} & 30.49 & \textbf{+4.96\,ms/tok} & 0.92$\times$ & 25.85\% / 0.00\,ms \\
\bottomrule
\end{tabular}%
}
\vspace{1pt}
{\par\raggedright\noindent\scriptsize In (a), same and full refer to solo execution at the same SM share and on the full GPU. P rates are normalized within each panel.\par}
{\par\raggedright\noindent\scriptsize $^\dagger$ \texttt{Reconfig\_GC} dynamically maps \texttt{D\_ONLY}$\to$100\% D, \texttt{PD\_MIXED}$\to$67\%/33\%, \texttt{PD\_BURST}$\to$78\%/22\%; its 241 phase switches incur 7.10\,ms GPU drain bubble plus 616.48\,ms cumulative host stream-sync wait and still spike to 393.5/429.5\,$\mu$s (P50/P90) during \texttt{cold\_prefill\_burst} (vs.\ PD Next's stable 170.0/172.0\,$\mu$s). Because A1 isolates active-wave HBM/L2 contention while A2 measures full wall-clock makespan and normalized effective Prefill throughput across the full 22\%--78\% D-share spectrum, both panels favor preemption over the tested partitions on these replay traces. Note that single-GPU Layer-3 rank-2 matched-budget timings are measured on a separate harness from Figure~\ref{fig:moe-backends}'s unconstrained rank-0 standalone series.\par}
\end{table*}

\clearpage
\section{System Configurations and HiSparse Offloading Analysis}
\label{app:e2e}

\begin{figure}[!htb]
\centering
\vspace{-6pt}
\includegraphics[width=0.88\textwidth]{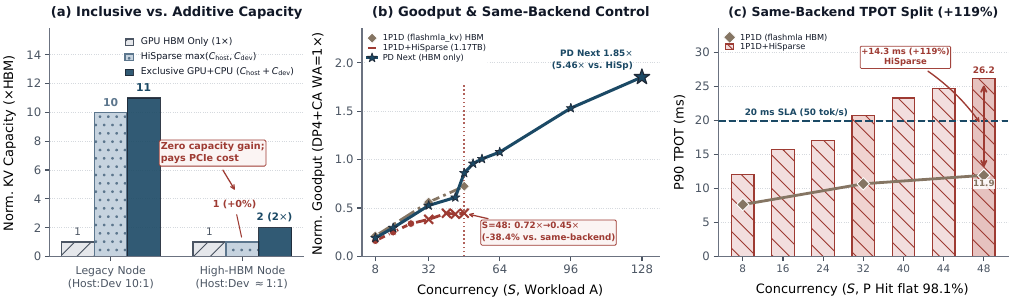}
\caption{\textbf{Why adding Decode-side CPU HiSparse to 1P1D fails on high-HBM nodes (analytical model and same-backend controlled attribution).} (a) Analytical GPU+CPU KV capacity ceiling at legacy ($10{:}1$) vs.\ high-HBM enterprise ($1{:}1$) host-to-device memory ratios: inclusive offloading (HiSparse) caps capacity at $\max(C_{\text{host}},C_{\text{dev}}){=}1$ at $1{:}1$ (normalized to GPU HBM, where $C_{\text{host}}{\approx}C_{\text{dev}}{\approx}1$), whereas exclusive unified GPU+CPU addressing raises the theoretical capacity ceiling to $C_{\text{host}}{+}C_{\text{dev}}{=}2\times$ (requiring off-critical-path PCIe isolation to realize under tight TPOT SLAs~\citep{xpool}). (b)--(c) Empirical Workload A normalized goodput (anchored to \texttt{1P1D DP4+CA} WA $S{=}60 = 1.00\times$) and same-backend TPOT decoupling across pure-HBM \texttt{Cfg-H0} (\texttt{flashmla\_kv}), \texttt{Cfg-H} (+573\,GB D HiSparse, 1.17\,TB RAM), and PD Next (no host KV cache): enabling HiSparse on identical \texttt{flashmla\_kv} kernels reduces $S{=}48$ goodput by $-38.4\%$ ($0.72\times\to 0.45\times$) and adds $+14.26$\,ms ($+119.4\%$) TPOT, directly isolating CPU offloading latency.}
\label{fig:cpu}
\end{figure}

Table~\ref{tab:configs} lists the parallelism, attention/MoE backend, host-memory budget, and KV architecture specifications for all eight evaluated systems (including symmetric \texttt{Cfg-3b} \texttt{1P1D (DP4+CA)}, plus same-backend D-side pure-HBM control \texttt{Cfg-H0}). Figure~\ref{fig:cpu} complements Figure~\ref{fig:pareto-hisparse}(b) with the analytical inclusive-vs.-additive capacity ceiling curve and same-backend HiSparse decoupling across normalized goodput and P90 TPOT. WA/WB use latency criteria of business-window P90 TTFT $\le$10\,s and P90 TPOT $\le$20\,ms ($\ge$50\,tok/s/user): all passing runs for PD Next, \texttt{1P1D (DP4+CA)}, Local-KV AFD, \texttt{Cfg-5b}, DP8, Native 1P1D, \texttt{Cfg-H}, and \texttt{Cfg-H0} complete with zero request failures, whereas TP8 incurs 1--2 transient timeouts at $S{=}16$--$20$.

\begin{table}[!ht]
\centering
\caption{\textbf{Exact specifications of all eight systems (plus D-side pure-HBM control \texttt{Cfg-H0}) evaluated on the Section~\ref{sec:eval-e2e} controlled WA/WB workloads (8-GPU enterprise node, GLM-5.3 NVFP4, FP8 KV, EAGLE-3).} Among pure-HBM (no host KV cache) configurations (\texttt{Cfg-1/2/6}), only PD Next unifies all 8 GPUs into a 23.68M-token Main KV pool. The eight systems (host L2 of 1,000\,GiB except 1,141\,GiB for 1P1D+HiSparse) evaluated on AgentX 900\,s appear in Section~\ref{sec:eval-agentx} and Figure~\ref{fig:agentx-900s}.}
\label{tab:configs}
\scriptsize
\setlength{\tabcolsep}{3.0pt}\renewcommand{\arraystretch}{0.92}
\begin{tabular}{@{}>{\raggedright\arraybackslash}p{1.00cm}>{\raggedright\arraybackslash}p{2.30cm}>{\raggedright\arraybackslash}p{3.40cm}>{\raggedright\arraybackslash}p{3.35cm}>{\raggedright\arraybackslash}p{2.05cm}>{\raggedright\arraybackslash}p{4.00cm}@{}}
\toprule
\textbf{ID} & \textbf{System} & \textbf{Parallelism \& Role Layout} & \textbf{Attn \& MoE Backend} & \textbf{Extra CPU RAM} & \textbf{Effective KV Architecture} \\
\midrule
Cfg-1 & DP8 Colocation & \texttt{DP8} Attn + \texttt{EP8} MoE + Cache-Aware Router & SGLang (TRT-LLM DSA / TRT-MoE) & 0\,GB (GPU only) & Per-GPU local RadixCache \\
Cfg-2 & TP8 Colocation & 1$\times$\texttt{TP8} (\texttt{chunk=16384}, Radix ON) & SGLang (TRT-LLM DSA / TRT-MoE) & 0\,GB (GPU only) & Replicated TP8 RadixCache \\
Cfg-3 & Native 1P1D (600\,GB) & 4P (\texttt{TP4+CP4}) + 4D (Attn \texttt{DP4} + MoE \texttt{EP4/TP4}) + RDMA & SGLang (FlashMLA~\citep{flashmla} / TRT-MoE) & 600\,GB (150\,GB$\times$4) & Replicated P HiCache + 4D HBM \\
Cfg-3b & 1P1D (DP4+CA, 600\,GB) & 4P (\texttt{DP4+CA}) + 4D (Attn \texttt{DP4} + MoE \texttt{EP4/TP4}) + RDMA & SGLang (TRT-LLM DSA / TRT-MoE) & 600\,GB (150\,GB$\times$4) & DP4-sharded P HiCache (3.30M/rank) + 4D HBM (2.21M/rank) \\
Cfg-H & 1P1D + HiSparse & 4P (\texttt{TP4+CP4}) + 4D (Attn \texttt{DP4} + MoE \texttt{EP4/TP4}) & SGLang (\texttt{flashmla\_kv}$^\dagger$ / TRT-MoE~\citep{trtllm}) & 1.17\,TB (599\,GB P + 573\,GB D) & Partitioned P HiCache$^\ddagger$ + 4D CPU FP8 HiSparse \\
Cfg-H0 & 1P1D (\texttt{flashmla\_kv}) & Same as \texttt{Cfg-H} with D-side HiSparse OFF & SGLang (\texttt{flashmla\_kv} / TRT-MoE) & 600\,GB (P only) & Partitioned P HiCache$^\ddagger$ + 4D Pure HBM (7.83M) \\
Cfg-5 & Local-KV AFD (Prior AFD) & \texttt{2P2D4F} (2P \texttt{TP2+CP2} + 2D \texttt{DP2} + 4F Preemptive) & SGLang (TRT-LLM DSA / 4F TRT-MoE) & 150\,GB (P L2 HiCache) & Disjoint 2P (4.19M+3.30M, 2$\times$ CP2 dup.) \& 2D Local HBM (8.39M net) \\
Cfg-5b & Hardened Local-KV AFD & \texttt{2P2D4F} (2P \texttt{DP2} + 2D \texttt{DP2} + 4F Preemptive) & SGLang (TRT-LLM DSA / 4F TRT-MoE) & 600\,GB (300\,GB$\times$2 P WB) & Disjoint 2P (DP2 + 600\,GB write-back) \& 2D Local HBM (8.39M net) \\
\textbf{Cfg-6} & \textbf{PD Next} & \texttt{2P2D4F} (2P DP2 + 2D DP2 + 4F Preemptive) & SGLang (TRT-LLM DSA / 4F TRT-MoE) & 0\,GB (GPU only) & 370,025 pages (23.68M) 8-GPU unified pool \\
\bottomrule
\end{tabular}
\vspace{1pt}
{\par\raggedright\noindent\scriptsize $^\dagger$ Hardware backend constraint on our enterprise GPU platform: FP8 HiSparse executes on \texttt{flashmla\_kv} (656\,B/layer vs.\ 576\,B/layer on \texttt{trtllm}). \texttt{Cfg-H0} isolates D-side CPU HiSparse on identical \texttt{flashmla\_kv} kernels; \texttt{Cfg-1/2/3b/5/5b/6} invoke identical \texttt{TRT-LLM} Attention and MoE kernels. $^\ddagger$ To isolate Decode-side CPU HiSparse cleanly without a confounding Prefill eviction cliff at $S{=}28$ (as in \texttt{Cfg-3}'s 4$\times$-replicated P host cache), \texttt{Cfg-H} and \texttt{Cfg-H0} partition their 600\,GB 4P host HiCache across ranks, keeping Prefill hit flat at 98.06\% through $S{=}48$ (3.66\,s P90 TTFT on \texttt{Cfg-H0} at $S{=}48$).\par}
\end{table}

\clearpage
\section{Prefill Pool Overhead, Interconnect Scaling, and Supplementary Characterizations}
\label{app:kvpool}

\begin{figure*}[ht]
\centering
\includegraphics[width=\textwidth]{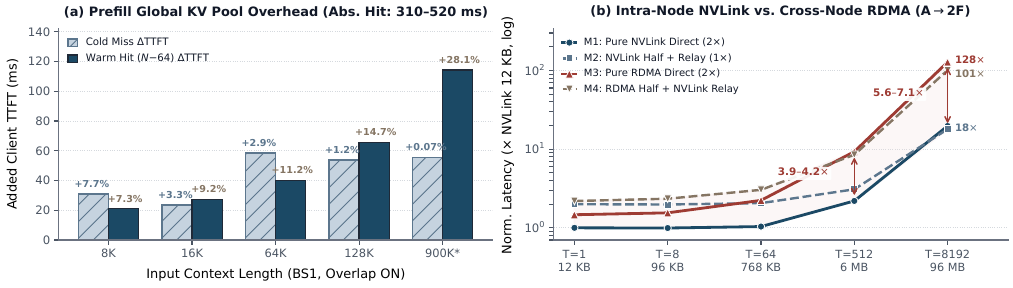}
\caption{\textbf{Prefill Global KV Pool overhead (8K--900K) and intra-node NVLink vs.\ cross-node RDMA transfer scaling.} (a) Cold Miss $\Delta$TTFT shrinks from $+7.7\%$ (8K) to $+1.2\%$ (128K) and $+0.07\%$ (900K$^\ast$, P-only single-instance measurement); Warm Hit absolute TTFT stays 310--520\,ms. (b) Normalized A$\to$2F transfer latency across payload sizes $T$ (12\,KB/row, anchored to NVLink M1 at 12\,KB $=1.0\times$): cross-node RDMA exceeds intra-node NVLink by 3.9--4.2$\times$ at 6\,MB and 5.6--7.1$\times$ vs.\ M2 (6.5$\times$ M3 vs.\ M1) at 96\,MB.}
\label{fig:prefill-ic}
\end{figure*}

\begin{figure*}[ht]
\centering
\includegraphics[width=0.96\textwidth]{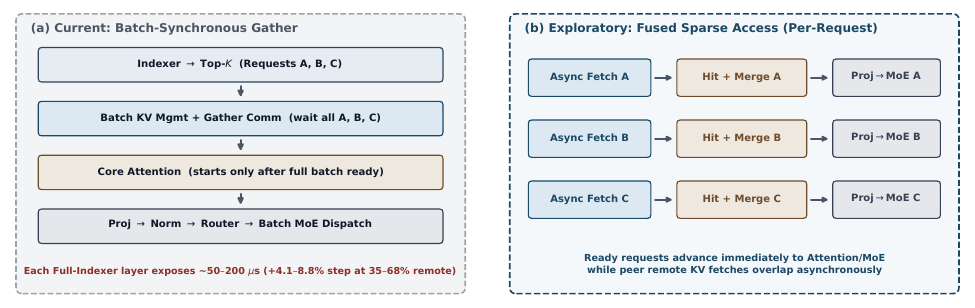}
\caption{\textbf{Exploratory direction: Fused Sparse Access} vs.\ current batch-synchronous gather on Full-Indexer layers.}
\label{fig:fused}
\end{figure*}

\begin{figure*}[ht]
\centering
\includegraphics[width=0.95\textwidth]{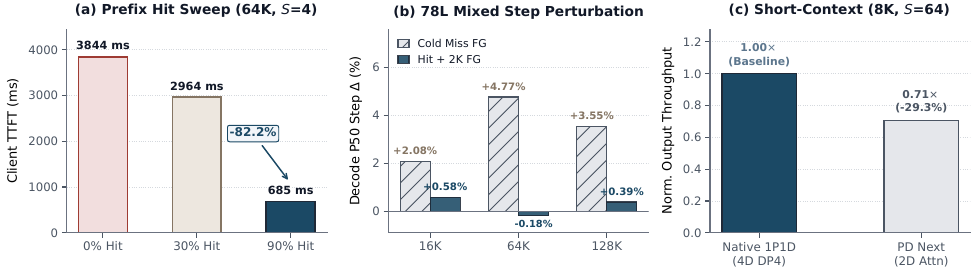}
\caption{\textbf{Supplementary component characterizations (GLM-5.3 NVFP4 on an 8-GPU enterprise node).} (a) 64K prefix-hit sweep at $S{=}4$ showing 82.2\% TTFT reduction at 90\% hit. (b) Full 78-layer Decode P50 step perturbation (BS128$\times$128K) under concurrent fixed foreground Prefill ($+0.39\%$--$+3.55\%$ at 128K; up to $+4.77\%$ at 64K cold-miss). (c) Short-context counterexample (8K input / 1K output sequence length, ISL/OSL, $S{=}64$) illustrating the 2D vs.\ 4D Attention trade-off ($0.71\times$, $-29.3\%$ relative output throughput) when KV capacity is non-binding.}
\label{fig:app-extra}
\end{figure*}

\begin{figure*}[ht]
\centering
\includegraphics[width=0.96\textwidth]{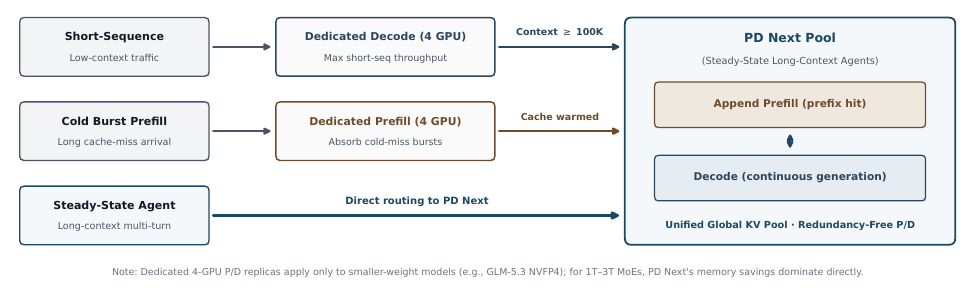}
\caption{\textbf{Cluster-level hybrid workload routing.} Dedicated 4-GPU P/D replicas absorb short sequences and cold bursts only for moderate-weight models (e.g., GLM-5.3 NVFP4, relative to 2T--3T MoEs). For 1T--3T MoEs, small dedicated replicas do not fit in HBM, and PD Next's unified memory savings grow even larger.}
\label{fig:routing}
\end{figure*}

Figure~\ref{fig:prefill-ic} visualizes the Prefill Global KV Pool TTFT overhead (8K--900K) and the normalized intra-node NVLink vs.\ cross-node RDMA transfer latency comparison (14-arm 2D KV pool scaling appears in main-body Figure~\ref{fig:kvpool-2d}(a), and single-variable mechanism ablations in Figure~\ref{fig:ablation-preempt}(a)). Figure~\ref{fig:fused} illustrates our ongoing \emph{Fused Sparse Access} extension, which overlaps Full-Indexer misses per request. Figure~\ref{fig:app-extra} summarizes 64K prefix-hit sweeps, 78-layer mixed-step perturbations, and the normalized 8K short-context counterexample, while Figure~\ref{fig:routing} shows cluster-level hybrid routing applicable to moderate-weight models such as GLM-5.3 NVFP4.

\clearpage
\section{AgentX 900 s Pool Telemetry and Saturated LongBench-v2 Breakdown}
\label{app:agentx}

Table~\ref{tab:agentx-peaks} reports live \texttt{kv\_pool\_peaks} bucket-overflow telemetry during the 900\,s AgentX trace replay (Section~\ref{sec:eval-agentx}, Figure~\ref{fig:agentx-900s}). It isolates single-rank DP=4 saturation and TP4 L2 replication overflow. Table~\ref{tab:longbench-detail} details the saturated LongBench-v2 accuracy breakdown and 323-sample HBM borrowing/eviction telemetry.

\begin{table*}[ht]
\centering
\caption{\textbf{AgentX 900\,s live \texttt{kv\_pool\_peaks} telemetry showing DP=4 single-rank bucket overflow ($C{=}64$) and TP4 L2 replication overflow ($C{=}32$).}}
\label{tab:agentx-peaks}
\scriptsize
\setlength{\tabcolsep}{3.4pt}
\resizebox{\textwidth}{!}{%
\begin{tabular}{@{}lrrrrrr@{}}
\toprule
\textbf{Architecture \& Concurrency} & \textbf{Unique Host L2 Cap.} & \textbf{HBM KV Cap. / Bucket} & \textbf{Peak HBM Usage} & \textbf{P Queue Max} & \textbf{Actual Hit (Gap)} & \textbf{P90 TTFT / TPOT} \\
\midrule
DP8 Coloc. $C{=}24$ / $C{=}28$ & 2.75M (unused) & 2.89M (DP8 sharded) & 0.39 / 0.52 & 9 / 12 & 95.5\% ($-$0.4\,pp) & 1.29\,s / \textbf{23.91\,ms} \\
TP8 Coloc. $C{=}20$ / $C{=}32$ & 2.75M (8$\times$ dup., 100\%) & 3.72M (single pool) & 0.67 / \textbf{0.99} & 25 / 47 & 90.5\% ($-$5.2\,pp) & \textbf{19.99\,s} / \textbf{30.10\,ms} \\
Native 1P1D $C{=}24$ / $C{=}32$ & 5.49M (4$\times$ dup., 100\%) & 2.04M / D rank & 0.62 / 0.85 & 28 / 39 & 92.1\% ($-$4.2\,pp) & \textbf{14.71\,s} / 8.82\,ms \\
1P1D (DP4+CA) $C{=}60$ / $C{=}64$ & 21.98M (DP4) & 2.21M / D rank & 0.99 / \textbf{1.00 (full)} & 47 / 41 & 96.24\% ($-$0.41\,pp) & \textbf{10.62\,s} / 10.22\,ms \\
\textbf{PD Next $C{=}112$ / $C{=}120$} & \textbf{22.18M (unsharded)} & \textbf{23.68M (global pool)} & \textbf{0 OOM / balanced} & \textbf{0--5} & 94.3\% / 93.5\% & \textbf{8.36--9.13\,s} / \textbf{15.6\,ms} \\
\bottomrule
\end{tabular}%
}
\vspace{1pt}
{\par\raggedright\noindent\scriptsize \emph{Note:} The 1,000\,GiB exclusive host-DRAM L2 budget yields 22.18M unique tokens net of block metadata and page-alignment overhead. For the baseline rows, \emph{Actual Hit (Gap)} and \emph{P90 TTFT / TPOT} report the higher sampled concurrency in Column~1 (TP8 already has one request failure at $C{=}24$), whereas the PD Next row reports both passing concurrencies ($C{=}112 / 120$). Hardened \texttt{Local-KV AFD}, \texttt{1P1D (flashmla\_kv)}, and \texttt{1P1D+HiSparse} executed without live \texttt{kv\_pool\_peaks} JSON telemetry; \texttt{Local-KV AFD}'s 8.39M-token 2D local HBM capacity and saturation behavior (0.99/0.99 at WA $S{=}56$) are documented in Sections~\ref{sec:eval-agentx}--\ref{sec:eval-e2e}.\par}
\end{table*}

\begin{table*}[ht]
\centering
\caption{\textbf{LongBench-v2 (80 stratified items, 32K--512K) accuracy breakdown and 323-sample global HBM saturation telemetry (GLM-5.3 NVFP4, real EAGLE-3, $T{=}1.0$, $\text{top\_}p{=}0.95$, \texttt{seed=42}).} Both arms process identical prompts with zero failures and no evidence of KV corruption in the reviewed answers.}
\label{tab:longbench-detail}
\scriptsize
\setlength{\tabcolsep}{4.0pt}
\resizebox{\textwidth}{!}{%
\begin{tabular}{@{}lrrrr@{}}
\toprule
\textbf{LongBench-v2 Slice / Extraction Rule} & \textbf{Items} & \textbf{Native DP8} & \textbf{PD Next (98.4\%--99.9\% Pool)} & \textbf{$\Delta$ (pp) / Exact Paired Test} \\
\midrule
\textbf{Overall Accuracy (8-level extractor)} & 80 & \textbf{65.00\%} (52/80) & \textbf{65.00\%} (52/80) & \textbf{+0.00} (McNemar $p{=}1.000$, CI $[-8.8, +10.0]$) \\
Official Strict Regex Rule & 80 & 55.00\% (44/80) & \textbf{60.00\%} (48/80) & \textbf{+5.00} (McNemar $p{=}0.388$) \\
Length: 32K--128K / 128K--256K / \textbf{256K--512K} & 32 / 28 / 20 & 65.62\% / 64.29\% / 65.00\% & 59.38\% / 64.29\% / \textbf{75.00\%} & $-$6.25 / +0.00 / \textbf{+10.00} \\
Difficulty: Easy / Hard & 39 / 41 & 66.67\% / 63.41\% & \textbf{66.67\%} / \textbf{63.41\%} & \textbf{+0.00} / \textbf{+0.00} \\
\bottomrule
\end{tabular}%
}
\vspace{2pt}
{\par\raggedright\noindent\scriptsize \emph{Pure LongBench-v2 Window Telemetry (323 samples at 10\,s intervals):} Global Main HBM occupancy stays at min 98.41\%, mean 99.45\%, median 99.66\%, peak 99.90\% (100\% $\ge$95\%); cross-P/F borrowed pages average 283,710 / peak 284,662 (77.1\%--78.0\% of allocated pages); 14.24M unique prompt tokens force a physical eviction lower bound of 14.16M tokens (221,264 pages, recycling inactive prefixes and completed sessions while active Decode pages stay pinned per Section~\ref{sec:design-kv}). \emph{Deterministic 8-level extractor (applied identically to both arms after stripping \texttt{*}):} sequentially returns the last \texttt{A--D} match from (1) \texttt{the correct answer is (X)}, (2) \texttt{the correct answer is X}, (3) \texttt{\textbackslash boxed\{X\}}, (4) English answer-lead phrase (\texttt{answer/choice/option is/:/= X}), (5) Chinese answer-lead phrase, (6) standalone letter line, (7) parenthesized \texttt{(X)}/\texttt{[X]}, and (8) final isolated letter \texttt{A--D}. All 14 discordant responses were manually inspected with no evidence of KV corruption or page mismatch. This review does not verify every KV page.\par}
\end{table*}

\subsection{Cross-Model 1.6T DeepSeek-V4-Pro AgentX Evaluation, Scheduling Ablation \& Accuracy Audit}
\label{app:dsv4}

\textbf{Model Specification, Provenance, and HBM Accounting.}
DeepSeek-V4-Pro NVFP4 is a pre-release 1.6T hybrid sparse MoE evaluation checkpoint (61 layers: \texttt{30$\times$C4 + 31$\times$C128 + SWA128}, $E{=}384$, $k_{\text{act}}{=}6$, $H{=}7168$, FP8 KV, 256-token pages, and a uniform 1.5\% full-token SWA cap across all surviving arms). Its static checkpoint occupies 913.1\,GB, with a routed-expert footprint $W_F = 2.14\times$ GLM-5.3. Duplicating weights across \texttt{1P1D (4P4D)} therefore consumes 86.9\% of physical HBM per GPU (87.9\% of allocatable HBM). That triggers an immediate boot OOM at \texttt{0.85} and leaves only 3.25M (\texttt{0.90}) or 6.75M (\texttt{0.92}) aggregate KV tokens. Under PD Next's 8-GPU unified VMM pool (\texttt{L2=0}), raw unified KV capacity totals 161.1M tokens (including 34.8M reclaimed from 4F). Accounting for per-slot metadata and runtime buffers, online usable capacity is 142.7M tokens under the \texttt{C512} balanced plan (used at $C{=}64$) and 135.9M tokens under the \texttt{C1024} expanded-slot plan (used across $C{=}104$--$192$).

Table~\ref{tab:dsv4-agentx} summarizes the four-architecture pure-HBM (\texttt{L2=0}) AgentX 900\,s sweep on 1.6T DeepSeek-V4-Pro NVFP4 (complementing Section~\ref{sec:eval-dsv4} and Figure~\ref{fig:dsv4-agentx}). It also reports the per-request starvation audit of SGLang's short-request-first (\texttt{Local-KV SPF}) baseline, the matched-runtime \texttt{FCFS} vs.\ location-agnostic dispatch ablation at $C{=}128$, and the full deterministic ($T{=}0.0$) dual-arm accuracy and 4F-borrow verification.

\begin{table*}[ht]
\centering
\caption{\textbf{Cross-model 900\,s AgentX replay on 1.6T DeepSeek-V4-Pro NVFP4 (61L \texttt{30$\times$C4+31$\times$C128+SWA128}, 1M context, pure HBM \texttt{L2=0}, matched \texttt{EAGLE3} $v_{\text{acc}}{=}3.55$, uniform \texttt{-{}-swa-full-tokens-ratio 0.015} [1.5\% full-token SWA cap]).} Output, total throughput, and pricing-weighted yield (DeepSeek native $1{:}10{:}15$ kernel; cross-tier sensitivity in footnote) are normalized to \texttt{DP8+EP8} $C{=}16$ ($=1.00\times$). P90 TTFT $\le$10\,s and zero starvation are enforced across both strict ($\le$20\,ms) and standard ($\le$33\,ms) AgentX tiers.}
\label{tab:dsv4-agentx}
\scriptsize
\setlength{\tabcolsep}{3.1pt}
\setlength{\tabcolsep}{1.8pt}
{\par\raggedright\noindent\textbf{1P1D (4P4D), infeasible at both tiers.} \emph{86.9\% physical HBM static weights (87.9\% alloc.): 0\,M (OOM @ 0.85) / 3.25M (0.90; 1/41.8--1/43.9) / 6.75M (0.92; 1/20.1--1/21.1 of PD Next)}\par}
\par\smallskip\noindent\begin{tabular*}{\linewidth}{@{\extracolsep{\fill}}lcrrrrrr@{}}\toprule
Architecture & $C$ & OK / fail & Out & Total & Yield & 20\,ms & 33\,ms \\
\midrule
\textbf{\texttt{DP8+EP8} (107.8M)} & \textbf{16$^\star$} & 520 / 0 & \textbf{1.00$\times$} & \textbf{1.00$\times$} & \textbf{1.00$\times$} & \textbf{PASS} & PASS \\
\textbf{\texttt{DP8+EP8} (107.8M)} & \textbf{24$^\star$} & 861 / 0 & \textbf{1.30$\times$} & \textbf{1.29$\times$} & \textbf{1.38$\times$} & FAIL & \textbf{PASS} \\
\texttt{DP8+EP8} (107.8M) & 32 / 48 & 1,094 / 1,265 (0) & 1.55 / 1.65$\times$ & 1.74 / 2.08$\times$ & 1.79 / 2.07$\times$ & FAIL & FAIL \\
\midrule
\texttt{Local-KV (FCFS)} (61.1M 2D) & 32 / 48 & 1,337 / 1,591 (0) & 2.10 / 2.51$\times$ & 2.37 / 3.00$\times$ & 2.37 / 2.90$\times$ & PASS & PASS \\
\textbf{\texttt{Local-KV (FCFS)} (61.1M)} & \textbf{64$^\star$} & 1,957 / 0 & \textbf{3.15$\times$} & \textbf{3.52$\times$} & \textbf{3.49$\times$} & \textbf{PASS} & \textbf{PASS} \\
\texttt{Local-KV (FCFS)} (61.1M) & 80 / 112 & 2,358 / 3,189 (0) & 3.70 / 4.79$\times$ & 3.77 / 4.50$\times$ & 4.02 / 4.90$\times$ & FAIL & FAIL \\
\texttt{Local-KV (SPF)}$^\dagger$ & 112 & 3,305 / 7 (w:66) & 5.10$\times$ & 4.87$\times$ & 5.22$\times$ & \textbf{FAIL$^\dagger$} & \textbf{FAIL$^\dagger$} \\
\texttt{Local-KV (SPF)}$^\dagger$ & 128 & 3,532 / 29 (w:105) & 5.82$\times$ & 4.91$\times$ & 5.40$\times$ & \textbf{FAIL$^\dagger$} & \textbf{FAIL$^\dagger$} \\
\midrule
\texttt{PD Next} (Unified Pool)$^\S$ & 64 & 1,968 / 0 & 3.23$\times$ & 3.54$\times$ & 3.50$\times$ & PASS & PASS \\
\texttt{PD Next} (Unified Pool) & 104 & 3,529 / 0 & 5.46$\times$ & 5.27$\times$ & 5.62$\times$ & PASS & PASS \\
\textbf{\texttt{PD Next} (Unified Pool)} & \textbf{112$^\star$} & \textbf{3,674 / 0} & \textbf{5.77$\times$} & \textbf{5.49$\times$} & \textbf{5.86$\times$} & \textbf{PASS} & PASS \\
\texttt{PD Next} (Unified Pool) & 128 & 4,189 / 0 & 6.74$\times$ & 5.89$\times$ & 6.45$\times$ & FAIL & PASS \\
\textbf{\texttt{PD Next} (Unified Pool)} & \textbf{160$^\star$} & \textbf{4,295 / 0} & \textbf{6.67$\times$} & \textbf{6.62$\times$} & \textbf{6.97$\times$} & FAIL & \textbf{PASS} \\
\texttt{PD Next} (Unified Pool) & 192 & 4,340 / 0 & 6.84$\times$ & 7.11$\times$ & 7.29$\times$ & FAIL & FAIL \\
\midrule
\multicolumn8{l}{\emph{Controlled $C{=}128$ Scheduling Ablation (Matched Runtime, Zero Failures)}$^\ddagger$} \\
\texttt{PD Next} (Unified + FCFS) & 128 & 3,919 / 0 & 6.14$\times$ & 5.40$\times$ & 5.94$\times$ & FAIL & PASS \\
\texttt{PD Next} (Unified + Loc.-Agnostic) & 128 & 4,064 / 0 & 6.45$\times$ & 5.65$\times$ & 6.19$\times$ & FAIL & PASS \\
\bottomrule\end{tabular*}
\par\smallskip\noindent\begin{tabular*}{\linewidth}{@{\extracolsep{\fill}}lcrrr@{}}\toprule
Architecture & $C$ & TTFT P50/90/99 (s) & TPOT P50/90 (ms) & Hit \% ($\Delta$pp) \\
\midrule
\textbf{\texttt{DP8+EP8} (107.8M)} & \textbf{16$^\star$} & 0.85 / 1.98 / 4.56 & 9.61 / \textbf{17.94} & 96.39 ($-$0.14) \\
\textbf{\texttt{DP8+EP8} (107.8M)} & \textbf{24$^\star$} & 0.89 / 1.91 / 6.76 & 14.86 / \textbf{30.85} & 94.69 ($-$0.68) \\
\texttt{DP8+EP8} (107.8M) & 32 / 48 & 1.0 / 2.0--2.2 / 4.9--6.3 & 19.0--25.7 / \textbf{38.7--46.7} & 95.4--95.7 \\
\midrule
\texttt{Local-KV (FCFS)} (61.1M 2D) & 32 / 48 & 1.0--1.1 / 3.4--4.4 / 12--16 & 10.8--11.9 / 12.6--13.2 & 95.8--96.3 \\
\textbf{\texttt{Local-KV (FCFS)} (61.1M)} & \textbf{64$^\star$} & 1.37 / \textbf{7.42} / 21.84 & 14.12 / 15.70 & 96.05 ($-$0.50) \\
\texttt{Local-KV (FCFS)} (61.1M) & 80 / 112 & 2.8--6.3 / \textbf{14.4--26.4} / 82--87 & 15.0--16.7 / 17.6--18.9 & 94.5 / \textbf{93.9} ($-$1.27) \\
\texttt{Local-KV (SPF)}$^\dagger$ & 112 & 4.33 / 7.22 / \textbf{86.98} & 17.16 / 18.79 & 94.46 ($-$1.00) \\
\texttt{Local-KV (SPF)}$^\dagger$ & 128 & 4.33 / 6.98$^\dagger$ / 48.78 & 17.50 / 19.03 & \textbf{93.76} ($-$1.43) \\
\midrule
\texttt{PD Next} (Unified Pool)$^\S$ & 64 & \textbf{0.83 / 3.56 / 14.62} & 15.49 / \textbf{16.86} & \textbf{96.22} ($-$0.37) \\
\texttt{PD Next} (Unified Pool) & 104 & 1.97 / 4.97 / 30.11 & 17.54 / 18.78 & 94.84 ($-$0.67) \\
\textbf{\texttt{PD Next} (Unified Pool)} & \textbf{112$^\star$} & \textbf{1.97 / 4.98 / 19.67} & 17.81 / \textbf{19.50} & \textbf{95.02} ($-$0.50) \\
\texttt{PD Next} (Unified Pool) & 128 & 2.98 / 7.36 / 18.10 & 19.04 / 20.71 & 94.67 ($-$0.54) \\
\textbf{\texttt{PD Next} (Unified Pool)} & \textbf{160$^\star$} & \textbf{5.13 / 9.79 / 66.16} & 19.67 / \textbf{21.52} & \textbf{95.13} ($-$0.59) \\
\texttt{PD Next} (Unified Pool) & 192 & 5.39 / \textbf{13.60} / 125.70 & 20.58 / 22.72 & 95.33 ($-$0.75) \\
\midrule
\multicolumn5{l}{\emph{Controlled $C{=}128$ Scheduling Ablation (Matched Runtime, Zero Failures)}$^\ddagger$} \\
\texttt{PD Next} (Unified + FCFS) & 128 & 2.47 / 7.70 / 14.72 & 23.17 / 25.08 & 94.66 ($-$0.46) \\
\texttt{PD Next} (Unified + Loc.-Agnostic) & 128 & 2.30 / 5.39 / 13.85 & 22.26 / 23.93 & 94.71 ($-$0.50) \\
\bottomrule\end{tabular*}
\vspace{2pt}
{\par\raggedright\noindent\scriptsize $^\dagger$ \emph{Starvation audit of SGLang's short-request-first (\texttt{SPF}) baseline:} Under disjoint 28.0M/P local pools, prioritizing short requests to preserve local prefix hits starves long cold prompts past the 300\,s disaggregation timeout. That kills 73 requests at $C{=}112$ (66 warmup + 7 profiling, 34/138 warmup trees damaged) and 134 at $C{=}128$ (105 warmup + 29 profiling, 49/157 = 31.2\% warmup trees damaged, wiping 100\% of $>$140K cold roots and causing survivorship-biased P90 TTFT while total throughput stalls at 4.91$\times$). $^\S$ \emph{Matched-runtime unified-pool overhead anchor ($C{=}64$):} Directly bounds unified-pool sparse-access TPOT overhead at $+$1.37\,ms/tok P50 ($+$1.16\,ms/tok / $+$7.4\% P90) while cutting P90 TTFT by $-$52.0\% vs.\ \texttt{Local-KV (FCFS)} $C{=}64$. $^\ddagger$ \emph{Controlled scheduling ablation ($C{=}128$, matched baseline runtime):} Evaluated on a separate unoptimized baseline runtime for controlled two-arm attribution (not cross-build comparable to the main-sweep $C{=}128$ row above). Plain \texttt{FCFS} over the unified pool already clears $C{=}128$ with zero failures (3,919/0, 6.14$\times$ vs.\ \texttt{DP8} $C{=}16$, $\approx$1.95$\times$ vs.\ \texttt{Local-KV} $C{=}64$); enabling location-agnostic cross-P dispatch ($r_P{=}1$) on the matched runtime raises output to 6.45$\times$ ($+$5.1\%, 4,064/0) and cuts P90 TTFT by $-$30.0\% (7.70$\to$5.39\,s) with zero failures. \emph{Cross-tier API pricing sensitivity:} Under Claude Sonnet ($1{:}10{:}50$) / OpenAI GPT-5 ($1{:}10{:}80$), PD Next yields 5.84$\times$ / 5.83$\times$ at $C{=}112$ and 6.91$\times$ / 6.88$\times$ at $C{=}160$ (5.05$\times$--5.06$\times$ vs.\ \texttt{DP8} $C{=}24$, 2.01$\times$--2.03$\times$ vs.\ \texttt{Local-KV} $C{=}64$). \emph{Clean deterministic ($T{=}0.0$, real \texttt{EAGLE3 3/1/4}) dual-arm accuracy:} Full 5-shot GSM8K (1,319): PD Next 1,255/1,319 (95.15\%) vs.\ \texttt{DP8} 1,257/1,319 (95.30\%, $\Delta{=}{-}0.15$\,pp, 97.42\% per-item agreement, McNemar $p{=}0.864$, 0 errors/NaN); 64K--512K NIAH (24): 24/24 (100.0\%) vs.\ 24/24 (100.0\%); 4F-borrow 256K/512K NIAH (4): 4/4 (100.0\%) exact recall with 98.96\% (6,088/6,152 pages = 1.56M tokens) physically resident on 4F GPUs.\par}
\end{table*}

\end{document}